\documentclass[a4paper,twocolumn,10pt,unpublished]{quantumarticle}
\pdfoutput=1
\usepackage[utf8]{inputenc}
\usepackage[english]{babel}
\usepackage[T1]{fontenc}
\usepackage{amsmath,amssymb,amsthm}
\usepackage{microtype,needspace}
\usepackage[numbers,sort&compress]{natbib}
\usepackage{tikz}
\usetikzlibrary{arrows.meta}
\usepackage[unicode,bookmarksnumbered]{hyperref}
\hypersetup{linkcolor=blue!38!black,citecolor=blue!38!black,urlcolor=blue!38!black}
\usepackage{bookmark}
\theoremstyle{definition}
\newtheorem{result}{Theorem}
\newtheorem{theorem}{Theorem}[section]
\newtheorem{lemma}{Lemma}
\newcommand{\tr}{\operatorname{Tr}}
\newcommand{\ad}{\operatorname{ad}}
\newcommand{\id}{\mathbf{1}}
\newcommand{\R}{\mathbb{R}}
\newcommand{\norm}[1]{\left\lVert#1\right\rVert}
\newcommand{\supp}{\operatorname{supp}}
\newcommand{\diam}{\operatorname{diam}}
\newcommand{\sgn}{\operatorname{sgn}}

\begin{document}
\normalfont
\title{Global Markovianity of Two-Dimensional\hfill\break Quantum Gibbs States: Quasi-Locality of\hfill\break Quantum Belief Propagation and Its Limitations}
\author{Hideaki Nishikawa}
\email{hideaki.nishikawa@riken.jp}
\affiliation{Analytical Quantum Complexity RIKEN Hakubi Research Team, RIKEN Center for Quantum Computing (RQC),\newline Wako, Saitama 351-0198, Japan}
\author{Tomotaka Kuwahara}
\email{tomotaka.kuwahara@riken.jp}
\affiliation{Analytical Quantum Complexity RIKEN Hakubi Research Team, RIKEN Center for Quantum Computing (RQC),\newline Wako, Saitama 351-0198, Japan}
\affiliation{RIKEN Pioneering Research Institute (PRI), Wako, Saitama 351-0198, Japan}
\maketitle
\hypersetup{pdftitle={Global Markovianity of Two-Dimensional Quantum Gibbs States: Quasi-Locality of Quantum Belief Propagation and Its Limitations},pdfauthor={Hideaki Nishikawa and Tomotaka Kuwahara}}
\begin{abstract}
We prove a global Markov property for two-dimensional quantum Gibbs states at every fixed positive temperature.
For two macroscopic regions \(A\) and \(C\), the conditional mutual information \(I(A:C\mid B)\) decays exponentially with the width of the intervening strip \(B\).
We assume finite-range interactions and a one-dimensional ordering of the cut terms.
On an \(L\times L\) square partitioned into \(A,B,C\), we obtain \(I(A:C\mid B)\le C_\beta L^4 e^{-c_\beta R}\) for a strip of width \(R\), even when \(A\) and \(C\) each occupy a finite fraction of the lattice.
A strip of width \(O(\log L)\) thus suffices to recover \(C\) from \(AB\), even at criticality.
We also construct a Gaussian gauge for quantum belief propagation.
Restricting the update to a strip gives errors in the normalized state and the free-energy difference that decay exponentially with the strip radius and grow at most linearly with the total strength of the restored bonds.
The proof uses one-dimensional complex-time evolution along the cut.
For a planar cut in three dimensions, we show that the response to a one-site insertion can grow exponentially even when the truncation error vanishes.
\end{abstract}
\raggedbottom

\section{Introduction}
How does the locality of a Hamiltonian manifest itself in a quantum many-body system at thermal equilibrium? For short-range interactions at sufficiently high temperatures, correlations decay exponentially~\cite{Kliesch}. At a thermal phase transition, however, fluctuations on all length scales contribute to the correlations between two parts of a sample~\cite{Singh}. Even there, the mutual information between the two parts obeys an area law~\cite{Wolf}, which bounds the information they share. How much of it do we lose if we retain only a thin layer on one side of the boundary?

\begin{figure}[tbp]
\centering
\begin{tikzpicture}[x=0.45cm,y=0.45cm,font=\small,>=Stealth]
\definecolor{ice}{RGB}{221,237,244}
\definecolor{depth}{RGB}{54,104,135}
\definecolor{rust}{RGB}{167,63,25}
\fill[black!6] (0,0) rectangle (8,6.4);
\fill[ice] (2.25,0) rectangle (5.75,6.4);
\fill[depth!36] (2.7,0) rectangle (5.3,6.4);
\draw (0,0) rectangle (8,6.4);
\draw (2.25,0)--(2.25,6.4) (5.75,0)--(5.75,6.4);
\draw[dashed] (4,-.07)--(4,6.49);
\foreach \y in {.45,1.25,...,6.05}{
 \draw[rust,line width=1.05pt] (3.69,\y)--(4.31,\y);
 \fill[rust] (3.69,\y) circle(1pt) (4.31,\y) circle(1pt);}
\node at (1.1,3.2){$A$};\node at (6.9,3.2){$C$};
\node at (3,4.7){$B_1$};\node at (5,4.7){$B_2$};
\node at (4,7){$B$};
\draw[<->] (2.25,6.89)--(3.54,6.89);
\draw[<->] (4.46,6.89)--(5.75,6.89);
\draw[<->] (-.45,0)--(-.45,6.4) node[midway,fill=white,inner sep=1pt]{$L$};
\draw[<->] (2.25,-.48)--(5.75,-.48) node[midway,fill=white,inner sep=1pt]{$R$};
\node at (.45,6.98){(a)};
\begin{scope}[shift={(9.7,0)}]
\node at (.35,6.98){(b)};
\fill[ice] (0,0) rectangle (5.6,6.4);
\fill[depth!16] (0,1.4) rectangle (5.6,5.0);
\fill[depth!45] (2.3,5.0)--(.5,3.2)--(2.3,1.4)--(3.2,1.4)--(5,3.2)--(3.2,5.0)--cycle;
\foreach \y in {.5,1.4,...,5.9}{
 \draw[depth!50,thin] (.1,\y)--(5.5,\y);
 \foreach \x in {.5,1.4,...,5.1}{\fill[depth] (\x,\y) circle(.77pt);}}
\draw[dashed] (2.75,0)--(2.75,6.4);
\draw[rust,line width=1.4pt] (2.3,3.2)--(3.2,3.2);
\fill[rust] (2.3,3.2) circle(1.55pt) (3.2,3.2) circle(1.55pt);
\draw[->] (4.5,6.35)--(3.45,4.38);
\node at (4.3,6.92){$X_e[n]$};
\draw[<->] (5.97,1.4)--(5.97,5);
\node[rotate=90] at (6.56,3.2){$2n+1$};
\node at (2.75,-.51){Rows along the cut};
\end{scope}
\end{tikzpicture}
\caption{(a) A strip \(B\) of \(R\) columns separates \(A\) from \(C\) along a boundary of length \(L\). Removing the bonds across the dashed line gives a product Gibbs state. The darker band is \(N_r\). (b) One such bond and its radius-\(n\) neighborhood \(X_e[n]\), which spans at most \(2n+1\) rows regardless of the row length. ChatGPT assisted with the TikZ code.}
\label{fig:main}
\end{figure}
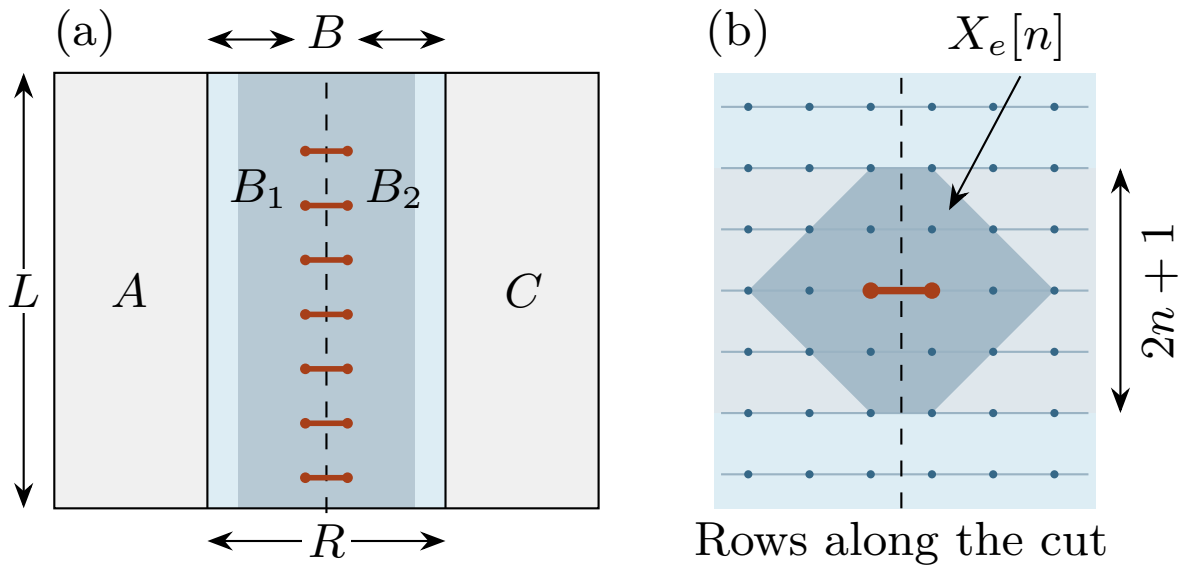

We divide the complement of a macroscopic region \(A\) into a strip \(B\) and the region \(C\) beyond it [Fig.~\ref{fig:main}]. The mutual information with \(A\) lost upon erasing \(C\) is the conditional mutual information (CMI)~\cite{SSA},
\begin{align}
 I(A:C\mid B)&=I(A:BC)-I(A:B)\label{m:increment}\\
 &=S_{AB}+S_{BC}-S_B-S_{ABC}.\label{m:cmi}
\end{align}
Here \(S_X=-\tr(\rho_X\log\rho_X)\) and \(I(X:Y)=S_X+S_Y-S_{XY}\). If the CMI vanishes, a channel on \(B\) recovers the entire state from \(\rho_{AB}\)~\cite{Petz,HJPW}, and for small CMI the recovery is approximate~\cite{FR,SFR,Junge,SBT}. Without touching \(A\), it restores even the correlations of \(C\) with spins deep inside \(A\). The CMI also sets the quantum communication cost of state redistribution~\cite{DY,BHOS}.

For the classical nearest-neighbor Ising model, one layer suffices even at criticality~\cite{Ising}. Commuting quantum interactions also give zero CMI if no term meets both \(A\) and \(C\)~\cite{Brown}. With just two noncommuting bonds, however, three spins can have positive CMI even though \(I(A:C)=0\) (Appendix~\ref{app:example}). Thus neither the correlation length nor the decay of bipartite entanglement~\cite{KS} alone determines the width needed for recovery.

This distinction also matters in the study of quantum phases. Entropy combinations of the form of Eq.~\eqref{m:cmi} probe topological order~\cite{KP,LW,Kim2012}. For mixed states, the length over which the CMI decays, the Markov length, enters criteria for local reversibility~\cite{SangZou,SangHsieh,SangLocal}. Noise on the conditioning region can increase the CMI~\cite{ZhangDec,ZhangInfo}, and weak local noise can even destroy a finite Markov length~\cite{Newsom,Negari}, although classical and commuting Pauli Gibbs states exhibit stability under weak decoherence~\cite{ZhangWeak}. Here we consider the equilibrium state itself, with \(ABC\) the entire lattice, so neither noise nor a partial trace over an additional region is involved.

For finite-range spin chains, Kato and Brandão proved that the CMI decays at every positive temperature~\cite{KB}, and Kuwahara proved exponential decay with a prefactor independent of the lengths of \(A\) and \(C\)~\cite{Kuwahara}. In higher dimensions, following Ref.~\cite{KKB} and its erratum~\cite{KKBE}, high-temperature results were established in Refs.~\cite{KK,Bakshi,KimYang}; that of Ref.~\cite{KimYang} extends to arbitrary marginals. Other approaches relate conditional independence to thermal state preparation~\cite{BK}, mixing~\cite{Rosa}, and metastability~\cite{Berg}.

At any fixed positive temperature, the bound of Ref.~\cite{Kuwahara} in higher dimensions depends on the Hilbert-space dimension of \(AC\). Chen and Rouzé proved exponential decay when one region is local~\cite{Chen}, and Yang reduced the exponential dependence on the volume of that region to one on the interaction strength across its boundary~\cite{Yang}. On an \(L\times L\) square, however, this bound can still be of order \(e^{aL-bR}\) for a strip of width \(R\), so it cannot tell us whether acting on a strip only \(O(\log L)\) sites wide suffices to recover a macroscopic region.

Why is the one-dimensional proof difficult to extend? A key step in Ref.~\cite{Kuwahara} is to remove bonds inside \(B\) and then restore them by quantum belief propagation (QBP)~\cite{Hastings2007,Kim2012}. Removing the bonds separates the Gibbs state into independent pieces, and bounding the CMI requires knowing how accurately the effect of restoring them can be confined to \(B\). On a chain only a bounded number of bonds are cut, whereas in higher dimensions their number can grow with the boundary area. For the interaction \(V\) across a cut, the QBP error bound in Eq.~(S.135) of Ref.~\cite{Kuwahara} contains \(e^{2\beta\|V\|-\kappa_\beta r}\), where \(r\) is the truncation radius. Even an exponentially small error for each bond can be amplified by subsequent nonunitary updates, and this amplification is the obstacle to using QBP along a macroscopic interface.

QBP also has applications beyond the CMI. Hastings used it to compute the magnetic susceptibility of a Heisenberg chain~\cite{Hastings2007}. Local updates give access to free energies~\cite{KSfree,Scalet} and, assuming clustering, to the response of distant observables to a perturbation~\cite{Capel}. Conditional independence itself underlies variational estimates of the free energy~\cite{PH,MED} and, in a related formulation, learning from local data~\cite{Alhambra}. Kato and Kuwahara proved that quasi-locality of trace-preserving belief-propagation channels implies CMI decay~\cite{KK}. Here we instead study the nonunitary filter that updates the Gibbs weight.

\subsection{Main results}
For two-dimensional finite-range spin systems with a one-dimensional ordering of the cut terms, Theorem~\ref{res:1} gives exponential CMI decay at every fixed positive temperature. On the square the prefactor grows at most as \(L^4\), even for two macroscopic regions. The proof uses a Gaussian QBP gauge and complex-time evolution along the cut. The error bound for the Gibbs update grows only linearly with the cut strength (Theorem~\ref{res:2}). A strip of width \(O(\log L)\) suffices for recovery and for the Gibbs update. For a planar cut in three dimensions, a lattice tree~\cite{Bouch,Tasaki} gives a divergent response to a one-site insertion even when the QBP truncation is exact (Theorem~\ref{res:3}).

\section{Global Markov bound}\label{main:markov}
Let \(\Lambda=A\sqcup B\sqcup C\) be the entire finite lattice, and let \(X[n]\) be the set of sites within distance \(n\) of \(X\) in lattice units. We assume \(|\{x\}[n]|\le v_0(1+n)^2\) and an on-site dimension of at most \(d_0\). We consider the Gibbs state \(\rho=e^{-\beta H}/Z\) of a finite-range Hamiltonian
\begin{equation}
 H=\sum_X h_X,\quad \diam X\le R_0,\quad
 \sup_x\sum_{X\ni x}\|h_X\|\le J,
 \label{m:model}
\end{equation}
where \(Z=\tr e^{-\beta H}\), \(\|\cdot\|\) is the operator norm, and \(R_0\) is a positive integer. All logarithms are natural.

We split \(B=B_1\sqcup B_2\) and remove the terms \(v_e\) that cross the cut \(AB_1\mid B_2C\). Denoting their supports by \(X_e\) and writing \(H_Y=\sum_{X\subseteq Y}h_X\), we obtain
\begin{align}
 H&=H_0+V,\qquad H_0=H_{AB_1}+H_{B_2C},\nonumber\\
 V&=\sum_e v_e,\quad g=\sum_e\|v_e\|,\quad N_r=\bigcup_e X_e[r].
 \label{m:cut}
\end{align}
Thus \(N_r\) is the radius-\(r\) neighborhood of the cut terms, with \(r=0,1,\ldots\).

We assume that the interface is \emph{one dimensional} in the following sense. The sites are grouped along a chain or ring. For a vertical cut we simply use the rows [Fig.~\ref{fig:main}(b)]. Each cut term has a center on this chain. The total interaction strength assigned to any center is bounded, and \(X_e[n]\) spans at most \(O(1+n)\) consecutive positions about its center, uniformly in the system size. This condition also allows staircases of bounded slope and closed square contours. See Appendix~\ref{sec:ordering} for the precise condition and examples.

\begin{result}[Global Markov bound]\label{res:1}
Under the above assumptions, if \(N_r\subseteq B\), then for any fixed \(0<\beta<\infty\),
\begin{equation}
 \boxed{I(A:C\mid B)_\rho\le C_\beta\big[G^4+(1+\log d_*)G\big]e^{-c_\beta r}.}
 \label{m:main}
\end{equation}
Here \(G=1+\beta g\) and \(d_*=\min\{\dim\mathcal H_A,\dim\mathcal H_C\}\). The positive constants \(C_\beta\) and \(c_\beta\) depend only on \(\beta,d_0,v_0,R_0,J\) and the interface bounds. Their values may vary between estimates.
\end{result}

Both \(A\) and \(C\) can occupy a finite fraction of the system. On an open \(L\times L\) square, we cut midway through a strip of \(R\ge 2R_0\) columns. Then \(r=\lfloor R/2\rfloor-R_0\), \(g\le JR_0 L\), and \(\log d_*\le L^2\log d_0\). Thus
\begin{equation}
 I(A:C\mid B)_\rho\le C_\beta L^4 e^{-c_\beta R}.
 \label{m:square}
\end{equation}
We write \(I=I(A:C\mid B)_\rho\). For any \(s>0\), the choice \(c_\beta R\ge(4+s)\log L+\log C_\beta\) gives \(I\le L^{-s}\). The recovery theorem~\cite{FR} and the fidelity--trace distance inequality~\cite{Fuchs} then give a channel \(\mathcal R_{B\to BC}\) such that
\begin{equation}
 \tfrac12\|\rho-(\mathrm{id}_A\otimes\mathcal R)(\rho_{AB})\|_1
 \le \sqrt{1-e^{-I}}\le L^{-s/2}.
 \label{m:recovery}
\end{equation}
The channel depends only on \(\rho_{BC}\) and may act on the entire strip~\cite{SFR,Junge}. Since \(\rho\) extends \(\rho_{AC}\), the squashed entanglement obeys \(E_{\rm sq}(A:C)\le I/2\)~\cite{CW}.

\section{Quasi-locality of QBP}\label{main:qbp}
The chain rule and the thermal area law~\cite{Wolf} give
\begin{equation}
 I(A:C\mid B)_\rho\le I(AB_1:B_2C)_\rho\le 2\beta g.
 \label{m:area}
\end{equation}
This bound includes correlations across a single bond and does not improve as \(B\) widens at fixed cut. Starting from \(\sigma=e^{-\beta H_0}/Z_0\), we therefore ask how accurately \(V\) can be restored by acting on \(N_r\) alone (Appendix~\ref{sec:qbp-result}).

\subsection{Unitary freedom and the Gaussian gauge}
For QBP a bipartition suffices, so we drop \(N_r\subseteq B\). Let \(H_s=H_0+sV\) and \(\rho_s=e^{-\beta H_s}/Z_s\) for \(0\le s\le1\), so that \(\rho_0=\sigma\) and \(\rho_1=\rho\). For any unitary path \(U_s\) with \(U_0=\id\),
\begin{align}
 \bar\Phi_s&=e^{-\beta H_s/2}U_s e^{\beta H_0/2},\nonumber\\
 e^{-\beta H_s}&=\bar\Phi_s e^{-\beta H_0}\bar\Phi_s^\dagger .
 \label{m:gauge}
\end{align}
Conversely, every exact factor with \(\bar\Phi_0=\id\) has this form, since \(U_s=e^{\beta H_s/2}\bar\Phi_s e^{-\beta H_0/2}\) satisfies \(U_sU_s^\dagger=\id\). Thus the Gibbs weight fixes only part of the QBP generator \(\eta_s=(\partial_s\bar\Phi_s)\bar\Phi_s^{-1}\), and we can use the remaining unitary freedom, the gauge, to control locality.

To see how the familiar QBP formulas fit into this framework, set \(\partial_s U_s=-iK_s U_s\). In the eigenbasis of \(H_s\), let \(\nu=E_i-E_j\) and \(x=\beta\nu/2\), and choose a smooth real even function \(\widehat p\) with \(\widehat p(0)=1\). With \(K_s\) as on the left, differentiating Eq.~\eqref{m:gauge} gives the generator on the right (Appendix~\ref{sec:older}),
\begin{equation}
 (iK_s)_{ij}=\frac{1-\widehat p(\nu)}{\nu}V_{ij},\quad
 (\eta_s)_{ij}=\frac{e^{-x}\widehat p(\nu)-1}{\nu}V_{ij}.
 \label{m:filters}
\end{equation}
Both are defined by continuity at zero. Hastings's choice \(\widehat p=x/\sinh x\) fixes the Hermitian part of \(\eta_s\) to \(-\beta V/2\)~\cite{Hastings2007}, whereas Kim's filter corresponds to \(\widehat p=1/\cosh x\) and makes \(\eta_s\) itself Hermitian~\cite{Kim2012,KB}.

For a long interface we choose a real-time kernel with finite exponential moments of all orders. We take \(\widehat p(\nu)=e^{-\beta^2\nu^2}\), so \(p(u)=e^{-u^2/(4\beta^2)}/\sqrt{4\pi\beta^2}\). Writing \(\tau_v^{H_s}(V)=e^{ivH_s}Ve^{-ivH_s}\), we obtain by Fourier inversion and a contour shift (Lemma~\ref{st:gen})
\begin{align}
 K_s&=-\int_{\R}du\,p(u)\int_0^u dv\,\tau_v^{H_s}(V),\label{m:k}\\
 \eta_s&=i\int_{\R}du\,p(u-i\beta/2)\int_0^u dv\,\tau_v^{H_s}(V).
 \label{m:eta}
\end{align}
A subscript \(r\) denotes restriction of the Hamiltonian to \(N_r\). The full and restricted updates from \(s\) to 1 are
\begin{equation}
 F_s=\bar\Phi_1\bar\Phi_s^{-1},\qquad
 P_s=\bar\Phi_{r,1}\bar\Phi_{r,s}^{-1}.
 \label{m:FP}
\end{equation}
Thus \(F_s e^{-\beta H_s}F_s^\dagger=e^{-\beta H}\). How accurate is the local factor \(P_s\) on the same input?

\subsection{A local Gibbs update}
\begin{result}[Gibbs update]\label{res:2}
For a one-dimensional interface, fixed \(\beta,\mu>0\), and all \(s,r\),
\begin{align}
 \|P_sF_s^{-1}-\id\|
 &\le e^{C_\mu(1-s)g e^{-\mu r}}-1,\label{m:ratio}\\
 \frac12\left\|\rho-\frac{P_s\rho_sP_s^\dagger}
 {\tr(P_s\rho_sP_s^\dagger)}\right\|_1
 &\le C_\mu(1-s)g e^{-\mu r},\label{m:state}\\
 \left|\log\frac{Z}{Z_s}-\log\tr(\rho_sP_s^\dagger P_s)\right|
 &\le 2C_\mu(1-s)g e^{-\mu r}.\label{m:free}
\end{align}
The constant \(C_\mu\) is independent of the volume, \(r,s\), and \(g\).
\end{result}
The input in Eq.~\eqref{m:state} is the full Gibbs state. At \(s=0\), Eq.~\eqref{m:free} gives the free-energy cost of joining the two halves from their marginals on \(N_r\), up to the indicated error divided by \(\beta\). The normalized operation in Eq.~\eqref{m:state} is generally nonlinear and is distinct from the recovery channel in Eq.~\eqref{m:recovery}.

To prove the theorem, we differentiate the product in Eq.~\eqref{m:ratio}. Since \(P_s'=-P_s\eta_{r,s}\),
\begin{align}
 \partial_s(P_sF_s^{-1})&=P_s(\eta_s-\eta_{r,s})P_s^{-1}(P_sF_s^{-1}).
 \label{m:Y}
\end{align}
We take the contribution of \(v_e\) to \(\eta_s-\eta_{r,s}\) and project it onto \(X_e[n]\) using the normalized partial trace. By the Lieb--Robinson bound~\cite{LR,NSY} and Gaussian integration, the difference of successive projections is bounded by \(C_a\|v_e\|e^{-a\max(n,r)}\) for every fixed \(a>0\) and occupies \(O(1+n)\) consecutive positions along the interface. In the expansion of the conjugation by \(P_s\), an interaction enlarging this interval must touch one of its endpoints~\cite{Araki,Perez}. Hence the sum of such interactions, weighted exponentially in the added length, is bounded independently of the cut length. Resumming the interactions inside the interval costs at most \(Ce^{bn}\), with \(b\) fixed before \(a\) is chosen (Lemma~\ref{st:interlemma}). Thus
\begin{align}
 \|P_s(\eta_s-\eta_{r,s})P_s^{-1}\|
 &\le C_a g\sum_{n\ge0} e^{bn-a\max(n,r)}\nonumber\\
 &\le C_\mu g e^{-\mu r} \quad (a>b+\mu).
 \label{m:generator}
\end{align}
Integrating Eq.~\eqref{m:Y} from \(1\) to \(s\) gives Eq.~\eqref{m:ratio}. For the other two bounds, let \(M_s=P_sF_s^{-1}e^{-\beta H/2}\), so that \(M_sM_s^\dagger=P_se^{-\beta H_s}P_s^\dagger\). Applying Eq.~\eqref{m:Y} to \(M_s\) bounds both \(\|\partial_s(M_s/\|M_s\|_2)\|_2\) and \(|\partial_s\log\|M_s\|_2|\) by the right-hand side of Eq.~\eqref{m:generator}. Integrating gives Eqs.~\eqref{m:state} and \eqref{m:free} (Appendix~\ref{app:normalize}).

\section{From the Gibbs update to conditional mutual information}\label{main:proof}
Yang~\cite{Yang} compared the Gibbs state with the product state obtained by cutting at \(A\mid BC\), asking how much harder it becomes to distinguish the two states when \(C\) is discarded. We instead move the cut inside \(B\) and rotate the coupled state. Let \(Q=U_1^\dagger\) and \(Q_r=U_{r,1}^\dagger\). For \(\omega=Q\rho Q^\dagger\) and \(\sigma=\sigma_{AB_1}\otimes\sigma_{B_2C}\), Yang's comparison gives
\begin{align}
 \delta&=D(\omega\Vert\sigma)-D(\omega_{AB}\Vert\sigma_{AB})\nonumber\\
 &=I(A:C\mid B)_\omega+D(\omega_{BC}\Vert\sigma_{BC})
       -D(\omega_B\Vert\sigma_B)\nonumber\\
 &\ge I(A:C\mid B)_\omega ,
 \label{m:loss}
\end{align}
where \(D(\omega\Vert\sigma)=\tr[\omega(\log\omega-\log\sigma)]\). We recast Yang's resolvent formula~\cite{Yang,Carlen} as a weighted least-squares problem. For \(z>0\), let \(C_z\) solve the linear equation \(\sigma C_z+zC_z\omega=\omega-\sigma\). How closely can an operator on \(AB\) approximate \(C_z\)? The integrated minimum error is precisely the loss,
\begin{align}
 \delta=\int_0^\infty\!\frac{dz}{(1+z)^2}\min_X\big[&
 \|\sqrt\sigma(C_z-X)\|_2^2\nonumber\\[-2pt]
 &+z\|(C_z-X)\sqrt\omega\|_2^2\big].
 \label{m:min}
\end{align}
The minimum runs over operators on \(AB\), extended by the identity on \(C\), and \(\|\cdot\|_2\) denotes the Hilbert--Schmidt norm.

With \(U(w)=\sigma^{iw}\omega^{-iw}\), Yang's Fourier representation [Eqs.~(3.16) and (3.17) of Ref.~\cite{Yang}] becomes
\begin{equation}
 C_z=\frac{i(1+z)}{2z}\int_{\R}dt\,z^{-it}
          \frac{U(t)-\id}{\sinh(\pi t)} .
 \label{m:fourier}
\end{equation}
Here our estimate departs from Yang's. Bounding each \(z\) separately led to a moment estimate exponential in the boundary strength~\cite{Yang}. We instead keep the phase \(z^{-it}\) and integrate first. Replacing \(U\) by a single family \(W_{AB}\) in Eq.~\eqref{m:fourier} defines a trial \(X\) for every \(z\). We take \(W_{AB}(0)=\id\) and \(W_{AB}\) bounded on the strip \(0\le\operatorname{Im}w\le1/2\) and holomorphic in a neighborhood of it. With \(E=U-W_{AB}\), Plancherel's identity in \(\log z\) gives
\begin{align}
 \delta\le\frac{\pi}{2}\int_{\R}dt\,
 \bigg[\frac{\|E(t)\sqrt\omega\|_2^2}{\sinh^2(\pi t)}
 +\frac{\|\sqrt\sigma E(t+i/2)\|_2^2}{\cosh^2(\pi t)}\bigg].
 \label{m:two}
\end{align}
The two terms in Eq.~\eqref{m:min} differ by a power of \(z\). The resulting factor \(z^{-1/2}\) in the Fourier amplitude for the left weight shifts the integration contour to \(t+i/2\). On this line, \(\sqrt\sigma U(t+i/2)=U(t)\sqrt\omega\) has unit Hilbert--Schmidt norm, and factoring it out on the left gives
\begin{equation}
 \|\sqrt\sigma E(w)\|_2\le\|\id-U(w)^{-1}W_{AB}(w)\|,
 \quad w=t+i/2 .
 \label{m:relative}
\end{equation}

For \(h_{0,r}=(H_0)_{N_r}\) and \(h_r=h_{0,r}+V\), consider the local approximation
\begin{equation}
 u_r(w)=(Z/Z_0)^{iw}e^{-i\beta w h_{0,r}}
         Q_r e^{i\beta w h_r}Q_r^\dagger .
 \label{m:trial}
\end{equation}
Keeping the full partition-function ratio in both families gives \(U(i/2)=(Z/Z_0)^{-1/2}F_0^\dagger Q^\dagger\) and hence
\begin{equation}
 U(i/2)^{-1}u_r(i/2)=Q(P_0F_0^{-1})^\dagger Q_r^\dagger .
 \label{m:order}
\end{equation}
The error at \(w=i/2\) is thus bounded by \(\|P_0F_0^{-1}-\id\|+\|Q-Q_r\|\). For \(t\ne0\) on the upper line, we apply the interval estimate to each time-evolved term of \(H_0-h_{0,r}\), whose initial support reaches outside \(N_r\). On the real axis, we compare \(QHQ^\dagger-H_0\) with \(Q_r h_r Q_r^\dagger-h_{0,r}\). Summing the Lieb--Robinson tails gives
\begin{align}
 \|U(t)-u_r(t)\|&\le C G^2|t|e^{-\mu r+v|t|},\nonumber\\
 \|\sqrt\sigma[U(w)-u_r(w)]\|_2
 &\le e^{C G^2(1+|t|)e^{-\mu r+v|t|}}-1 ,
 \label{m:dynamic}
\end{align}
where \(w=t+i/2\) and \(C,\mu,v>0\) are independent of the system size. After squaring, the factor \(|t|\) on the real axis cancels the singularity at zero in Eq.~\eqref{m:two}.

\subsection{The long-time contribution}
We take \(T=\mu r/[2(v+1)]\). For \(T\ge2\) and \(CG^2e^{-\mu r/2}\le1\), the exponent in the second line of Eq.~\eqref{m:dynamic} is at most one up to time \(T\). At longer times, the bound \(\|\sqrt\sigma u_r(t+i/2)\|_2\le e^M\), \(M=C_\beta G\), would reintroduce an exponential dependence on \(g\). The variational formula, however, allows us to modify the trial on both lines simultaneously. We set \(W_{AB}(w)=a(w)u_r(w)\), with
\begin{equation}
 a(w)=\exp\!\left[-\frac{M}{\cosh T-1}
 \left(\frac{\cosh(w-i/4)}{\cos(1/4)}-1\right)\right].
 \label{m:cutoff}
\end{equation}
On both lines, \(|a|=\exp[-M(\cosh t-1)/(\cosh T-1)]\). Thus \(|a|\le e^{-M}\) beyond \(T\), whereas \(|1-a|\le CM|t|e^{-T/2}\) up to \(T/2\). In between, both weighted errors are bounded by a constant and the integration weights decay as \(e^{-2\pi|t|}\). Substituting into Eq.~\eqref{m:two} gives
\begin{equation}
 \delta\le C\big(G^4e^{-\mu r}+M^2e^{-T}+e^{-\pi T}\big).
 \label{m:end}
\end{equation}
Finally, \(Q_r\) acts only on \(B\) and leaves the CMI invariant. Since \(\|Q-Q_r\|\le C_\beta g e^{-\mu r}\), continuity of conditional entropy~\cite{Winter}, applied to \(S(A\mid B)-S(A\mid BC)\) or with \(A,C\) exchanged, bounds the change of the CMI by \(C_\beta(1+\log d_*)G e^{-\mu r/2}\). Together with Eq.~\eqref{m:loss}, this proves Eq.~\eqref{m:main}. When either condition fails, \(I\le 2\beta g\) in Eq.~\eqref{m:area} suffices after adjusting the constants (Appendix~\ref{app:widths}).

\section{A planar cut in three dimensions}\label{main:limit}
The proof of Theorem~\ref{res:2} bounds the amplification of each local term in Eq.~\eqref{m:Y}. Could the same argument work for a planar cut in three dimensions? We insert a one-site operator \(O\) at coupling \(s\). Since the unperturbed amplitude \(F_s e^{-\beta H_s/2}\) has Hilbert--Schmidt norm \(\sqrt Z\), the relative response satisfies
\begin{equation}
 \frac{\|F_s O e^{-\beta H_s/2}\|_2}{\sqrt Z}
 \le \|F_s O F_s^{-1}\|.
 \label{m:insert}
\end{equation}
For a one-dimensional interface, the right side is at most \(C_\beta\|O\|\). We embed Bouch's lattice tree~\cite{Bouch,Tasaki} in a planar QBP update for which even the left side diverges.

\begin{result}[Divergent QBP response]\label{res:3}
There are finite-range spin systems in three dimensions with a planar cut, bounded local strength, and \(g=n\to\infty\) for which a one-site Pauli operator \(O\) satisfies, in the Gaussian gauge,
\begin{equation}
 \frac{\|F_s O e^{-\beta H_s/2}\|_2}{\sqrt Z}
 \ge\left[\frac{\beta(1-s)}{\sqrt2\,C_T}\right]^n ,
 \qquad 0\le s<1 ,
 \label{m:bouch}
\end{equation}
where \(C_T>1\) is a numerical constant. Thus, at fixed \(s<1\), the response grows exponentially in \(n\) for \(\beta>\sqrt2\,C_T/(1-s)\).
\end{result}

Choose a rooted tree in the square lattice with \(n\) edges that can be grown from its root in at least \(n!/C_T^n\) orders~\cite{Bouch,Tasaki}, and put \(O=X_{\rm root}\). For each edge \(e\) from parent \(u\) to child \(v\), place an auxiliary spin \(Z'_e\) directly above \(v\). Cut between the two layers and set
\begin{align}
 K&=\sum_{e=(u,v)} Z_u X_v,\qquad
 H_0=-K+\sum_e(\id-Z'_e),\nonumber\\
 V&=\sum_{e=(u,v)}Z_u X_v Z'_e .
 \label{m:tree}
\end{align}
Since \(H=\sum_e(\id-Z_u X_v)(\id-Z'_e)\ge0\), the active spins give \(Z\le2^{2n+1}\). QBP preserves each \(Z'_e\). In the sector with all \(Z'_e=+1\), \(H_s=-(1-s)K\) commutes with \(V=K\), and Eq.~\eqref{m:filters} at \(\nu=0\) gives \(\eta_s=-\beta K/2\). The inserted amplitude in this sector is therefore exactly the imaginary-time evolution
\begin{equation}
 F_s O e^{-\beta H_s/2}
 = e^{-\beta(1-s)K/2} O e^{\beta(1-s)K/2}.
 \label{m:tree-sector}
\end{equation}
In the \(n\)-fold nested commutator of \(K\) with \(O\), each growth order gives the same Pauli string with coefficient \(2^n\), and no other order reaches all vertices. Keeping the corresponding positive term in the expansion of the squared Hilbert--Schmidt norm gives Eq.~\eqref{m:bouch} (Appendix~\ref{sec:bouch}).

Every interaction lies in \(N_0\), so \(P_s=F_s\) for every \(r\). Theorem~\ref{res:3} rules out a uniform bound for \emph{arbitrary} one-site errors, even though the actual truncation error vanishes.

\section{Discussion}
On a square of side \(L\), two marginals overlapping on a strip of width \(O(\log L)\) determine the equilibrium state up to a vanishing trace distance (Theorem~\ref{res:1}). A QBP filter on this strip joins two uncoupled Gibbs states, and its normalization gives the free-energy cost of joining them (Theorem~\ref{res:2}). Both results hold even at a thermal critical point.

Why does the dimension of the interface matter for the quasi-locality of QBP? Multiply the generator of \(F_s\) or \(P_s\) by \(z\in\mathbb C\). For local insertions of bounded support and unit norm, a uniform operator-norm bound on the conjugation in Eq.~\eqref{m:insert} is equivalent to uniform absolute convergence of its commutator series (Lemma~\ref{lem:complex}), where uniformity is in the system size, the insertion, and \(s\) on every disk \(|z|\le R\). For a constant Hermitian generator, the series gives the usual complex-time evolution. Grouping spins along the interface gives a chain, on which an interval can grow only at its two ends, so the complex-time argument~\cite{Araki,Perez} applies even to our varying generator. At \(z=1\) the resulting bound grows at most exponentially with the length of the interval, and the decay of the generator error in Eq.~\eqref{m:generator} compensates for this growth, giving Theorem~\ref{res:2}.

In three dimensions, a planar cut can accommodate the branching in Bouch's counterexample~\cite{Bouch}. Theorem~\ref{res:3} shows that even the Gibbs weight need not suppress the resulting amplification, yet \(P_s=F_s\) there. Extending this QBP proof to three or more dimensions would require controlling the specific error \(\eta_s-\eta_{r,s}\) in Eq.~\eqref{m:Y} even when arbitrary local errors are strongly amplified.

\paragraph{Note added.}
In the course of this work, we found a separate proof of global Markovianity for finite-range quantum spin systems in arbitrary spatial dimension at every positive temperature~\cite{NKprep}. We present the two-dimensional argument here because the improved quasi-locality bounds for QBP and the limitation in Theorem~\ref{res:3} are of independent interest.

\section*{Acknowledgments}
\begingroup
\frenchspacing\rightskip=0pt plus 1.5em
This work was supported by the RIKEN Hakubi Fellows Program. T.~K. is supported by the Japan Science and Technology Agency through its Exploratory Research for Advanced Technology program (JST ERATO Grant Number \mbox{JPMJER2302}) and by JSPS KAKENHI Grant Numbers JP23K25796, JP25K24674, JP26K00019, JP26K00020, and JP26H02015.\par\endgroup

\Needspace{8\baselineskip}
\section*{Author contributions and use of AI}
Both authors contributed equally to this work.

We used OpenAI's ChatGPT, including Codex, to develop the proofs, prepare the manuscript, and adapt its layout for Quantum. We used GPT-6.1 Sol to explore QBP gauges and the reduction to a chain, and GPT-6 Astra to check the modified QBP derivation. We used GPT-6.2 Astra, GPT-6.2 Sol, and GPT-6.3 Astra to reconstruct and check proofs, compare prior results, draft and translate the text, prepare figures, and write the numerical check of Theorem~\ref{res:3}. We also used Claude Fable 5.2 to polish the English prose. The authors take responsibility for the results and their presentation.

\begingroup
\renewcommand{\bibfont}{\small\raggedright}

\endgroup

\onecolumn
\newpage
\begingroup
\makeatletter
\renewcommand*\l@section[2]{\addvspace{1pt}{\bfseries\@dottedtocline{1}{0em}{2.1em}{#1}{#2}}}
\renewcommand*\l@subsection{\@dottedtocline{2}{2.1em}{2.6em}}
\makeatother
\fontsize{9}{9.6}\selectfont
\pdfbookmark[1]{Contents}{contents}
\tableofcontents
\endgroup

\clearpage
\appendix
\allowdisplaybreaks[2]
\setlength{\jot}{4pt}
\addtocontents{toc}{\protect\addvspace{5pt}}
\section{Overview of the proofs}\label{sec:overview}
\begin{figure}[h!]
\centering
\begingroup
\definecolor{roadInk}{RGB}{27,53,78}
\definecolor{roadCMI}{RGB}{34,82,127}
\definecolor{roadQBP}{RGB}{9,104,100}
\definecolor{roadLimit}{RGB}{155,72,32}
\hypersetup{linkcolor=roadInk}
\begin{tikzpicture}[x=1cm,y=-1cm,inner sep=0pt,outer sep=0pt,
 font=\small,route/.style={line width=.85pt,rounded corners=2.5pt,-{Stealth[length=2.6mm,width=1.8mm]}},
 every node/.style={text=roadInk}]
% Section label, x, y, width, height, color, heading, content.
\newcommand{\proofstep}[8]{%
 \begin{scope}[shift={(#2,#3)}]
 \path[draw=#6!74,fill=#6!4,line width=.55pt] (0,0) rectangle (#4,#5);
 \fill[#6] (0,0) rectangle (#4,.67);
 \node[anchor=west,text=white,font=\small\bfseries] at (.23,.335)
   {\hyperref[#1]{\textcolor{white}{\ref*{#1}\quad #7}}};
 \node[anchor=east,text=white,font=\footnotesize] at (#4-.21,.335)
   {\hyperref[#1]{\textcolor{white}{p.~\pageref*{#1}}}};
 \node[align=center,text width=#4cm-0.36cm] at (#4/2,{(#5+.67)/2}){#8};
 \end{scope}}
\proofstep{sec:setup}{0}{0}{16.0}{1.98}{roadInk}
 {Cutting the interaction}
 {\(H=H_0+V,\quad V=\sum_e v_e,\quad g=\sum_e\|v_e\|,\quad N_r=\bigcup_e X_e[r]\)\\[4pt]
 Order the cut terms along the interface [Eq.~\eqref{eq:labels}]. For the CMI bound, require \(N_r\subseteq B\).}
\proofstep{sec:var}{0}{2.55}{7.72}{2.65}{roadCMI}
 {Relative-entropy loss}
 {Lemma~\ref{lem:resolvent} integrates the least error in\\approximating \(C_z\) by operators on \(AB\).\\[6pt]
 \(I(A:C\mid B)_\omega\le\delta\)}
\proofstep{sec:static}{8.28}{2.55}{7.72}{2.65}{roadQBP}
 {Gaussian QBP}
 {Lemmas~\ref{st:gen}--\ref{st:comparison} control the rotation and the\\growth of an operator along the interface.\\[6pt]
 \(\Phi^{-1}\Phi_r=(P_0F_0^{-1})^\dagger\)}
\proofstep{sec:zint}{0}{5.84}{7.72}{2.65}{roadCMI}
 {Integrating over \(z\)}
 {Lemmas~\ref{lem:rs-fourier} and \ref{lem:two-lines} use Fourier analysis in\\\(\log z\) to express the error on two lines.\\[6pt]
 \(w=t,\qquad w=t+i/2\)}
\proofstep{sec:dynamics}{8.28}{5.84}{7.72}{2.65}{roadQBP}
 {Local approximation}
 {Lemmas~\ref{dy:upperlemma} and \ref{dy:real-lemma} bound the errors of the same\\local approximation on both lines.\\[6pt]
 \(U(i/2)^{-1}u_r(i/2)=Q\Phi^{-1}\Phi_r Q_r^\dagger\)}
\proofstep{sec:window}{0}{9.62}{7.72}{2.80}{roadCMI}
 {Long times}
 {Lemmas~\ref{lem:cutoff} and \ref{lem:loss} suppress the long-time tail\\on both lines with one analytic function.\\[6pt]
 \(W_{AB}(w)=a(w)u_r(w)\)}
\proofstep{sec:qbp-result}{8.28}{9.62}{7.72}{2.80}{roadQBP}
 {Theorem~\ref*{thm:qbp} \enspace Gibbs update}
 {Control the conjugated generator error to bound\\the trace distance and the free-energy error.\\[6pt]
 \(\|P_s(\eta_s-\eta_{r,s})P_s^{-1}\|\le C_\mu g e^{-\mu r}\)}
\proofstep{sec:finish}{0}{13.27}{7.72}{2.92}{roadCMI}
 {Theorem~\ref*{thm:main} \enspace CMI decay}
 {Undo the rotation using Lemma~\ref{lem:continuity}.\\Lemma~\ref{lem:strip-recovery} gives recovery on the square.\\[6pt]
 \(I(A:C\mid B)_\rho\le C_\beta L^4e^{-c_\beta R}\)}
\proofstep{sec:bouch}{8.28}{13.27}{7.72}{2.92}{roadLimit}
 {Theorem~\ref*{thm:bouch} \enspace Planar interface}
 {Lemma~\ref{lem:bo-tree} gives a growing response on a tree.\\The actual truncation is exact [Eq.~\eqref{bo:exact}].\\[6pt]
 \(a_s(O_n)\longrightarrow\infty,\qquad P_s=F_s\)}
\draw[route,roadCMI] (3.86,1.98)--(3.86,2.55);
\draw[route,roadQBP] (12.14,1.98)--(12.14,2.55);
\draw[route,roadCMI] (3.86,5.2)--(3.86,5.84);
\draw[route,roadQBP] (12.14,5.2)--(12.14,5.84);
\draw[route,roadCMI] (3.86,8.49)--(3.86,9.62);
\draw[route,roadQBP] (12.14,8.49)--(12.14,9.05)--(6.55,9.05)--(6.55,9.62);
\draw[route,roadQBP] (16,3.9)--(16.51,3.9)--(16.51,10.93)--(16,10.93);
\draw[route,roadCMI] (3.86,12.42)--(3.86,13.27);
\draw[route,roadLimit,dashed] (12.14,12.42)--(12.14,13.27);
\node[anchor=west,text=roadLimit,font=\footnotesize] at (12.42,12.84){Test of Lemma~\ref{lem:complex}};
\end{tikzpicture}
\endgroup
\caption{Roadmap of the proofs. Solid arrows indicate inputs to the proofs. The dashed arrow marks the change from the actual generator error to an arbitrary local insertion. Appendix~\ref{sec:bouch} tests the latter at sufficiently low positive temperature. Click a heading to open the corresponding appendix. ChatGPT assisted with the TikZ code.}
\label{fig:roadmap}
\end{figure}
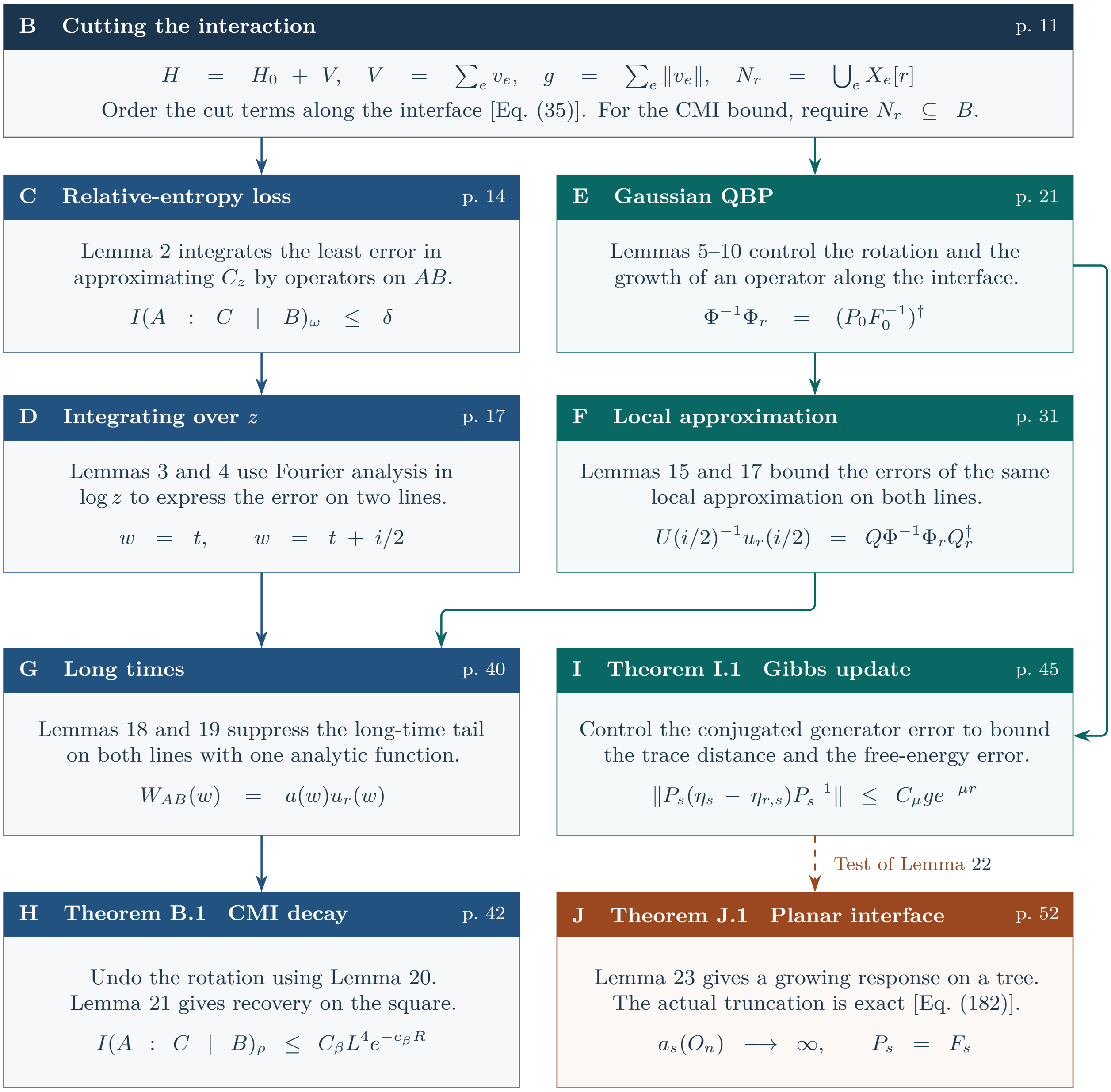

Theorems~\ref{thm:main}, \ref{thm:qbp}, and \ref{thm:bouch} give the full statements of Theorems~\ref{res:1}, \ref{res:2}, and \ref{res:3}, respectively. Figure~\ref{fig:roadmap} shows which estimates enter each proof.

Consider two macroscopic spin systems in joint thermal equilibrium. What information is lost if we erase the interior of one of them? Conversely, if we first decouple the systems, how deep into each one must we act to restore their joint equilibrium state? These questions concern different operations: the first asks for a recovery channel, and the second for a Gibbs update by quantum belief propagation (QBP).

We consider two-dimensional systems with finite-range interactions at fixed \(0<\beta<\infty\). We write \(H=H_0+V\), where \(V\) collects the interactions that cross a cut, and let \(g\) be the sum of their norms and \(N_r\) the radius-\(r\) neighborhood of their supports. In Theorems~\ref{thm:main} and \ref{thm:qbp}, the cut terms are ordered along a chain or cycle as in Eq.~\eqref{eq:labels}: each label carries bounded strength, and the radius-\(n\) neighborhood of each cut term spans \(O(1+n)\) consecutive labels. For a vertical cut of a square lattice, the rows provide such labels. We make no assumption on the decay of spin correlations.

\medskip
\noindent\textit{Global Markovianity.}\quad
We partition the whole lattice into \(A,B,C\) such that \(N_r\subseteq B\) and the cut separates \(A\) from \(C\). With \(G=1+\beta g\) and \(d_*=\min\{\dim\mathcal H_A,\dim\mathcal H_C\}\), Theorem~\ref{thm:main} gives
\[
 I(A:BC)_\rho-I(A:B)_\rho=I(A:C\mid B)_\rho
 \le C_\beta\big[G^4+(1+\log d_*)G\big]e^{-c_\beta r}.
\]
On an \(L\times L\) square with a strip \(B\) of \(R\) columns, the two terms in the brackets scale at most as \(L^4\) and \(L^3\), so that \(I(A:C\mid B)_\rho\le C_\beta L^4e^{-c_\beta R}\) after adjusting the constants. If \(R\) is a sufficiently large multiple of \(\log L\), a channel on \(B\) recovers \(C\) with an error that is inverse polynomial in \(L\) (Lemma~\ref{lem:strip-recovery}).

\medskip
\noindent\textit{Quasi-locality of QBP.}\quad
For this question a bipartition suffices. Let \(\rho_s=e^{-\beta(H_0+sV)}/Z_s\), \(\rho=\rho_1\), and \(Z=Z_1\). We denote the exact and restricted Gaussian QBP factors from \(s\) to \(1\) by \(F_s,P_s\) [Eq.~\eqref{qp:factors}]. For each fixed \(\mu>0\), Theorem~\ref{thm:qbp} gives
\[
 \max\left\{
 \frac12\left\|\rho-\frac{P_s\rho_sP_s^\dagger}{\tr(P_s\rho_sP_s^\dagger)}\right\|_1,\
 \frac12\left|\log\frac Z{Z_s}-\log\tr(\rho_sP_s^\dagger P_s)\right|\right\}
 \le C_\mu(1-s)g e^{-\mu r}.
\]
The first estimate uses the full input state, whereas the second needs only its marginal on \(N_r\). To avoid an exponential cost in \(g\), we differentiate \(P_sF_s^{-1}\), so that only the difference of the generators undergoes nonunitary conjugation. Because an interval of labels can grow only at its endpoints, this conjugation is bounded independently of the cut length.

\medskip
\noindent\textit{How the proofs meet.}\quad
For the conditional mutual information (CMI), we integrate the resolvent formula for the loss of relative entropy before estimating the spatial errors (Lemma~\ref{lem:two-lines}). With \(\Phi=F_0^\dagger\) and \(\Phi_r=P_0^\dagger\), the relative error on the upper edge of the resulting strip contains \(\Phi^{-1}\Phi_r=(P_0F_0^{-1})^\dagger\) at zero real time. Lemma~\ref{lem:cutoff} suppresses the long-time contribution, and the factor \(\log d_*\) enters only when we undo a unitary rotation [Eq.~\eqref{fin:combine}].

\medskip
\noindent\textit{Complex-time evolution and the counterexample.}\quad
Lemma~\ref{lem:complex} identifies the convergence needed for stability under arbitrary insertions. For an ordered cut, the commutator series converges uniformly in the volume on every bounded disk of the complex parameter that multiplies the interface generator. A planar cut in three dimensions, by contrast, can support a branching tree, whose imaginary-time evolution makes the Gibbs-weighted response to a one-site insertion diverge at a sufficiently low fixed temperature (Theorem~\ref{thm:bouch}). Yet \(F_s=P_s\) in this example. The challenge in higher dimensions is therefore to estimate the actual QBP errors without assuming stability under arbitrary insertions.

\clearpage
\subsection{Roadmap of the proofs}
The proof of Theorem~\ref{thm:main} needs both a formula for the information lost on tracing out \(C\) and a local approximation to the Gibbs update. These two ingredients are combined in Appendix~\ref{sec:window}. Readers interested only in the proof of Theorem~\ref{thm:qbp} can go from Appendix~\ref{sec:setup} to Appendix~\ref{sec:static} and then directly to Appendix~\ref{sec:qbp-result}.

\clearpage
\section{The cut and the global Markov bound}\label{sec:setup}
\subsection{Finite-range interactions and the width of the buffer}
Let \(\Lambda=A\sqcup B\sqcup C\) be the entire finite spin system, equipped with the lattice metric \(d\) in units of the lattice spacing. The on-site Hilbert spaces have dimension at most \(d_0\). We write \(X[n]=\{y\in\Lambda:d(y,X)\le n\}\) and extend all subsystem operators by the identity. The local interactions and the metric balls satisfy
\begin{align}
 H&=\sum_X h_X,\qquad h_X=h_X^\dagger,\qquad
  \diam X\le R_0,\qquad \sup_{x\in\Lambda}\sum_{X\ni x}\norm{h_X}\le J, \nonumber\\
 |\{x\}[n]|&\le v_0(1+n)^2,\qquad x\in\Lambda,\quad n=0,1,\ldots .\label{eq:local-data}
\end{align}
Here \(R_0\ge1\) is an integer, \(X\) is the support of the term, and \(\norm{\cdot}\) denotes the operator norm. In particular, \(|X|\le v_0(1+R_0)^2\). Define \(H_Y=\sum_{X\subseteq Y}h_X\). We omit scalar terms, which cancel in the Gibbs state. We split \(B=B_1\sqcup B_2\) and remove every term that meets both \(AB_1\) and \(B_2C\), where juxtaposition denotes the union of disjoint regions. Denoting the removed terms by \(v_e\), with \(X_e=\supp v_e\), we have
\begin{align}
 H_0&=H_{AB_1}+H_{B_2C},\qquad H_s=H_0+sV,\qquad H=H_1,
 & V&=\sum_e v_e,\qquad g=\sum_e\norm{v_e},\nonumber\\
 \sigma&=e^{-\beta H_0}/Z_0=\sigma_{AB_1}\otimes\sigma_{B_2C},
 &\rho&=e^{-\beta H}/Z,\qquad Z_s=\tr e^{-\beta H_s},\quad Z=Z_1 .\label{eq:cut}
\end{align}
The collar of radius \(r\) is \(N_r=\bigcup_e X_e[r]\). We choose a nonnegative integer \(r\) for which \(N_r\subseteq B\), which ensures that a rotation supported in \(N_r\) acts inside each of \(AB,BC,B,ABC\). Restricting to \(N_r\) always means retaining the terms whose entire support lies in \(N_r\). In particular, \(h_{0,r}=(H_0)_{N_r}\) and \(h_r=H_{N_r}=h_{0,r}+V\).

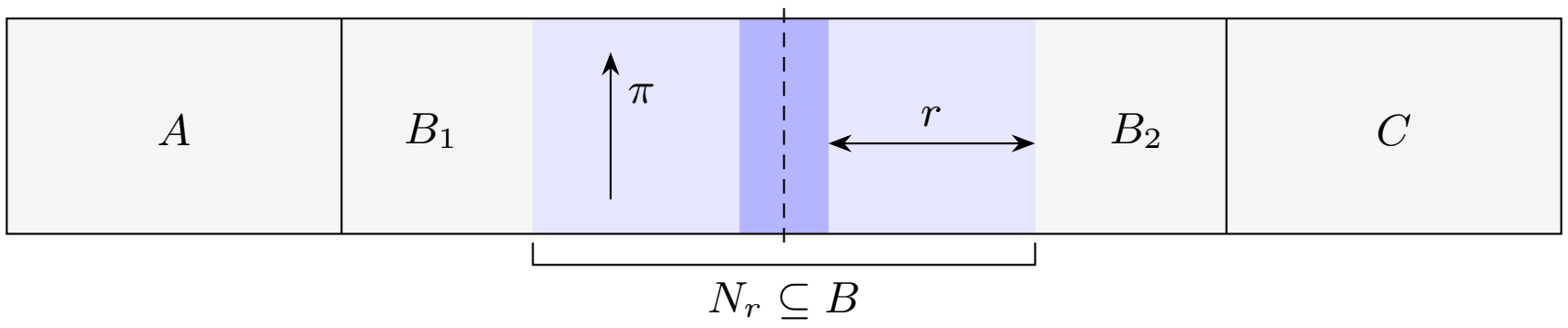
\begin{figure}[htb]
\centering
\begin{tikzpicture}[x=.86cm,y=.62cm,>=Stealth,font=\small]
\fill[black!4] (0,0) rectangle (13,2.5);
\fill[blue!10] (4.4,0) rectangle (8.6,2.5);
\fill[blue!29] (6.13,0) rectangle (6.87,2.5);
\draw (0,0) rectangle (13,2.5);
\draw (2.8,0)--(2.8,2.5) (10.2,0)--(10.2,2.5);
\draw[densely dashed] (6.5,-.1)--(6.5,2.65);
\node at (1.4,1.2){$A$};\node at (3.55,1.2){$B_1$};
\node at (9.45,1.2){$B_2$};\node at (11.6,1.2){$C$};
\draw[<->] (6.87,1.05)--(8.6,1.05) node[midway,above]{$r$};
\draw[->] (5.05,.4)--(5.05,2.11) node[pos=.72,right]{$\pi$};
\draw (4.4,-.1)--(4.4,-.36)--(8.6,-.36)--(8.6,-.1);
\node[below] at (6.5,-.36){$N_r\subseteq B$};
\end{tikzpicture}
\caption{A straight cut through \(B\). The dark band depicts the union of the supports \(X_e\). The distance \(r\) is measured outward from these supports. The row label \(\pi\) increases in the vertical direction. ChatGPT assisted with the TikZ code.}\label{fig:cut}
\end{figure}

\subsection{A one-dimensional ordering along the cut}\label{sec:ordering}
For a vertical cut, imagine grouping all spins in a row into one site of a chain and assigning each cut term to a row that it meets. The sum of the norms assigned to any one row then stays bounded as the lattice grows, and an operator that spreads a distance \(n\) from a cut term can reach only \(O(1+n)\) consecutive rows around the assigned row. These are the two properties of a one-dimensional interface that we will use.

Let \(\pi\) map the sites of \(\Lambda\) to a finite chain or cycle with graph distance \(d_{\rm ch}\). For each \(X_e\), we choose a label \(u_e\). We assume that there exist common nonnegative integers \(\ell_n\) and constants \(c_0,c_1,J_\partial\), uniform in the volume and the cut length, such that
\begin{align}
 \pi(X_e[n])&\subseteq \{u:d_{\rm ch}(u,u_e)\le\ell_n\},\qquad
 2\ell_n+1\le c_0+c_1n, \nonumber\\
 \sup_u\ \sum_{e:\,u_e=u}\norm{v_e}&\le J_\partial .\label{eq:labels}
\end{align}
A ball that covers a cycle is the whole cycle. Grouping sites with the same label into a tensor factor places every operator supported on \(X_e[n]\) in an interval of at most \(c_0+c_1 n\) labels. Conversely, for a fixed \(n\) and label \(u\), at most \(2\ell_n+1\) distinct centers can have an interval containing \(u\). Thus the fiber dimensions may grow while the total strength seen at one label remains controlled.

\noindent\textit{Straight cuts and staircases.}\quad
Consider a rectangle in the square lattice with graph distance. Cut between columns \(f(y)\) and \(f(y)+1\) in row \(y\), with \(|f(y+1)-f(y)|\le b\) for a fixed integer \(b\ge1\). A constant \(f\) gives Fig.~\ref{fig:cut}. A staircase taking one step to the right every other row also allows \(b=1\). Put \(\pi(x,y)=y\). Choose sites \((x,y),(x',y')\) of \(X_e\) on the left and right, respectively, and set \(u_e=y\). Then
\begin{align*}
 0\le f(y)-x
 &\le f(y)-f(y')+x'-x-1
 \le b|y-y'|+|x'-x|-1\le bR_0-1,\\
 \sum_{e:\,u_e=y}\|v_e\|
 &\le\sum_{x=f(y)-bR_0+1}^{f(y)}
       \sum_{X\ni(x,y)}\|h_X\|\le bR_0J .
\end{align*}
The outer sum includes only columns of the lattice. Every site in \(X_e[n]\) is within distance \(R_0+n\) of \((x,y)\). Thus \(\ell_n=R_0+n\) and \(J_\partial=bR_0J\) suffice. The same proof applies on a cylinder with periodic rows, using the cyclic row distance and imposing the step bound also across the seam.

\noindent\textit{A closed square contour.}\quad
Separate an \(L\times L\) block of sites, \(L\ge2\), from its exterior in an open square lattice. Label its perimeter sites in cyclic order and let \(\pi(z)\) be a nearest perimeter site to \(z\), breaking ties arbitrarily. For perimeter sites \(p,q\), \(d_{\rm ch}(p,q)\le2d(p,q)\). Indeed, the distances agree on the same or adjacent sides. On opposite sides, \(d_{\rm ch}(p,q)\le2(L-1)\) and \(d(p,q)\ge L-1\). Choose \(x\in X_e\) in the block and put \(u_e=\pi(x)\). Since \(X_e\) also reaches the exterior, \(d(x,u_e)\le R_0\). For \(z\in X_e[n]\),
\begin{align*}
 d_{\rm ch}(\pi(z),u_e)
 &\le2[d(\pi(z),z)+d(z,u_e)]
 \le4d(z,u_e)\le4(n+2R_0),\\
 \sum_{e:\,u_e=u}\|v_e\|
 &\le\sum_{x\in\{u\}[R_0]}\sum_{X\ni x}\|h_X\|\le v_0(1+R_0)^2J .
\end{align*}
Taking \(\ell_n=4(n+2R_0)\) and \(J_\partial=v_0(1+R_0)^2J\) thus works for every \(L\). For the CMI estimate in either example, the buffer \(B\) must also contain \(N_r\).

\noindent\textit{When the ordering fails.}\quad
Condition~\eqref{eq:labels} restricts the geometry even on a square lattice. If \(d(x,X_e)\le n\), then \(d_{\rm ch}(\pi(x),u_e)\le\ell_n\). Summing first over the possible centers gives
\begin{align*}
 \sum_{e:\,d(x,X_e)\le n}\|v_e\|
 &\le\sum_{u:\,d_{\rm ch}(\pi(x),u)\le\ell_n}
                 \sum_{e:\,u_e=u}\|v_e\|
 \le (2\ell_n+1)J_\partial\le (c_0+c_1n)J_\partial,\\
 g&\le (c_0+c_1\lceil\diam\Lambda\rceil)J_\partial .
\end{align*}
For the last line take \(n=\lceil\diam\Lambda\rceil\). Consider an open \(L\times L\times L\) cube with unit-norm nearest-neighbor bonds. A cut parallel to a face gives \(g=L^2\) while the diameter is \(3(L-1)\), violating this necessary condition. The ordering can also fail in two dimensions. On an open \(L\times L\) square with unit-norm nearest-neighbor bonds, place \(m\) vertical strips alternately in \(A\) and \(C\), with strips of \(B\) in between. Each row contains \(m-1\) edge-disjoint paths between successive strips. Every cut \(AB_1\mid B_2C\) crosses at least one bond of each path, so \(g\ge L(m-1)\). Taking all strip widths of order \(\sqrt L\) and \(m\) of order \(\sqrt L\) violates the last bound with fixed constants even though \(d(A,C)\) diverges. Failure of this geometric condition leaves the CMI decay undecided.

\subsection{Theorem and comparison with local Markov bounds}
For any state \(\omega\), let \(S(\omega_Y)=-\tr(\omega_Y\log\omega_Y)\) and \(I(A:C\mid B)_\omega=S(\omega_{AB})+S(\omega_{BC})-S(\omega_B)-S(\omega)\). All logarithms are natural. We use \(\norm{\cdot}_1\) for the trace norm and \(\norm{O}_2=(\tr O^\dagger O)^{1/2}\) for the Hilbert--Schmidt norm.
\begin{theorem}[Global Markov bound]\label{thm:main}
Assume Eqs.~\eqref{eq:local-data} and \eqref{eq:labels}, and choose \(r\) such that \(N_r\subseteq B\). Put \(G=1+\beta g\) and \(d_*=\min\{\dim\mathcal H_A,\dim\mathcal H_C\}\). For every fixed \(0<\beta<\infty\), there are \(C_\beta,c_\beta>0\) such that the Gibbs state in Eq.~\eqref{eq:cut} satisfies
\begin{equation}
 I(A:C\mid B)_\rho
 \le \min\!\left\{2\log d_*,\
 C_\beta\big[G^4+(1+\log d_*)G\big]e^{-c_\beta r}\right\}.
 \label{eq:main}
\end{equation}
The constants depend only on \(\beta,d_0,R_0,J,v_0,c_0,c_1,J_\partial\). If \(g=0\), the CMI vanishes.
\end{theorem}

Two earlier estimates depend differently on the sizes of the regions and of the cut. We write \(D=d(A,C)\) for the separation, to distinguish it from the number of columns in the strip. Under the locality and lattice-growth assumptions of Theorem~4 in the Supplemental Material of Ref.~\cite{Kuwahara}, Kuwahara's bound takes the following form at fixed temperature and sufficiently large \(D\), with constants independent of the volume.
\begin{equation}
 I(A:C\mid B)_\rho
 \le C_\beta\,\dim\mathcal H_{AC}\,(1+D)^{C_\beta}
       \exp[-c_\beta D/\log(2+D)] . \label{eq:prx}
\end{equation}
This estimate follows from the locality of the entanglement Hamiltonian, and the factor \(\dim\mathcal H_{AC}\) can grow exponentially in \(|A|+|C|\). Yang instead cuts the interactions at \(A\mid A^c\). For uniformly bounded finite-range terms with uniformly bounded overlap degree, his Theorem~II.1 gives \cite{Yang}
\begin{equation}
 I(A:C\mid B)_\rho\le C_\beta e^{C_\beta g_{A\mid A^c}-c_\beta D},
 \qquad g_{A\mid A^c}=\sum_{X:X\cap A\ne\varnothing,\,X\cap A^c\ne\varnothing}\norm{h_X}.
 \label{eq:yang-comp}
\end{equation}
Yang bounds the tails of the resolvent integral separately, whereas we perform that integral first. This fixes the Gibbs weight that multiplies the trial error and the order of the two factors in its relative QBP estimate. Moving the cut into \(B\) leaves room for a local approximation on both sides, and the additional assumption in Eq.~\eqref{eq:labels} controls the dependence of this approximation on the cut length. The distance \(r\) in Eq.~\eqref{eq:main} and the separation \(D\) in Eqs.~\eqref{eq:prx} and \eqref{eq:yang-comp} refer to different sets.
\subsection{What the area law controls}
\begin{lemma}[Mutual information across the cut \cite{SSA,Wolf}]\label{lem:area}
For the Gibbs state in Eq.~\eqref{eq:cut}, without the ordering assumption,
\begin{equation}
 0\le I(A:C\mid B)_\rho\le I(AB_1:B_2C)_\rho\le 2\beta\|V\|\le 2\beta g .
 \label{eq:area}
\end{equation}
\end{lemma}
\begin{proof}
For any state, we write \(I(X:Y)=S_X+S_Y-S_{XY}\), with \(S_X=S(\rho_X)\). Subtracting two mutual informations gives the chain rule
\begin{align*}
 I(X:YZ)-I(X:Y)
 &=S_X+S_{YZ}-S_{XYZ}-S_X-S_Y+S_{XY}\\
 &=S_{XY}+S_{YZ}-S_Y-S_{XYZ}=I(X:Z\mid Y).
\end{align*}
Strong subadditivity states that the last quantity is nonnegative for every tripartite state~\cite{SSA}. We apply the chain rule first to \(AB_1\) and then to \(B_2C\).
\begin{align}
 I(AB_1:B_2C)
 &=I(B_1:B_2C)+I(A:B_2C\mid B_1)\nonumber\\
 &= I(B_1:B_2)+I(B_1:C\mid B_2)
  + I(A:B_2\mid B_1)+I(A:C\mid B_1B_2).
 \label{eq:area-chain}
\end{align}
For the last two inequalities in Eq.~\eqref{eq:area}, we put \(\zeta=\rho_{AB_1}\otimes\rho_{B_2C}\). This product of marginals has the same expectation value of \(H_0\) as \(\rho\), but it need not be the Gibbs state \(\sigma\) of \(H_0\). From \(\log\rho=-\beta H-\log Z\) and \(S(\rho)=\beta\tr(\rho H)+\log Z\),
\begin{align}
 0\le D(\zeta\Vert\rho)
 &=-S(\zeta)+\beta\tr(\zeta H)+\log Z\nonumber\\
 &=S(\rho)-S(\rho_{AB_1})-S(\rho_{B_2C})+\beta\tr[(\zeta-\rho)(H_0+V)]\nonumber\\
 &=-I(AB_1:B_2C)_\rho+\beta\tr[(\zeta-\rho)V] ,\nonumber\\
 I(AB_1:B_2C)_\rho
 &\le\beta\|\zeta-\rho\|_1\|V\|
 \le\beta(\|\zeta\|_1+\|\rho\|_1)\sum_e\|v_e\|=2\beta g .
 \label{eq:area-relative}
\end{align}
Here \(D(\zeta\Vert\rho)=\tr[\zeta(\log\zeta-\log\rho)]\). Equation~\eqref{eq:area-chain} displays the three nonnegative terms discarded in the first upper bound. In particular, \(I(B_1:B_2)\) may be extensive along the cut even if the CMI vanishes.
\end{proof}

\subsection{An example with independent end spins and positive CMI}\label{app:example}
Consider three qubits with \(H=-Z_AZ_B-X_BX_C\), where \(X,Z\) denote Pauli matrices. This example illustrates the distinction between the mutual information and the CMI; no assumption on the width of a cut is involved. The two Pauli products anticommute and square to the identity, so that \(H^2=2\id\). Separating the even and odd powers in the Gibbs operator and putting \(x=\tanh(\sqrt2\beta)\), we obtain
\begin{align}
 e^{-\beta H}&=\cosh(\sqrt2\beta)\id-\tfrac1{\sqrt2}\sinh(\sqrt2\beta)H,\qquad
 \rho=\tfrac18[\id+x(Z_AZ_B+X_BX_C)/\sqrt2],\nonumber\\
 \rho_{AB}&=\tfrac14(\id+xZ_AZ_B/\sqrt2),\quad
 \rho_{BC}=\tfrac14(\id+xX_BX_C/\sqrt2),\quad
 \rho_B=\id/2,\quad \rho_{AC}=\id/4 . \label{eq:three}
\end{align}
In particular, \(I(A:C)=0\). The eigenvalues of \(\rho\) are \((1\pm x)/8\), each fourfold degenerate. Those of either neighboring pair are \((1\pm x/\sqrt2)/4\), each twofold degenerate. Define \(h(u)=-\sum_{\pm}[(1\pm u)/2]\log[(1\pm u)/2]\). Then
\begin{align*}
 S_{AB}=S_{BC}&=\log2+h(x/\sqrt2),\qquad S_B=\log2,\qquad S_{ABC}=2\log2+h(x),\\
 I(A:C\mid B)&=2h(x/\sqrt2)-h(x)-\log2 .
\end{align*}
For \(|u|<1\), \(h'(u)=-\operatorname{arctanh}u=-\sum_{k\ge1}u^{2k-1}/(2k-1)\). Integrating from zero and using \(h(0)=\log2\) gives
\begin{equation}
 I(A:C\mid B)=\sum_{k=2}^\infty
 \frac{(1-2^{1-k})x^{2k}}{2k(2k-1)}
 >0\qquad (0<x<1).
 \label{eq:threepos}
\end{equation}
Every coefficient is positive. In particular, as \(x\to0\), \(I(A:C\mid B)=x^4/24+O(x^6)\).
\section{Relative-entropy loss under the partial trace}\label{sec:var}
\subsection{Comparison with the Gibbs state of the cut Hamiltonian}
Yang's comparison~\cite{Yang} asks how well one can distinguish the coupled and decoupled Gibbs states after discarding \(C\). In Lemma III.1 of that work the cut is at \(A\mid BC\) and the two states are \(\rho\) and \(\sigma_A\otimes\sigma_{BC}\). We move the cut to \(AB_1\mid B_2C\) so that a neighborhood of the cut on \emph{both} sides can fit inside \(B\). We fix the reference state \(\sigma\) of Eq.~\eqref{eq:cut} and allow any strictly positive density matrix \(\omega\) as the first state. This will let us choose \(\omega=Q\rho Q^\dagger\) with a unitary \(Q\) determined by QBP. Define
\begin{equation}
 D(\omega\Vert\sigma)=\tr[\omega(\log\omega-\log\sigma)],\qquad
 \delta=D(\omega\Vert\sigma)-D(\omega_{AB}\Vert\sigma_{AB}).
 \label{eq:def-loss}
\end{equation}
For a region \(Y\) and an orthonormal basis \(\{|k\rangle\}\) of the complementary region \(\bar Y\), we have
\begin{align*}
 \omega_Y
 &=\sum_k(\id_Y\otimes\langle k|)\,\omega\,(\id_Y\otimes|k\rangle)
 \ \ge\ \dim(\mathcal H_{\bar Y})\,\lambda_{\min}(\omega)\id_Y>0,\\
 \tr[\omega(X_Y\otimes\id_{\bar Y})]
 &=\sum_k\tr_Y[(\id_Y\otimes\langle k|)\,\omega\,(\id_Y\otimes|k\rangle) X_Y]
 =\tr_Y(\omega_Y X_Y).
\end{align*}
Thus all marginal logarithms exist, and we may take their expectations in the full state by extending them by the identity. The same statements hold for \(\sigma\). Its product form gives
\begin{align*}
 \sigma_{AB}&=\sigma_{AB_1}\otimes\tr_C\sigma_{B_2C}
             =\sigma_{AB_1}\otimes\sigma_{B_2},\\
 \sigma_{BC}&=(\tr_A\sigma_{AB_1})\otimes\sigma_{B_2C}
             =\sigma_{B_1}\otimes\sigma_{B_2C},\\
 \sigma_B&=\sigma_{B_1}\otimes\sigma_{B_2}.
\end{align*}
In the product eigenbasis, \(\log(p_1p_2)=\log p_1+\log p_2\) gives \(\log(P_1\otimes P_2)=(\log P_1)\otimes\id+\id\otimes\log P_2\) for positive definite \(P_1,P_2\). Hence
\begin{align}
 \log\sigma-\log\sigma_{AB}
 &=\bigl(\log\sigma_{AB_1}+\log\sigma_{B_2C}\bigr)
   -\bigl(\log\sigma_{AB_1}+\log\sigma_{B_2}\bigr)\nonumber\\
 &=\log\sigma_{B_2C}-\log\sigma_{B_2}\nonumber\\
 &=\bigl(\log\sigma_{B_1}+\log\sigma_{B_2C}\bigr)
   -\bigl(\log\sigma_{B_1}+\log\sigma_{B_2}\bigr)
  =\log\sigma_{BC}-\log\sigma_B .\label{eq:cutlogs}
\end{align}
The terms involving \(A\) have canceled. Inserting Eq.~\eqref{eq:cutlogs} into Eq.~\eqref{eq:def-loss} and adding and subtracting \(\log\omega_{BC}-\log\omega_B\), we obtain
\begin{align}
 \delta
 &=\tr[\omega(\log\omega-\log\sigma)]
   -\tr_{AB}[\omega_{AB}(\log\omega_{AB}-\log\sigma_{AB})]\nonumber\\
 &=\tr[\omega(\log\omega-\log\omega_{AB}-\log\sigma_{BC}+\log\sigma_B)]\nonumber\\
 &=\tr[\omega(\log\omega-\log\omega_{AB}-\log\omega_{BC}+\log\omega_B)]\nonumber\\
 &\quad+\tr_{BC}[\omega_{BC}(\log\omega_{BC}-\log\sigma_{BC})]
        -\tr_{B}[\omega_B(\log\omega_B-\log\sigma_B)]\nonumber\\
 &=-S(\omega)+S(\omega_{AB})+S(\omega_{BC})-S(\omega_B)
        +D(\omega_{BC}\Vert\sigma_{BC})-D(\omega_B\Vert\sigma_B)\nonumber\\
 &=I(A:C\mid B)_\omega+D(\omega_{BC}\Vert\sigma_{BC})-D(\omega_B\Vert\sigma_B)
 \ \ge I(A:C\mid B)_\omega .\label{eq:cmi-loss}
\end{align}
The last difference of relative entropies is the loss for the pair \((\omega_{BC},\sigma_{BC})\) under \(BC\to B\). Its nonnegativity follows by applying the next lemma with \(A\) trivial. The lemma allows an arbitrary strictly positive reference state.

\subsection{Weighted projection onto the retained subsystem}
We recast Yang's variational formula [Lemmas III.2 and III.3 of Ref.~\cite{Yang}] as a least-squares problem. For each \(z>0\), we solve a linear matrix equation on \(ABC\) and then find the closest operator on \(AB\) in a norm with \(\sigma\) on the left and \(\omega\) on the right. The minimum gives the resolvent identity of Carlen and Vershynina for a partial trace [Lemma 2.1 and Eqs.~(2.8) and (2.9) of Ref.~\cite{Carlen}]. We derive the formula directly from the matrix equation.

\begin{lemma}[Variational formula for the relative-entropy loss]\label{lem:resolvent}
For strictly positive density matrices \(\omega,\sigma\) and \(z>0\), the equations
\begin{align}
 \sigma C_z+z C_z\omega&=\omega-\sigma,\nonumber\\
 \sigma_{AB} C_z^{AB}+z C_z^{AB}\omega_{AB}&=\omega_{AB}-\sigma_{AB}\label{eq:resfull}
\end{align}
have unique solutions on \(ABC\) and \(AB\), respectively. Extending \(C_z^{AB}\) and each trial \(X\) by the identity on \(C\), we have
\begin{align}
 \delta&=\int_0^\infty j_z\,dz,\qquad
 j_z=\frac{\tr[\omega(C_z-C_z^{AB})]}{1+z},\label{eq:jz-def}\\
 j_z&=\min_{X\in\mathcal B(\mathcal H_{AB})}
 \frac{\norm{\sqrt\sigma(C_z-X)}_2^2+
           z\norm{(C_z-X)\sqrt\omega}_2^2}{(1+z)^2}.\label{eq:resmin}
\end{align}
The minimum is attained uniquely at \(X=C_z^{AB}\). No Hermiticity constraint is imposed on the trial.
\end{lemma}
\begin{proof}
Choose orthonormal eigenbases \(\sigma|s_i\rangle=s_i|s_i\rangle\) and \(\omega|p_j\rangle=p_j|p_j\rangle\). Multiplying the full equation in Eq.~\eqref{eq:resfull} by \(\langle s_i|\) on the left and \(|p_j\rangle\) on the right decouples the matrix elements even when \(\sigma\) and \(\omega\) fail to commute. With \(q=s_i/p_j\) for a fixed pair of indices we obtain
\begin{align}
 (s_i+zp_j)\langle s_i|C_z|p_j\rangle&=(p_j-s_i)\langle s_i|p_j\rangle,\nonumber\\
 \langle s_i|C_z|p_j\rangle
 &=\frac{p_j-s_i}{s_i+zp_j}\langle s_i|p_j\rangle
 =\frac{1-q}{q+z}\langle s_i|p_j\rangle.\label{eq:rs-spectrum}
\end{align}
Since \(s_i+zp_j>0\), these entries determine \(C_z\) uniquely. The same argument with the eigenbases of the two marginal states determines \(C_z^{AB}\). Taking the partial trace of \(C_z\) need not give this solution.

To recover the logarithm, we integrate the scalar coefficient in Eq.~\eqref{eq:rs-spectrum} with measure \(dz/(1+z)\). The integrand is bounded at zero and is \(O(z^{-2})\) at infinity. Thus
\begin{align*}
 \int_0^\infty\frac{1-q}{(q+z)(1+z)}\,dz
 &=\int_0^\infty\left(\frac{1}{q+z}-\frac{1}{1+z}\right)dz\\
 &=\lim_{L\to\infty}\log\frac{1+q/L}{1+1/L}-\log q=\log p_j-\log s_i,\\
 \int_0^\infty\frac{\langle s_i|C_z|p_j\rangle}{1+z}\,dz
 &=(\log p_j-\log s_i)\langle s_i|p_j\rangle
 =\langle s_i|(\log\omega-\log\sigma)|p_j\rangle .
\end{align*}
All sums are finite. Taking the expectation of the last identity gives
\begin{align*}
 \int_0^\infty\frac{\tr(\omega C_z)}{1+z}\,dz
 &=\sum_{i,j}p_j\langle p_j|s_i\rangle
          \int_0^\infty\frac{\langle s_i|C_z|p_j\rangle}{1+z}\,dz\\
 &=\sum_{i,j}p_j|\langle s_i|p_j\rangle|^2(\log p_j-\log s_i)
 =D(\omega\Vert\sigma),\\
 \int_0^\infty\frac{\tr(\omega C_z^{AB})}{1+z}\,dz
 &=\int_0^\infty\frac{\tr_{AB}(\omega_{AB} C_z^{AB})}{1+z}\,dz
 =D(\omega_{AB}\Vert\sigma_{AB}).
\end{align*}
Subtracting yields Eq.~\eqref{eq:jz-def}.

We next prove the minimization formula. For \(R_z=C_z-C_z^{AB}\), the two equations in Eq.~\eqref{eq:resfull} imply an orthogonality relation. Indeed, for \(Y\) supported on \(AB\) and any \(M\) on \(ABC\), the basis formula for the partial trace gives
\[
 \tr_C(YM)=Y\,\tr_C M,\qquad \tr_C(MY)=(\tr_C M)Y.
\]
Preserving this order when taking the partial trace of the first equation, we find
\begin{align}
 \tr_C(\sigma R_z+zR_z\omega)
 &=\tr_C(\sigma C_z+zC_z\omega)-\sigma_{AB} C_z^{AB}-z C_z^{AB}\omega_{AB}\nonumber\\
 &=\omega_{AB}-\sigma_{AB}-(\omega_{AB}-\sigma_{AB})=0,\nonumber\\
 \tr[Y^\dagger(\sigma R_z+zR_z\omega)]
 &=\tr_{AB}[Y^\dagger\tr_C(\sigma R_z+zR_z\omega)]=0.\label{eq:rs-orth}
\end{align}
To evaluate \(j_z\), we add \(\sigma+z\omega\) to both sides of the full equation and then take the adjoint. This yields
\begin{align*}
 \sigma(C_z+\id)+z(C_z+\id)\omega&=(\omega-\sigma)+(\sigma+z\omega)=(1+z)\omega,\\
 (C_z+\id)^\dagger\sigma+z\omega(C_z+\id)^\dagger&=(1+z)\omega.
\end{align*}
Multiplying the second line on the right by \(R_z\), we use cyclicity of the trace and then Eq.~\eqref{eq:rs-orth} with \(Y=C_z^{AB}+\id\). This gives
\begin{align}
 (1+z)^2j_z
 &=(1+z)\tr(\omega R_z)\nonumber\\
 &=\tr[(C_z+\id)^\dagger\sigma R_z]+z\tr[\omega(C_z+\id)^\dagger R_z]\nonumber\\
 &=\tr[(C_z+\id)^\dagger(\sigma R_z+zR_z\omega)]\nonumber\\
 &=\tr[R_z^\dagger(\sigma R_z+zR_z\omega)]
   +\tr[(C_z^{AB}+\id)^\dagger(\sigma R_z+zR_z\omega)]\nonumber\\
 &=\tr(R_z^\dagger\sigma R_z)+z\tr(\sqrt\omega R_z^\dagger R_z\sqrt\omega)
  =\norm{\sqrt\sigma R_z}_2^2+z\norm{R_z\sqrt\omega}_2^2.\label{eq:rs-atmin}
\end{align}
For any trial \(X\), put \(E=C_z^{AB}-X\) so that \(C_z-X=R_z+E\). The two squares in Eq.~\eqref{eq:resmin} expand as
\begin{align*}
 \norm{\sqrt\sigma(R_z+E)}_2^2
 &=\norm{\sqrt\sigma R_z}_2^2+\norm{\sqrt\sigma E}_2^2
     +2\operatorname{Re}\tr(E^\dagger\sigma R_z),\\
 z\norm{(R_z+E)\sqrt\omega}_2^2
 &=z\norm{R_z\sqrt\omega}_2^2+z\norm{E\sqrt\omega}_2^2
     +2z\operatorname{Re}\tr(E^\dagger R_z\omega).
\end{align*}
The two cross terms cancel in the sum by Eq.~\eqref{eq:rs-orth} with \(Y=E\). Consequently,
\begin{align*}
 \norm{\sqrt\sigma(C_z-X)}_2^2+z\norm{(C_z-X)\sqrt\omega}_2^2
 &=(1+z)^2j_z+\norm{\sqrt\sigma E}_2^2+z\norm{E\sqrt\omega}_2^2\\
 &\ge (1+z)^2j_z+\lambda_{\min}(\sigma)\norm{E}_2^2 .
\end{align*}
Since \(\lambda_{\min}(\sigma)>0\), the minimum occurs only at \(E=0\). This proves Eq.~\eqref{eq:resmin}. In particular, \(j_z\ge0\) for each \(z>0\). We used strict positivity here to prove uniqueness. The upper bound obtained with a trial \(X\) requires no lower bound on the spectrum uniform in the volume.
\end{proof}

For the comparison with Ref.~\cite{Yang} alone, write \(\Delta(T)=\sigma T\omega^{-1}\) on Hilbert--Schmidt space. The rank-one matrices \(|s_i\rangle\langle p_j|\) form an orthonormal eigenbasis of this map with eigenvalues \(s_i/p_j>0\). Thus \(\Delta\) is positive definite in the Hilbert--Schmidt inner product. Right multiplication of the equation for \(C_z+\id\) by \(\omega^{-1/2}\) gives
\begin{align*}
 (\Delta+z)[(C_z+\id)\sqrt\omega]
 &=[\sigma(C_z+\id)+z(C_z+\id)\omega]\omega^{-1/2}=(1+z)\sqrt\omega,\\
 (\Delta+z)^{-1}\sqrt\omega&=\frac{(C_z+\id)\sqrt\omega}{1+z}.
\end{align*}
Here \(z\) denotes \(z\) times the identity map. For any \(T\),
\begin{align*}
 \norm{(\Delta+z)^{1/2}(T\sqrt\omega)}_2^2
 &=\tr[\sqrt\omega\,T^\dagger(\sigma T\omega^{-1/2}+zT\sqrt\omega)]\\
 &=\tr(T^\dagger\sigma T)+z\tr(T^\dagger T\omega)
  =\norm{\sqrt\sigma T}_2^2+z\norm{T\sqrt\omega}_2^2.
\end{align*}
Taking \(T=(C_z-X)/(1+z)\) identifies the trial operator in Eq.~(3.10) of Ref.~\cite{Yang} as \((X+\id)/(1+z)\). The shift by the identity will cancel the singularity of a Fourier kernel at \(t=0\).

\subsection{The classical case and the conditional expectation of the score}
When both states are diagonal in the same product basis, the projection has a simple probabilistic interpretation. Write the probabilities of \(\omega,\sigma\) as \(p(b,c),s(b,c)\), respectively, with \(b\) labeling the entire retained system \(AB\). For \(u=z/(1+z)\) consider the distribution \(\mu_u=(1-u)s+up\). Its score is the derivative of the log probability with respect to \(u\). Entry by entry,
\[
 \partial_u\log\mu_u=\frac{p-s}{\mu_u}=(1+z)\frac{p-s}{s+zp}=(1+z)C_z.
\]
Summing over \(c\) before taking the logarithm gives
\begin{align*}
 (1+z)C_z^{AB}(b)
 &=\partial_u\log\sum_c\mu_u(b,c)
  =\frac{\sum_c\mu_u(b,c)\,\partial_u\log\mu_u(b,c)}{\sum_c\mu_u(b,c)}\\
 &=(1+z)\sum_c\mu_u(c\mid b)C_z(b,c).
\end{align*}
Thus \(C_z^{AB}\) is the conditional expectation of \(C_z\) given the retained configuration. With \(s+zp=(1+z)\mu_u\), Eq.~\eqref{eq:rs-atmin} reduces to
\[
 j_z=\frac{1}{1+z}\sum_{b,c}\mu_u(b,c)|C_z(b,c)-C_z^{AB}(b)|^2
     =\frac{1}{(1+z)^3}\sum_{b,c}\mu_u(b,c)
          |\partial_u\log\mu_u(c\mid b)|^2 .
\]
The last equality uses \(\log\mu_u(c\mid b)=\log\mu_u(b,c)-\log\sum_{c'}\mu_u(b,c')\). For a general quantum state the left and right weights in Eq.~\eqref{eq:resmin} play distinct roles. We now show how they determine two integration contours.

\section{Integration over the resolvent parameter}\label{sec:zint}
The minimum in Eq.~\eqref{eq:resmin} involves the reduced states, whose logarithms need not have a simple local expression. We construct trials for all \(z>0\) from a single approximation to the relative modular evolution
\begin{equation}
 U(w)=\sigma^{iw}\omega^{-iw},\qquad
 \langle s_i|U(w)|p_j\rangle
 =e^{iw(\log s_i-\log p_j)}\langle s_i|p_j\rangle
 =q^{iw}\langle s_i|p_j\rangle,\qquad w\in\mathbb C.
 \label{eq:rs-flow}
\end{equation}
Here \(q=s_i/p_j\) as in Eq.~\eqref{eq:rs-spectrum}. The real logarithms of the positive eigenvalues define the complex powers. Each entry is entire. For real \(t,y\) we have
\begin{align*}
 U(0)&=\id,\qquad
 U(t)^\dagger U(t)=\omega^{it}\sigma^{-it}\sigma^{it}\omega^{-it}=\id,\\
 U(t+iy)&=\sigma^{it}\sigma^{-y}\omega^y\omega^{-it},\qquad
 \norm{U(t+iy)}=\norm{\sigma^{-y}\omega^y}\le\norm{\sigma^{-y}}\norm{\omega^y}.
\end{align*}
In particular, \(U\) is bounded on \(0\le y\le 1/2\) for every fixed finite system. At this point the bound may depend on the volume.

\subsection{Fourier representation of the resolvent}
\begin{lemma}[Resolvent kernel]\label{lem:rs-fourier}
For every \(q,z>0\), the scalar identity underlying Eq.~(3.16) of Ref.~\cite{Yang} takes the form
\begin{equation}
 \frac{1-q}{q+z}=\frac{i(1+z)}{2z}\int_{\mathbb R}z^{-it}
          \frac{q^{it}-1}{\sinh(\pi t)}\,dt .
 \label{eq:rs-kernel}
\end{equation}
The integral converges absolutely.
\end{lemma}
\begin{proof}
For real \(a\), integrate \(f(w)=e^{iaw}/\cosh(\pi w)\) counterclockwise around the rectangle with vertices \(-L,L,L+i,-L+i\). Since \(\cosh(\pi(t+i))=-\cosh(\pi t)\), the integral along the upper side is
\[
 \int_{L+i}^{-L+i}f(w)\,dw
 =-\int_{-L}^L f(t+i)\,dt=e^{-a}\int_{-L}^L f(t)\,dt.
\]
On the vertical sides, \(0\le y\le1\) and
\begin{align*}
 |\cosh(\pi(\pm L+iy))|^2
 &=\cosh^2(\pi L)\cos^2(\pi y)+\sinh^2(\pi L)\sin^2(\pi y)
 =\sinh^2(\pi L)+\cos^2(\pi y),\\
 |f(\pm L+iy)|&\le e^{|a|}/\sinh(\pi L)\ \longrightarrow\ 0.
\end{align*}
The only enclosed pole is \(i/2\), where the derivative of the denominator is \(\pi\sinh(\pi i/2)=\pi i\). Taking \(L\to\infty\) in the residue formula gives
\begin{align*}
 (1+e^{-a})\int_{\mathbb R}\frac{e^{iat}}{\cosh(\pi t)}\,dt
 &=2\pi i\,\frac{e^{-a/2}}{\pi i}=2e^{-a/2},\\
 \int_{\mathbb R}\frac{e^{iat}}{\cosh(\pi t)}\,dt
 &=\frac{2e^{-a/2}}{1+e^{-a}}=\frac{1}{\cosh(a/2)}.
\end{align*}
We next shift the integral of \((e^{iaw}-e^{ibw})/\sinh(\pi w)\), with \(a,b\) real, from \(\operatorname{Im}w=0\) to \(\operatorname{Im}w=1/2\). The singularity at the origin is removable since
\[
 \frac{e^{iaw}-e^{ibw}}{\sinh(\pi w)}
 =\frac{i(a-b)w+O(w^2)}{\pi w+O(w^3)}
 \ \longrightarrow\ \frac{i(a-b)}{\pi}.
\]
There are no other zeros of \(\sinh(\pi w)\) in the closed strip. The vertical integrals vanish because \(|\sinh(\pi(\pm L+iy))|^2=\sinh^2(\pi L)+\sin^2(\pi y)\). Using \(\sinh(\pi(t+i/2))=i\cosh(\pi t)\), we have
\begin{align*}
 \int_{\mathbb R}\frac{e^{iat}-e^{ibt}}{\sinh(\pi t)}\,dt
 &=\int_{\mathbb R}\frac{e^{-a/2}e^{iat}-e^{-b/2}e^{ibt}}{i\cosh(\pi t)}\,dt\\
 &=\frac1i\left[\frac{e^{-a/2}}{\cosh(a/2)}-\frac{e^{-b/2}}{\cosh(b/2)}\right]\\
 &=\frac1i\left[\frac{2}{1+e^a}-\frac{2}{1+e^b}\right]
 =i[\tanh(a/2)-\tanh(b/2)] .
\end{align*}
With \(a=\log(q/z)\) and \(b=-\log z\), the numerator on the real axis becomes \(z^{-it}(q^{it}-1)\). We obtain
\begin{align*}
 \frac{i(1+z)}{2z}\int_{\mathbb R} z^{-it}\frac{q^{it}-1}{\sinh(\pi t)}\,dt
 &=-\frac{1+z}{2z}\left(\frac{q-z}{q+z}-\frac{1-z}{1+z}\right)\\
 &=-\frac{(q-z)(1+z)-(1-z)(q+z)}{2z(q+z)}
 =\frac{1-q}{q+z}.
\end{align*}
The integrand is bounded near zero and decays as \(O(e^{-\pi|t|})\) at infinity.
\end{proof}

\subsection{A single trial on two boundary lines}
Up to the Fourier representation of \(C_z\), we have used Eqs.~(3.9), (3.10), (3.16), and (3.17) of Ref.~\cite{Yang} in the variables of Lemma~\ref{lem:resolvent}. Yang takes the normalized partial trace \(\mathcal E_{AB}(T)=(\tr_C T)\otimes\id_C/\dim\mathcal H_C\). With \(X=\mathcal E_{AB}(C_z)\), Eqs.~\eqref{eq:resmin} and \eqref{eq:rs-kernel} reproduce his Eq.~(3.20),
\begin{align*}
 j_z&\le \frac{\norm{C_z-\mathcal E_{AB}(C_z)}^2}{1+z}
 \le \frac{1+z}{4z^2}
 \left(\int_{\mathbb R}\frac{\norm{U(t)-\mathcal E_{AB}(U(t))}}{|\sinh(\pi t)|}\,dt\right)^2 .
\end{align*}
The first inequality bounds each weighted Hilbert--Schmidt norm by the operator norm, since \(\tr\sigma=\tr\omega=1\). The second takes the norm inside the Fourier integral, losing the phase \(z^{-it}\). The resulting factor \((1+z)/z^2\) is not integrable at either end. Yang thus treats the two tails separately. For the interval \(0<z<a\), dropping the positive reduced resolvent and using \(\log(1+x)\le x^\alpha/\alpha\) for \(x>0\), \(0<\alpha\le1\), gives
\begin{align*}
 \int_0^a j_z\,dz
 &\le \sum_{i,j}p_j|\langle s_i|p_j\rangle|^2
      \int_0^a\frac{dz}{z+s_i/p_j}
 =\sum_{i,j}p_j|\langle s_i|p_j\rangle|^2\log(1+ap_j/s_i)\\
 &\le\frac{a^\alpha}{\alpha}\sum_{i,j}p_j^{1+\alpha}s_i^{-\alpha}|\langle s_i|p_j\rangle|^2
 =\frac{a^\alpha}{\alpha}\tr(\omega^{1+\alpha}\sigma^{-\alpha}) .
\end{align*}
Consider Yang's original Gibbs pair and suppose that each finite-range term has norm at most \(J\) and overlaps at most \(d\) terms including itself. Lemma IV.2 of Ref.~\cite{Yang} gives \(\tr(\rho^{1+\alpha}\sigma^{-\alpha})\le e^{3\alpha\beta g_{A\mid A^c}}\) for \(0<\alpha\le\min\{1,(4\beta dJ)^{-1}\}\). This is where an exponential in the cut strength enters Eq.~\eqref{eq:yang-comp}. We retain the phase and both weights and integrate the squared errors over all \(z\) by Plancherel's identity. The resulting bound below needs no such moment estimate.

\begin{lemma}[Bound in terms of two weighted errors]\label{lem:two-lines}
Let \(\omega,\sigma\) be strictly positive density matrices on \(ABC\) and let \(U\) be given by Eq.~\eqref{eq:rs-flow}. Let \(W_{AB}(w)\) be supported on \(AB\) and holomorphic on a neighborhood of the closed strip \(0\le\operatorname{Im}w\le1/2\). Assume \(W_{AB}(0)=\id\) and boundedness on the strip for each fixed finite system. Then
\begin{equation}
 \delta\le\frac{\pi}{2}\int_{\mathbb R}\!
 \left[
 \frac{\norm{[U(t)-W_{AB}(t)]\sqrt\omega}_2^2}{\sinh^2(\pi t)}
 +\frac{\norm{\sqrt\sigma[U(t+i/2)-W_{AB}(t+i/2)]}_2^2}{\cosh^2(\pi t)}
 \right]dt .\label{eq:strip}
\end{equation}
The first quotient at \(t=0\) is defined by continuity. Equality holds for \(W_{AB}(w)=\sigma_{AB}^{iw}\omega_{AB}^{-iw}\). For the cut reference state of Eq.~\eqref{eq:cut}, the right-hand side also bounds \(I(A:C\mid B)_\omega\) by Eq.~\eqref{eq:cmi-loss}.
\end{lemma}
\begin{proof}
By Eq.~\eqref{eq:rs-flow} we have \(\langle s_i|U(t)-\id|p_j\rangle=(q^{it}-1)\langle s_i|p_j\rangle\). Multiplying Eq.~\eqref{eq:rs-kernel} by \(\langle s_i|p_j\rangle\) and using Eq.~\eqref{eq:rs-spectrum} gives the first line below. In the second line, we replace \(U\) by \(W_{AB}\) to define a trial \(X_{z,AB}\).
\begin{align}
 C_z&=\frac{i(1+z)}{2z}\int_{\mathbb R}z^{-it}\frac{U(t)-\id}{\sinh(\pi t)}\,dt,\nonumber\\
 X_{z,AB}&=\frac{i(1+z)}{2z}\int_{\mathbb R}z^{-it}\frac{W_{AB}(t)-\id}{\sinh(\pi t)}\,dt .\label{eq:trialfourier}
\end{align}
Holomorphy and \(U(0)=W_{AB}(0)=\id\) make both numerators \(O(t)\) at zero. Boundedness on the real axis then gives absolute convergence. The factor \(\id_C\) in the second integrand can be taken outside the integral. Thus \(X_{z,AB}\) is admissible in Eq.~\eqref{eq:resmin} for every \(z>0\). The marginal family \(W_{AB}(w)=\sigma_{AB}^{iw}\omega_{AB}^{-iw}\) satisfies the hypotheses by the same spectral argument as in Eq.~\eqref{eq:rs-flow}. For this choice the second integral is the first one evaluated on \(AB\), so \(X_{z,AB}=C_z^{AB}\) at every \(z>0\).

To integrate the trial error, set
\[
 F(w)=\frac{U(w)-W_{AB}(w)}{\sinh(\pi w)},\qquad
 \widehat F(x)=\int_{\mathbb R}e^{-ixt}F(t)\,dt .
\]
At the only zero of the denominator in the strip, the expansions
\begin{align*}
 U(t)-W_{AB}(t)
 &=t[U'(0)-W_{AB}'(0)]+O(t^2),\qquad U'(0)=i(\log\sigma-\log\omega),\\
 \sinh(\pi t)&=\pi t+O(t^3)
\end{align*}
give \(F(0)=[U'(0)-W_{AB}'(0)]/\pi\) by analytic continuation. In particular,
\[
 \lim_{t\to0}\frac{\norm{[U(t)-W_{AB}(t)]\sqrt\omega}_2^2}{\sinh^2(\pi t)}
 =\norm{F(0)\sqrt\omega}_2^2
 =\frac{1}{\pi^2}\norm{[U'(0)-W_{AB}'(0)]\sqrt\omega}_2^2 .
\]
Subtracting the two integrals in Eq.~\eqref{eq:trialfourier} yields
\[
 C_z-X_{z,AB}
 =\frac{i(1+z)}{2z}\int_{\mathbb R}e^{-it\log z}F(t)\,dt
 =\frac{i(1+z)}{2z}\widehat F(\log z).
\]
Inserting this trial into Eq.~\eqref{eq:resmin} gives different powers of \(z\) for the two weights. Explicitly,
\begin{align*}
 j_z
 &\le\frac{1}{(1+z)^2}\left|\frac{i(1+z)}{2z}\right|^2
       \left[z\norm{\widehat F(\log z)\sqrt\omega}_2^2+
                \norm{\sqrt\sigma\,\widehat F(\log z)}_2^2\right]\\
 &=\frac{1}{4z}\norm{\widehat F(\log z)\sqrt\omega}_2^2
    +\frac{1}{4z^2}\norm{\sqrt\sigma\,\widehat F(\log z)}_2^2 .
\end{align*}
Setting \(z=e^x\) gives \(dz/z=dx\) and \(dz/z^2=e^{-x}dx\). Hence
\begin{align}
 \delta
 &\le\frac14\int_0^\infty\left[
    \frac{\norm{\widehat F(\log z)\sqrt\omega}_2^2}{z}
   +\frac{\norm{\sqrt\sigma\,\widehat F(\log z)}_2^2}{z^2}\right]dz\nonumber\\
 &=\frac14\int_{\mathbb R}\left[
   \norm{\widehat F(x)\sqrt\omega}_2^2+
   \norm{e^{-x/2}\sqrt\sigma\,\widehat F(x)}_2^2\right]dx .\label{eq:rs-plancherel}
\end{align}
So far the integrands are nonnegative and we can allow the right-hand side to be infinite. To prove finiteness at \(x\to-\infty\), we have to account for \(e^{-x/2}\) in the second norm. Fix \(x\in\mathbb R\) and shift the Fourier integral to \(\operatorname{Im}w=y\) with \(0\le y\le1/2\). For \(0\le u\le y\), the bounded numerator and the estimate on \(\sinh\) in Lemma~\ref{lem:rs-fourier} give
\[
 \norm{e^{-ix(\pm L+iu)}F(\pm L+iu)}
 \le e^{|x|/2}
 \frac{\sup_{0\le\operatorname{Im}w\le1/2}\norm{U(w)-W_{AB}(w)}}{\sinh(\pi L)}
 \ \xrightarrow[L\to\infty]{}\ 0.
\]
We only need this limit at fixed \(x\). By Cauchy's theorem, with the upper side traversed in the opposite direction to the lower side,
\begin{align*}
 0&=\int_{\mathbb R}e^{-ixt}F(t)\,dt
          -\int_{\mathbb R}e^{-ix(t+iy)}F(t+iy)\,dt
  =\widehat F(x)-e^{xy}\int_{\mathbb R}e^{-ixt}F(t+iy)\,dt,\\
 e^{-xy}\widehat F(x)&=\int_{\mathbb R}e^{-ixt}F(t+iy)\,dt .
\end{align*}
Thus the two terms in Eq.~\eqref{eq:rs-plancherel} correspond to \(y=0\) and \(y=1/2\), respectively. For either \(G(t)=F(t)\sqrt\omega\) or \(G(t)=\sqrt\sigma F(t+i/2)\), each matrix entry is bounded on compact intervals and decays as \(O(e^{-\pi|t|})\). Applying the scalar Plancherel identity to the entries gives
\begin{align*}
 \int_{\mathbb R}\norm{\widehat G(x)}_2^2\,dx
 &=\sum_{m,n}\int_{\mathbb R}|\widehat G_{mn}(x)|^2\,dx
  =2\pi\sum_{m,n}\int_{\mathbb R}|G_{mn}(t)|^2\,dt
  =2\pi\int_{\mathbb R}\norm{G(t)}_2^2\,dt .
\end{align*}
Substituting the two choices of \(G\) and using \(\sinh(\pi(t+i/2))=i\cosh(\pi t)\), we obtain
\begin{align*}
 \int_{\mathbb R}\norm{\widehat F(x)\sqrt\omega}_2^2\,dx
 &=2\pi\int_{\mathbb R}\frac{\norm{[U(t)-W_{AB}(t)]\sqrt\omega}_2^2}{\sinh^2(\pi t)}\,dt,\\
 \int_{\mathbb R}\norm{e^{-x/2}\sqrt\sigma\,\widehat F(x)}_2^2\,dx
 &=2\pi\int_{\mathbb R}\frac{\norm{\sqrt\sigma[U(t+i/2)-W_{AB}(t+i/2)]}_2^2}{\cosh^2(\pi t)}\,dt .
\end{align*}
Both integrals are finite. Equation~\eqref{eq:rs-plancherel} now gives Eq.~\eqref{eq:strip} with coefficient \(2\pi/4=\pi/2\). The volume-dependent bound used on the vertical sides drops out when we take \(L\to\infty\) at fixed volume.

To see exactly how much we lose by choosing a trial, we use the expansion in the proof of Lemma~\ref{lem:resolvent} with \(E=C_z^{AB}-X_{z,AB}\). For \(E\) supported on \(AB\), cyclicity and the partial trace give
\begin{align*}
 \norm{\sqrt\sigma E}_2^2
 &=\tr(\sigma EE^\dagger)=\tr_{AB}(\sigma_{AB}EE^\dagger)
 =\norm{\sqrt{\sigma_{AB}} E}_2^2,\\
 \norm{E\sqrt\omega}_2^2
 &=\tr(\omega E^\dagger E)=\tr_{AB}(\omega_{AB}E^\dagger E)
 =\norm{E\sqrt{\omega_{AB}}}_2^2.
\end{align*}
The last norms on each line are on \(AB\). Thus the right-hand side of Eq.~\eqref{eq:strip} exceeds \(\delta\) by precisely
\begin{align*}
 \int_0^\infty
 \frac{\norm{\sqrt{\sigma_{AB}}(C_z^{AB}-X_{z,AB})}_2^2
 +z\norm{(C_z^{AB}-X_{z,AB})\sqrt{\omega_{AB}}}_2^2}{(1+z)^2}\,dz .
\end{align*}
There is no factor of \(\dim\mathcal H_C\). For the trial obtained from the exact marginals, the integrand vanishes at every \(z\), which gives equality for the loss \(\delta\). The comparison with the CMI in Eq.~\eqref{eq:cmi-loss} can still be strict.
\end{proof}

\subsection{Order of the Gibbs square roots on the upper line}
The left weight in Eq.~\eqref{eq:strip} cancels the inverse square root of \(\sigma\) in \(U(t+i/2)\). Since all powers of the same matrix commute,
\begin{align}
 \sqrt\sigma\,U(t+i/2)
 &=\sigma^{1/2}\sigma^{it-1/2}\omega^{-it+1/2}
 =\sigma^{it}\omega^{-it}\sqrt\omega=U(t)\sqrt\omega,\nonumber\\
 \norm{\sqrt\sigma\,U(t+i/2)}_2^2
 &=\tr[\sqrt\omega\,U(t)^\dagger U(t)\sqrt\omega]=\tr\omega=1.\label{eq:upperunit}
\end{align}
This determines the order in which to compare the two operators. At \(w=t+i/2\), set \(E=U(w)^{-1}W_{AB}(w)-\id\). Then \(W_{AB}(w)-U(w)=U(w)E\), and hence
\begin{align*}
 \norm{\sqrt\sigma[W_{AB}(w)-U(w)]}_2^2
 &=\norm{U(t)\sqrt\omega\,E}_2^2
  =\tr[E^\dagger\sqrt\omega\,U(t)^\dagger U(t)\sqrt\omega E]\\
 &=\tr(\omega EE^\dagger)
 \le\norm{E}^2\tr\omega=\norm{E}^2 .
\end{align*}
We thus avoid bounding \(\norm{\sigma^{-1/2}}\) separately. At \(t=0\) and for \(\omega=Q\rho Q^\dagger\), the square roots are
\[
 \sigma^{-1/2}=\sqrt{Z_0}\,e^{\beta H_0/2},\qquad
 \omega^{1/2}=Z^{-1/2}Q e^{-\beta H/2}Q^\dagger .
\]
It follows that
\begin{align}
 U(i/2)&=\sigma^{-1/2}\omega^{1/2}
   =\sqrt{Z_0/Z}\,e^{\beta H_0/2}Qe^{-\beta H/2}Q^\dagger
   =\sqrt{Z_0/Z}\,\Phi Q^\dagger,\qquad
 \Phi=e^{\beta H_0/2}Q e^{-\beta H/2},\nonumber\\
 \Phi^\dagger e^{-\beta H_0}\Phi
 &=e^{-\beta H/2}Q^\dagger
  \bigl(e^{\beta H_0/2}e^{-\beta H_0}e^{\beta H_0/2}\bigr)Qe^{-\beta H/2}\nonumber\\
 &=e^{-\beta H/2}Q^\dagger Qe^{-\beta H/2}=e^{-\beta H}.\label{eq:rs-endpoint}
\end{align}
Conversely, given a factor \(\Phi\) satisfying the second identity, set \(Q=e^{-\beta H_0/2}\Phi e^{\beta H/2}\). It is unitary because it is a finite square matrix and
\[
 Q^\dagger Q=e^{\beta H/2}\Phi^\dagger e^{-\beta H_0}\Phi e^{\beta H/2}
             =e^{\beta H/2}e^{-\beta H}e^{\beta H/2}=\id.
\]
Choosing the unitary gauge \(Q\) therefore fixes the factor \(\Phi\). We need to approximate \(Q\) by a unitary in \(B\) so that we can undo the rotation in the CMI. For the same choice of \(Q\), a local approximation \(\Phi_r\) must make \(\norm{\Phi^{-1}\Phi_r-\id}\) small. The next section constructs a gauge that meets both requirements.
\section{A unitary gauge for quantum belief propagation}\label{sec:static}

For $\omega=Q\rho Q^\dagger$, the upper edge of the strip at $t=0$ involves $e^{\beta H_0/2}Qe^{-\beta H/2}$. We can choose $Q$ when estimating the CMI, provided we can replace it at the end by a unitary on $B$ with a small error. We choose $Q$ so that both this rotation and the change in the Gibbs weight admit local approximations near the cut. We use $s\in[0,1]$ for the coupling in $H_s=H_0+sV$ and $u$ for physical time. Here $U_s$ denotes a rotation along this interpolation, while $U(w)$ denotes the modular evolution.

\subsection{Real-time generators for the rotation and the Gibbs update}
First consider any operator $G$ that updates the unnormalized Gibbs weight exactly. Since both Gibbs weights are invertible,
\begin{align}
 G e^{-\beta H_0}G^\dagger=e^{-\beta H_s}
 \quad\Longleftrightarrow\quad
 (e^{\beta H_s/2}G e^{-\beta H_0/2})
 (e^{\beta H_s/2}G e^{-\beta H_0/2})^\dagger=\id .
 \label{st:freedom}
\end{align}
In finite dimension the operator in parentheses is unitary. Calling it $U_s$ gives $G=e^{-\beta H_s/2}U_s e^{\beta H_0/2}$. Thus every unitary gives an exact update. For a differentiable path starting at $U_0=\id$, the generator $K_s=i(\partial_s U_s)U_s^\dagger$ satisfies
\begin{align*}
 K_s^\dagger&=-iU_s(\partial_s U_s^\dagger)
             =i(\partial_s U_s)U_s^\dagger=K_s,\\
 \partial_s(U_s^\dagger H_s U_s)
   &=U_s^\dagger(iK_s H_s+V-iH_sK_s)U_s
     =U_s^\dagger(V-[H_s,iK_s])U_s .
\end{align*}
We want the operator inside the last parentheses to be a real-time average of $V$. We use the identity
\begin{equation}
 \tau_u^{H_s}(O)=e^{iuH_s}Oe^{-iuH_s},\qquad
 \left[H_s,-i\int_0^u\tau_v^{H_s}(V)\,dv\right]
   =-\int_0^u\partial_v\tau_v^{H_s}(V)\,dv=V-\tau_u^{H_s}(V)
 \label{st:primitive}
\end{equation}
and average its two sides over $u$. We use a Gaussian with a fixed width in units of $\beta$,
\begin{equation}
 p(u)=\frac{e^{-u^2/(4\gamma)}}{\sqrt{4\pi\gamma}},
 \qquad \gamma=\beta^2,\qquad
 \widehat p(\nu)=\int_{\mathbb R}p(u)e^{iu\nu}du=e^{-\gamma\nu^2}.
 \label{st:filters}
\end{equation}
Indeed, $\widehat p(0)=1$, and integration by parts with $up(u)=-2\gamma p'(u)$ gives $\widehat p'(\nu)=-2\gamma\nu\widehat p(\nu)$.

\begin{lemma}[The Gaussian gauge]\label{st:gen}
Define the rotation $U_s$ and the left factor $\bar\Phi_s$ by
\begin{align}
 K_s&=-\int_{\mathbb R}p(u)\int_0^u \tau_v^{H_s}(V)\,dv\,du,
 & \partial_s U_s&=-iK_s U_s,\qquad U_0=\id, \nonumber\\
 \bar\Phi_s&= e^{-\beta H_s/2} U_s e^{\beta H_0/2},
 & \bar\Phi_0&=\id . \label{st:gauge}
\end{align}
Then $U_s$ is unitary, and the following identities hold.
\begin{align}
 \eta_s=(\partial_s\bar\Phi_s)\bar\Phi_s^{-1}
 &=i\int_{\mathbb R}p(u-i\beta/2)\int_0^u\tau_v^{H_s}(V)\,dv\,du,\label{st:kernel}\\
 \partial_s(U_s^\dagger H_s U_s)
 &=U_s^\dagger\!\left(\int_{\mathbb R}p(u)\tau_u^{H_s}(V)\,du\right)\!U_s,\qquad
 e^{-\beta H_s}=\bar\Phi_s e^{-\beta H_0}\bar\Phi_s^\dagger.\label{st:rot}
\end{align}
\end{lemma}

\begin{proof}
The inner integral in Eq.~\eqref{st:gauge} is oriented, so $\int_0^u=-\int_u^0$ for $u<0$. Each integrand in $K_s$ is Hermitian. Hence $\partial_s(U_s^\dagger U_s)=iU_s^\dagger(K_s^\dagger-K_s)U_s=0$ and $U_s^\dagger U_s=\id$. Inserting Eq.~\eqref{st:gauge} in the update gives
\begin{equation*}
 \bar\Phi_s e^{-\beta H_0}\bar\Phi_s^\dagger
 =e^{-\beta H_s/2}U_s
 \underbrace{e^{\beta H_0/2}e^{-\beta H_0}e^{\beta H_0/2}}_{=\id}
 U_s^\dagger e^{-\beta H_s/2}=e^{-\beta H_s}.
\end{equation*}
Averaging Eq.~\eqref{st:primitive} and using $\int p=1$ proves the other identity in Eq.~\eqref{st:rot}, since
\begin{align}
 [H_s,iK_s]&=\int_{\mathbb R}p(u)\bigl(V-\tau_u^{H_s}(V)\bigr)du,\nonumber\\
 V-[H_s,iK_s]&=\int_{\mathbb R}p(u)\tau_u^{H_s}(V)\,du . \label{st:comm}
\end{align}

We next compute the generator of $\bar\Phi_s$. Right multiplication by $\bar\Phi_s^{-1}=e^{-\beta H_0/2}U_s^\dagger e^{\beta H_s/2}$ yields
\begin{align}
 \eta_s&=(\partial_s e^{-\beta H_s/2})e^{\beta H_s/2}
          +e^{-\beta H_s/2}(\partial_s U_s)U_s^\dagger e^{\beta H_s/2}\nonumber\\
       &=-\int_0^{\beta/2}e^{-vH_s}Ve^{vH_s}\,dv
          -e^{-\beta H_s/2}(iK_s)e^{\beta H_s/2}.\label{st:derivative}
\end{align}
For the first term we used $X=-\beta H_s/2$ and $v=(1-w)\beta/2$ in the derivative formula
\begin{align*}
 \int_0^1 e^{(1-w)X}X'e^{wX}dw
 &=\sum_{k,\ell\ge0}\frac{X^kX'X^\ell}{k!\ell!}\int_0^1(1-w)^kw^\ell dw
   =\sum_{k,\ell\ge0}\frac{X^kX'X^\ell}{(k+\ell+1)!}\\
 &=\sum_{m\ge1}\frac1{m!}\sum_{k=0}^{m-1}X^kX'X^{m-1-k}
   =\partial_s e^X .
\end{align*}
Both terms in Eq.~\eqref{st:derivative} contain imaginary-time evolution. We combine them before taking a norm. At fixed $s$, write $H_s=\sum_E E P_E$ and decompose any operator by its energy differences,
\begin{align*}
 O^{(\nu)}&=\sum_{E-E'=\nu}P_E O P_{E'},\qquad O=\sum_\nu O^{(\nu)},\\
 [H_s,O]^{(\nu)}&=\nu O^{(\nu)},\qquad
 (\tau_u^{H_s}(O))^{(\nu)}=e^{iu\nu}O^{(\nu)},\qquad
 (e^{-vH_s}Oe^{vH_s})^{(\nu)}=e^{-v\nu}O^{(\nu)} .
\end{align*}
Equation~\eqref{st:comm} determines the off-diagonal blocks. The choice in Eq.~\eqref{st:gauge} also fixes the blocks within each degenerate eigenspace, since $p$ is even. We obtain
\begin{align*}
 \nu(iK_s)^{(\nu)}
 &=\int_{\mathbb R}p(u)(1-e^{iu\nu})\,du\, V^{(\nu)}
   =(1-\widehat p(\nu))V^{(\nu)}\qquad(\nu\ne0),\\
 K_s^{(0)}&=-\int_{\mathbb R}up(u)\,du\, V^{(0)}=0 .
\end{align*}
Substituting into Eq.~\eqref{st:derivative}, we have, for $\nu\ne0$,
\begin{align}
 \eta_s^{(\nu)}
 &=-\int_0^{\beta/2}e^{-v\nu}\,dv\, V^{(\nu)}
        -e^{-\beta\nu/2}(iK_s)^{(\nu)}\nonumber\\
 &=\left[-\frac{1-e^{-\beta\nu/2}}{\nu}
          -e^{-\beta\nu/2}\frac{1-\widehat p(\nu)}{\nu}\right]V^{(\nu)}
   =\frac{e^{-\beta\nu/2}\widehat p(\nu)-1}{\nu}V^{(\nu)} .\label{st:freq}
\end{align}
At $\nu=0$, Eq.~\eqref{st:derivative} gives $-\beta V^{(0)}/2$, also the continuous limit since $\widehat p(0)=1$ and $\widehat p'(0)=0$.

To recover real-time evolution, we shift the contour of the scalar Gaussian. For $u,y\in\mathbb R$ and $|y|\le\beta/2$ we have
\begin{equation}
 |p(u-iy)|=\frac{e^{-(u^2-y^2)/(4\gamma)}}{\sqrt{4\pi\gamma}}
          =e^{y^2/(4\gamma)}p(u)\le e^{1/16}p(u).
 \label{st:modkern}
\end{equation}
For fixed real $\nu$, the two vertical sides at $\operatorname{Re}z=\pm L$ contribute at most $\beta e^{1/16+\beta|\nu|/2}p(L)$ in absolute value. Thus $z=u-i\beta/2$ gives
\begin{equation}
 \int_{\mathbb R}p(u-i\beta/2)e^{iu\nu}du
 =e^{-\beta\nu/2}\int_{\mathbb R-i\beta/2}p(z)e^{iz\nu}dz
 =e^{-\beta\nu/2}\widehat p(\nu).
 \label{st:shift}
\end{equation}
The integral equals one at zero. Subtract this value and divide by $\nu$ to obtain
\begin{equation*}
 i\int_{\mathbb R}p(u-i\beta/2)\int_0^u e^{iv\nu}\,dv\,du
 =\int_{\mathbb R}p(u-i\beta/2)\frac{e^{iu\nu}-1}{\nu}\,du
 =\frac{e^{-\beta\nu/2}\widehat p(\nu)-1}{\nu}.
\end{equation*}
The limit at zero passes through the integral by Eq.~\eqref{st:modkern} and $|\int_0^u e^{iv\nu}dv|\le|u|$. We have recovered Eq.~\eqref{st:freq} for every block, proving Eq.~\eqref{st:kernel}.

The contour shift is performed at fixed $\nu$ in finite volume. Its bound on the vertical sides need not be uniform in $\nu$. To control the norms uniformly we first sum the identities over the energy differences, recovering real-time unitary conjugation. In particular,
\begin{align*}
 \left\|\int_0^u\tau_v^{H_s}(V)\,dv\right\|&\le |u|\|V\|,\qquad
 \int_{\mathbb R}|u|p(u)\,du=\frac{2\beta}{\sqrt\pi},\\
 \|K_s\|&\le\frac{2\beta}{\sqrt\pi}\|V\|,\qquad
 \|\eta_s\|\le e^{1/16}\frac{2\beta}{\sqrt\pi}\|V\|.
\end{align*}
These integrable majorants also imply continuity in $s$ by dominated convergence. No estimate on the number of energy differences is needed.
\end{proof}

Differentiating the update in Eq.~\eqref{st:rot} and using $\bar\Phi_s'=\eta_s\bar\Phi_s$ gives the QBP equation
\begin{align*}
 \partial_s e^{-\beta H_s}
 &=\eta_s\bar\Phi_s e^{-\beta H_0}\bar\Phi_s^\dagger
   +\bar\Phi_s e^{-\beta H_0}\bar\Phi_s^\dagger\eta_s^\dagger
 =\eta_s e^{-\beta H_s}+e^{-\beta H_s}\eta_s^\dagger .
\end{align*}
To compare with other QBP generators, consider Eq.~\eqref{st:freq} with a real, even, differentiable multiplier $\widehat p$ satisfying $\widehat p(0)=1$ and call the resulting coefficient of $V^{(\nu)}$ $f(\nu)$. Since $(V^{(\nu)})^\dagger=V^{(-\nu)}$, the Hermitian and anti-Hermitian parts of $\eta_s$ have the following coefficients, with $x=\beta\nu/2$,
\begin{align*}
 \tfrac12[f(\nu)+f(-\nu)]&=\frac{\widehat p(\nu)(e^{-x}-e^x)}{2\nu}
 =-\widehat p(\nu)\frac{\sinh x}{\nu},\\
 \tfrac12[f(\nu)-f(-\nu)]&=\frac{\widehat p(\nu)(e^{-x}+e^x)-2}{2\nu}
 =\frac{\widehat p(\nu)\cosh x-1}{\nu}.
\end{align*}
Setting the first line to $-\beta/2$ gives $\widehat p(\nu)=x/\sinh x$. Substitution reproduces the generator of Hastings~\cite{Hastings2007},
\begin{align*}
 f(\nu)
 &= -\frac{\beta}{2}+\frac{x\coth x-1}{\nu}
  = -\frac{\beta}{2}-\beta\left(\frac{1}{\beta\nu}-\frac{\coth x}{2}\right).
\end{align*}
Setting the second line to zero instead gives $\widehat p(\nu)=1/\cosh x$ and $f(\nu)=-\tanh x/\nu$, the Hermitian generator used by Kim~\cite{Kim2012}. We take the continuous limits at zero. These comparisons concern only the coefficients in energy space. The Gaussian in Eq.~\eqref{st:filters} lets us choose the spatial decay rate after bounding the growth under nonunitary conjugation.

\subsection{Restricting the real-time evolution}
We first bound the cost of restricting the Hamiltonian in a real-time integral. The estimate will apply separately to each cut term. We give the Lieb--Robinson argument to keep track of the dependence on the exponential weight.

\begin{lemma}[Propagation out of a neighborhood]\label{st:propagation}
Let $L=\sum_Z l_Z$ be $H_s$ or any restriction of $H_s$, and let $L_D=\sum_{Z\subseteq D}l_Z$. Take $q=v_0(1+R_0)^2$, so $|Z|\le q$ for each term. If $X[n]\subseteq D$ and $\supp O_X\subseteq X$, then for every $t\in\mathbb R$ and $a>0$,
\begin{align}
 \|\tau_t^L(O_X)-\tau_t^{L_D}(O_X)\|
 &\le \frac{|X|}{q}\|O_X\|\sum_{m>n/R_0}\frac{(2qJ|t|)^m}{m!}\nonumber\\
 &\le \frac{|X|}{q}\|O_X\|e^{-a n}\exp(2qJe^{aR_0}|t|).
 \label{st:path}
\end{align}

\end{lemma}
\begin{proof}
We take $t\ge0$. Replacing $L$ by $-L$ covers negative times. To compare the two evolutions, differentiate $G(u)=\tau_{t-u}^L(\tau_u^{L_D}(O_X))$. This gives
\begin{align}
 G'(u)&=\tau_{t-u}^L\bigl(-i[L,\tau_u^{L_D}(O_X)]
                         +i[L_D,\tau_u^{L_D}(O_X)]\bigr),\nonumber\\
 \tau_t^L(O_X)-\tau_t^{L_D}(O_X)
 &=G(0)-G(t)=-\int_0^tG'(u)\,du\nonumber\\
 &=i\int_0^t\tau_{t-u}^L\bigl([L-L_D,\tau_u^{L_D}(O_X)]\bigr)\,du.\label{st:pathduh}
\end{align}
Since $\tau_u^{L_D}(O_X)$ is supported in $D$, only terms $l_Y$ meeting both $D$ and $D^c$ contribute. For an operator $W$ define
\begin{equation*}
 C_W(X,t)=\sup_{O_X\ne0,\,\supp O_X\subseteq X}\frac{\|[\tau_t^{L_D}(O_X),W]\|}{\|O_X\|}.
\end{equation*}
By unitarity of the outer evolution in Eq.~\eqref{st:pathduh},
\begin{equation}
 \|\tau_t^L(O_X)-\tau_t^{L_D}(O_X)\|
 \le\|O_X\|\sum_{\substack{Y\cap D\ne\varnothing\\Y\not\subseteq D}}
       \int_0^t C_{l_Y}(X,u)\,du .
 \label{st:boundary}
\end{equation}
To obtain a recursion, put $T(t)=\tau_t^{L_D}(O_X)$ and $A(t)=\tau_t^{L_D}(\sum_{Z\subseteq D,\,Z\cap X\ne\varnothing}l_Z)$. Terms disjoint from $X$ commute with $O_X$, so $T'=i[A(t),T]$. The Jacobi identity yields
\begin{equation*}
 \partial_t[T,W]=i[[A(t),T],W]
              =i[A(t),[T,W]]+i[[A(t),W],T].
\end{equation*}
The first term generates a unitary conjugation. In fact, for $R'=iA(t)R$, $R(0)=\id$, we have $R^\dagger R=\id$ and
\begin{align*}
 \partial_t(R^\dagger[T,W]R)&=iR^\dagger[[A(t),W],T]R,\\
 \|[T(t),W]\|
 &\le\|[O_X,W]\|
   +2\int_0^t\|T(u)\|\sum_{\substack{Z\subseteq D\\ Z\cap X\ne\varnothing}}
             \|[\tau_u^{L_D}(l_Z),W]\|\,du .
\end{align*}
Using $\|T(u)\|=\|O_X\|$, dividing by $\|O_X\|$ and taking the supremum gives
\begin{equation}
 C_W(X,t)\le C_W(X,0)+2\sum_{\substack{Z\subseteq D\\ Z\cap X\ne\varnothing}}\|l_Z\|
                 \int_0^t C_W(Z,u)\,du .\label{st:pathrec}
\end{equation}

For fixed $Y$, the first iteration inside Eq.~\eqref{st:boundary} gives
\begin{align*}
 \int_0^t C_{l_Y}(X,u)\,du
 &\le t C_{l_Y}(X,0)
 +2\sum_{\substack{Z_1\subseteq D\\ Z_1\cap X\ne\varnothing}}\|l_{Z_1}\|
       \int_0^tdu\int_0^u C_{l_Y}(Z_1,v)\,dv,\\
 C_{l_Y}(Z,0)&\le 2\|l_Y\|\,\mathbf 1_{\{Z\cap Y\ne\varnothing\}} .
\end{align*}
A nonzero first term requires $X\cap Y\ne\varnothing$. In the next iteration the initial value requires $Z_1\cap Y\ne\varnothing$. In general, set $Z_0=X$, $Z_m=Y$. The term with $m$ time integrals sums over $Z_1,\ldots,Z_{m-1}\subseteq D$ with $Z_j\cap Z_{j-1}\ne\varnothing$ for $1\le j\le m$. The contribution of each such sequence is at most
\begin{equation*}
 \left(\prod_{j=1}^{m}2\|l_{Z_j}\|\right)
 \int_{0<t_m<\cdots<t_1<t}dt_1\cdots dt_m
 =\frac{(2t)^m}{m!}\prod_{j=1}^m\|l_{Z_j}\|.
\end{equation*}
The factor $m!$ counts the orderings of the integration variables in $[0,t]^m$. For each step,
\begin{equation*}
 \sum_{Z'\cap Z\ne\varnothing}\|l_{Z'}\|
 \le\sum_{x\in Z}\sum_{Z'\ni x}\|l_{Z'}\|\le |Z|J .
\end{equation*}
For each completed sequence we may drop the restrictions on the intermediate sets and the final boundary condition, keeping only the successive intersections. In particular, the sum over $Y=Z_m$ is part of the path bound,
\begin{align*}
 \sum_{\substack{Z_1,\ldots,Z_m\\Z_{j-1}\cap Z_j\ne\varnothing\ (1\le j\le m)}}
       \prod_{j=1}^m\|l_{Z_j}\|
 &\le (qJ)^{m-1}\sum_{Z_1\cap X\ne\varnothing}\|l_{Z_1}\|
 \le |X|J(qJ)^{m-1}.
\end{align*}
Here and below the $m=1$ term contains just the sum over $Z_1$. For fixed $Y$, replace the last $C_{l_Y}(\cdot,u)$ after $k\ge1$ substitutions by $2\|l_Y\|$ without a support condition. This bounds the remainder by
\begin{equation*}
 2\|l_Y\|\,2^k|X|J(qJ)^{k-1}\frac{t^{k+1}}{(k+1)!}\ \longrightarrow\ 0 .
\end{equation*}
We take $k\to\infty$ at fixed volume, where there are only finitely many $Y$. We need a uniform bound only for the completed paths. On such a path, choose $x_0\in X\cap Z_1$, $x_j\in Z_j\cap Z_{j+1}$ for $1\le j<m$ and $x_m\in Y\setminus D$. Since $X[n]\subseteq D$,
\begin{align*}
 n<d(X,x_m)
 \le\sum_{j=1}^m d(x_{j-1},x_j)
 \le\sum_{j=1}^m\diam Z_j\le mR_0 .
\end{align*}
Combining the distance constraint with the path sum in Eq.~\eqref{st:boundary} gives the first bound in Eq.~\eqref{st:path} because $(2t)^m|X|J(qJ)^{m-1}=(|X|/q)(2qJt)^m$. For the second, use
\begin{equation*}
 \sum_{m>n/R_0}\frac{(2qJ|t|)^m}{m!}
 \le e^{-an}\sum_{m\ge0}\frac{(2qJe^{aR_0}|t|)^m}{m!}
 =e^{-an}\exp(2qJe^{aR_0}|t|).\qedhere
\end{equation*}
\end{proof}

\begin{lemma}[Restriction error for each cut term]\label{st:shell}
Let $Z_e(L)$ denote any one of the following three integrals.
\begin{equation}
 -\int_{\mathbb R}p(u)\int_0^u\tau_v^L(v_e)\,dv\,du,\qquad
 i\int_{\mathbb R}p(u-i\beta/2)\int_0^u\tau_v^L(v_e)\,dv\,du,\qquad
 \int_{\mathbb R}p(u)\tau_u^L(v_e)\,du .
 \label{st:terms}
\end{equation}
For $L$ as in Lemma~\ref{st:propagation} and $X_e[n]\subseteq D$, each fixed $a>0$ admits a constant $C_a$ independent of $e,s,D,n$ and the volume such that
\begin{equation}
 \|Z_e(L)\|\le C_a\|v_e\|,\qquad
 \|Z_e(L)-Z_e(L_D)\|\le C_a\|v_e\|e^{-a n}.
 \label{st:profiles}
\end{equation}
For $L=H_s$ the dynamics in all three expressions includes every cut term with its coefficient $s$. Only the observable inside $\tau_v^L$ or $\tau_u^L$ has been replaced by $v_e$.
\end{lemma}
\begin{proof}
Put $b=2qJe^{aR_0}$. Since $|X_e|\le q$, Lemma~\ref{st:propagation} gives
\begin{align*}
 \|\tau_u^L(v_e)-\tau_u^{L_D}(v_e)\|&\le\|v_e\|e^{-a n+b|u|},\\
 \left\|\int_0^u(\tau_v^L(v_e)-\tau_v^{L_D}(v_e))\,dv\right\|
 &\le \|v_e\|e^{-a n}\int_0^{|u|}e^{bv}dv
 \le\|v_e\|e^{-a n}|u|e^{b|u|}.
\end{align*}
We integrate the first bound against $p(u)$ and the second against $p(u)$ or $|p(u-i\beta/2)|$. Completing the square, we obtain for any $b\ge0$
\begin{align}
 \int_{\mathbb R}p(u)e^{b|u|}du
 &=\frac{2}{\sqrt{4\pi\gamma}}\int_0^\infty e^{-u^2/(4\gamma)+bu}du\nonumber\\
 &=\frac{2e^{\gamma b^2}}{\sqrt{4\pi\gamma}}
 \int_0^\infty e^{-(u-2\gamma b)^2/(4\gamma)}du
 \le 2e^{\gamma b^2}.
 \label{st:mom}
\end{align}
For $y=0,\beta/2$ use Eq.~\eqref{st:modkern} and $|u|\le\beta e^{|u|/\beta}$ to bound the first moment,
\begin{equation*}
 \int_{\mathbb R}|p(u-iy)|\,|u|e^{b|u|}du
 \le\beta e^{1/16}\int_{\mathbb R}p(u)e^{(b+1/\beta)|u|}du
 \le 2\beta e^{1/16+\gamma(b+1/\beta)^2}.
\end{equation*}
Multiplying the respective bounds by $\|v_e\|e^{-a n}$ gives the restriction errors. For $\|Z_e(L)\|$, use $\|\tau_u^L(v_e)\|=\|v_e\|$ and the same integrals with $b=0$. The constants may grow with $a$.
For instance, both bounds in Eq.~\eqref{st:profiles} hold for all three integrals with
\begin{align*}
 C_a=\max\!\left\{2 e^{\gamma b^2},\,
                 2\beta e^{1/16+\gamma(b+1/\beta)^2}\right\},\qquad b=2qJe^{aR_0}.
\end{align*}
We choose $a$ independently of $n,g,r$ and the volume.
\end{proof}

\subsection{Nonunitary conjugation along the cut}
For a translation-invariant spin chain with finite-range interactions, Araki proved that the infinite-volume time evolution of a local observable extends to an entire function of time~\cite{Araki}. For interactions with an exponentially decaying tail, Pérez-García and Pérez-Hernández established analyticity in a strip about the real axis~\cite{Perez}. In our problem the generator $\eta_s$ depends on $s$ and need not be Hermitian. We derive the required finite-volume estimate directly. By grouping the spins with label $j$ into the tensor factor $\bigotimes_{x:\pi(x)=j}\mathcal H_x$, we can work on the chain of labels. The dimensions of these factors may grow with the system size.
A label with no sites is assigned the one-dimensional factor $\mathbb C$. On a cycle an interval means any connected set of labels, including the whole cycle. Its length is the number of labels it contains.

\begin{lemma}[Conjugation on an interval]\label{st:interlemma}
On a finite open or periodic chain, let $D(s)=\sum_I D_I(s)$, where each $D_I(s)$ is continuous in $s$ and supported on a nonempty interval $I$. Define
\begin{equation}
 M_\xi=\sup_{0\le s\le1,\,j}\sum_{I\ni j}\|D_I(s)\|e^{\xi |I|}\quad(\xi\ge0),
 \qquad P'(s)=D(s)P(s),\quad P(0)=\id .
 \label{st:weights}
\end{equation}
If $O$ is supported on an interval of length $m$, then for $0\le a\le b\le1$ and $T=b-a$ we have
\begin{equation}
 \|P(b)P(a)^{-1} O P(a)P(b)^{-1}\|
 \le \|O\|\exp\!\bigl(2M_0mT+4T M_{2M_0T}\bigr).\label{st:interval}
\end{equation}
The operators $D_I(s)$ need not be Hermitian.
\end{lemma}
\begin{proof}
First, $P$ is invertible even when $D$ is not anti-Hermitian. The solution of $R'=-RD$, $R(0)=\id$ satisfies $(RP)'=-RDP+RDP=0$. Thus $RP=\id$ and $R=P^{-1}$ in finite dimension. Let $J$ be the initial interval of length $m$. To separate terms inside $J$ from terms that enlarge it, write
\begin{align*}
 \mathcal A(v,u)O&=P(v)P(u)^{-1}O P(u)P(v)^{-1},\\
 D_J^{\rm in}(s)&=\sum_{I\subseteq J}D_I(s),\qquad
 \mathcal E(J)=\{I:I\cap J\ne\varnothing,\ I\not\subseteq J\}.
\end{align*}
The generator acts on the left when we differentiate the final point and on the right when we differentiate the initial point. In fact,
\begin{align*}
 \partial_v\big[P(v)P(u)^{-1}\big]&=D(v)P(v)P(u)^{-1},\\
 \partial_u\big[P(v)P(u)^{-1}\big]&=-P(v)P(u)^{-1}D(u).
\end{align*}
Write $\mathcal A_J$ for the conjugation generated by $D_J^{\rm in}$. It preserves support in $J$. Using $(P^{-1})'=-P^{-1}D$ gives
\begin{align*}
 \partial_v\mathcal A(v,u)O&=[D(v),\mathcal A(v,u)O],&
 \partial_u\mathcal A(v,u)O&=-\mathcal A(v,u)[D(u),O].
\end{align*}
The same equations hold with $D_J^{\rm in}$ and $\mathcal A_J$. Since
\begin{equation*}
 \|D_J^{\rm in}(w)\|\le\sum_{I\subseteq J}\|D_I(w)\|
 \le\sum_{j\in J}\sum_{I\ni j}\|D_I(w)\|\le M_0|J| ,
\end{equation*}
iteration of the integrated commutator equation yields
\begin{align}
 \|\mathcal A_J(v,u)O\|
 &\le\|O\|+2M_0|J|\int_u^v\|\mathcal A_J(w,u)O\|\,dw\nonumber\\
 &\le\|O\|\sum_{k\ge0}\frac{(2M_0|J|(v-u))^k}{k!}
 =e^{2M_0|J|(v-u)}\|O\| .\label{st:inside}
\end{align}
Applying this estimate to the whole chain would put the length of the cut in the exponent. Instead, we use it up to the first enlargement of $J$. Differentiating the product of the two evolutions gives
\begin{align*}
 \partial_u\{\mathcal A(b,u)\mathcal A_J(u,a)O\}
 &=-\mathcal A(b,u)[D(u)-D_J^{\rm in}(u),\mathcal A_J(u,a)O]\\
 &=-\mathcal A(b,u)\sum_{I\in\mathcal E(J)}
           [D_I(u),\mathcal A_J(u,a)O].
\end{align*}
Terms disjoint from $J$ commute with the evolved observable. The values of the product at $u=a,b$ are $\mathcal A(b,a)O$ and $\mathcal A_J(b,a)O$, respectively. Hence
\begin{align}
 \mathcal A(b,a)O
 =\mathcal A_J(b,a)O
 +\int_a^bdu\,\mathcal A(b,u)\sum_{I\in\mathcal E(J)}
        [D_I(u),\mathcal A_J(u,a)O].\label{st:extend}
\end{align}
To see how to iterate this identity, write $\mathcal L_I(u)X=[D_I(u),X]$. If $I_1\in\mathcal E(J_0)$ and $J_0=J$, then
\begin{equation*}
 O_1=\mathcal L_{I_1}(u_1)\mathcal A_{J_0}(u_1,a)O,\qquad
 \supp O_1\subseteq J_1=J_0\cup I_1 .
\end{equation*}
The union is again an interval. Apply Eq.~\eqref{st:extend} with $(a,J,O)$ replaced by $(u_1,J_1,O_1)$ in the integral. The terms with zero, one, and at least two enlargements are
\begin{align}
 \mathcal A(b,a)O
 &=\mathcal A_{J_0}(b,a)O\nonumber\\
 &\quad+\int_a^bdu_1\sum_{I_1\in\mathcal E(J_0)}
      \mathcal A_{J_1}(b,u_1)\mathcal L_{I_1}(u_1)\mathcal A_{J_0}(u_1,a)O\nonumber\\
 &\quad+\int_a^bdu_1\int_{u_1}^bdu_2
     \sum_{I_1\in\mathcal E(J_0)}\sum_{I_2\in\mathcal E(J_1)}
       \mathcal A(b,u_2)\mathcal L_{I_2}(u_2)\mathcal A_{J_1}(u_2,u_1)
       \mathcal L_{I_1}(u_1)\mathcal A_{J_0}(u_1,a)O .\label{st:second}
\end{align}
Only the last line still contains the full evolution. At the next step its first factor becomes $\mathcal A_{J_2}(b,u_2)$ in the term with exactly two enlargements, where $J_2=J_1\cup I_2$. In general, set $J_j=J_{j-1}\cup I_j$, $u_0=a$, $u_{k+1}=b$. The integrand for exactly $k$ enlargements is
\begin{equation*}
 \mathcal A_{J_k}(b,u_k)\mathcal L_{I_k}(u_k)
 \mathcal A_{J_{k-1}}(u_k,u_{k-1})\cdots
 \mathcal L_{I_1}(u_1)\mathcal A_{J_0}(u_1,a)O .
\end{equation*}
Each enlargement adds at least one label, so the expansion terminates. On a cycle every proper $J_j$ is an arc and the expansion stops once $J_j$ covers the cycle.

If $J$ is the whole chain, $\mathcal E(J)$ is empty. Otherwise, for $I\in\mathcal E(J)$ take a path inside $I$ from $I\cap J$ to $I\setminus J$. The first edge leaving $J$ starts at an endpoint of $J$. This also applies to an arc crossing the origin of a cyclic labeling. Write $j_{\rm L},j_{\rm R}$ for the two endpoints, allowing them to coincide for a singleton. A term containing both is counted at most twice. Hence
\begin{align}
 \sum_{I\in\mathcal E(J)}2\|D_I(u)\|e^{\xi |I|}
 &\le 2\sum_{I\ni j_{\rm L}}\|D_I(u)\|e^{\xi |I|}
       +2\sum_{I\ni j_{\rm R}}\|D_I(u)\|e^{\xi |I|}
 \le 4M_\xi.\label{st:endpoints}
\end{align}
One factor of two comes from the commutator and the other from the two endpoints. This bound is independent of $|J|$. By Eq.~\eqref{st:inside} the integrand above has norm at most
\begin{equation*}
 \|O\|\prod_{j=0}^{k} e^{2M_0|J_j|(u_{j+1}-u_j)}
        \prod_{j=1}^{k}2\|D_{I_j}(u_j)\| .
\end{equation*}
Using $|J_j|\le m+\sum_{\ell=1}^j|I_\ell|$ and interchanging the finite sums gives
\begin{align*}
 \sum_{j=0}^{k}|J_j|(u_{j+1}-u_j)
 &\le m\sum_{j=0}^{k}(u_{j+1}-u_j)
      +\sum_{\ell=1}^k |I_\ell|\sum_{j=\ell}^k(u_{j+1}-u_j)\\
 &=mT+\sum_{\ell=1}^k|I_\ell|(b-u_\ell)
 \le mT+T\sum_{\ell=1}^k|I_\ell|.
\end{align*}
Thus each $I_j$ contributes a separate exponential weight,
\begin{align}
 \prod_{j=0}^{k}e^{2M_0|J_j|(u_{j+1}-u_j)}
 \prod_{j=1}^{k}2\|D_{I_j}(u_j)\|
 &\le e^{2M_0mT}\prod_{j=1}^k
       \bigl(2\|D_{I_j}(u_j)\|e^{2M_0T|I_j|}\bigr).
 \label{st:history}
\end{align}
For fixed $I_1,\ldots,I_{k-1}$, Eq.~\eqref{st:endpoints} bounds the sum over $I_k\in\mathcal E(J_{k-1})$ by $4M_{2M_0T}$ independently of $J_{k-1}$. Summing successively back to $I_1$ gives $(4M_{2M_0T})^k$. Extending the finite sum of bounds to all $k\ge0$ yields
\begin{align*}
 \|\mathcal A(b,a)O\|
 &\le\|O\|e^{2M_0mT}\sum_{k\ge0}(4M_{2M_0T})^k
       \int_{a<u_1<\cdots<u_k<b}du_1\cdots du_k\\
 &=\|O\|e^{2M_0mT}\sum_{k\ge0}\frac{(4M_{2M_0T}T)^k}{k!}
 =\|O\|e^{2M_0mT+4M_{2M_0T}T}.
\end{align*}
This proves Eq.~\eqref{st:interval}.
\end{proof}

\subsection{From physical neighborhoods to intervals of labels}

\begin{lemma}[Interaction strength at a fixed label]\label{st:projectlemma}
For any $Z_e(L)$ in Eq.~\eqref{st:terms} there is a decomposition, linear in $Z_e(L)$ for fixed $e$, such that for every $a>0$,
\begin{equation}
 Z_e(L)=\sum_{n\ge0}Z_e(L)^{[n]},\qquad
 \supp Z_e(L)^{[n]}\subseteq X_e[n],\qquad
 \|Z_e(L)^{[n]}\|\le C_a\|v_e\|e^{-a n}.
 \label{st:shells}
\end{equation}
For $L=H_s$ or $L=(H_s)_{N_r}$, the sum $\sum_e Z_e(L)$ has an interval decomposition satisfying Eq.~\eqref{st:weights} with $M_\xi$ bounded independently of $r$, $g$, and the volume for each fixed $\xi\ge0$.
\end{lemma}

\begin{proof}
Fix $e$ and abbreviate $Z=Z_e(L)$ and $X=X_e[n]$. Let $E_n$ denote the normalized partial trace onto $X$, extended by the identity on $X^c$. With normalized Haar measure on the unitary group of $\mathcal H_{X^c}$ we have
\begin{equation*}
 E_n Z=\frac{\tr_{X^c} Z}{\dim\mathcal H_{X^c}}\otimes\id_{X^c}
 =\int (\id_X\otimes W)Z(\id_X\otimes W^\dagger)\,dW .
\end{equation*}
Indeed, the average commutes with every unitary on $X^c$ and has the same partial trace as $Z$. Consequently, $\|E_nZ\|\le\int\|Z\|dW=\|Z\|$. For every $O$ supported in $X$, $E_nO=O$. Taking $O=Z_e(L_X)$ in the resulting bound gives
\begin{align}
 \|Z-E_n Z\|&=\|(Z-O)-E_n(Z-O)\|\le2\|Z-O\|\nonumber\\
 &\le 2\|Z_e(L)-Z_e(L_X)\|\le C_a\|v_e\|e^{-a n}.
 \label{st:project}
\end{align}
Here $L_X$ keeps precisely the interactions supported inside $X$. For $L=(H_s)_{N_r}$ the restriction $L_X$ keeps the terms in $N_r\cap X$. Lemma~\ref{st:shell} still applies for $n>r$, since in $L$ the terms extending outside $N_r$ already have coefficient zero.

Define the shells by successive differences. For $X_e[N]=\Lambda$,
\begin{align*}
 Z^{[0]}&=E_0Z,\qquad Z^{[n]}=(E_n-E_{n-1})Z\quad(n\ge1),\\
 \sum_{n=0}^N Z^{[n]}&=E_NZ=Z,\qquad
 \|Z^{[0]}\|\le\|Z\|\le C_a\|v_e\|,\\
 \|Z^{[n]}\|
 &\le\|Z-E_{n-1}Z\|+\|Z-E_nZ\|
 \le C_a(1+e^a)\|v_e\|e^{-a n}\quad(n\ge1).
\end{align*}
Absorbing $1+e^a$ in the constant proves Eq.~\eqref{st:shells}. A shell can act anywhere in $X_e[n]$, including its interior. For $n>N$ both projections are the identity. In particular, only finitely many shells occur at fixed volume. For $L=H_s$ or a fixed restriction of $H_s$, each shell depends continuously on $s$ by dominated convergence in Eq.~\eqref{st:terms}.

We now use the geometry in Eq.~\eqref{eq:labels}. Collect all shells assigned to the same interval,
\begin{equation*}
 I_{e,n}=\{j:d_{\rm ch}(j,u_e)\le\ell_n\},\qquad
 D_I(s)=\sum_{e,n:\,I_{e,n}=I}Z_e(L)^{[n]} .
\end{equation*}
Since $\pi(X_e[n])\subseteq I_{e,n}$, the support of $D_I(s)$ lies in $I$. The common radius $\ell_n$ gives a bound on both $|I_{e,n}|$ and the number of possible centers whose interval contains $j$. We never require the intervals at different $n$ to be nested. In fact,
\begin{align*}
 |I_{e,n}|&\le 2\ell_n+1\le c_0+c_1n,\\
 \sum_{e:j\in I_{e,n}}\|v_e\|
 &=\sum_{u:d_{\rm ch}(u,j)\le\ell_n}\ \sum_{e:u_e=u}\|v_e\|
 \le (2\ell_n+1)J_\partial\le(c_0+c_1n)J_\partial .
\end{align*}
For $\xi\ge0$ choose $a>\xi c_1$ in Eq.~\eqref{st:shells}. Putting $z=e^{-(a-\xi c_1)}<1$ we obtain
\begin{align}
 \sum_{I\ni j}\|D_I(s)\|e^{\xi|I|}
 &\le C_a\sum_{n\ge0}e^{\xi(c_0+c_1n)}e^{-a n}
                  \sum_{e:j\in I_{e,n}}\|v_e\|\nonumber\\
 &\le C_a J_\partial e^{\xi c_0}\sum_{n\ge0}(c_0+c_1n)z^n
 =C_a J_\partial e^{\xi c_0}\left(\frac{c_0}{1-z}+\frac{c_1z}{(1-z)^2}\right).
 \label{st:strength}
\end{align}
This bound is uniform in $s,j$. Only $J_\partial$ enters from the sum over cut terms. The argument uses operator norms throughout, so it is independent of the dimensions of the grouped tensor factors.
\end{proof}

We specify the order in which the constants are fixed. First use Eq.~\eqref{st:strength} at $\xi=0$, $a=1$ to obtain $M_0\le m_0$ independently of the cut length. Next use $\xi=2m_0$ with a new $a>2m_0c_1$. For $0\le T\le1$ this bounds $M_{2M_0T}\le M_{2m_0}$. For an operator in $X_e[n]$, Lemma~\ref{st:interlemma} therefore bounds the amplification by
\begin{equation}
 e^{2M_0|I_{e,n}|T+4T M_{2M_0T}}
 \le \exp(2m_0 c_0+4 M_{2m_0})\,e^{2m_0 c_1n}
 \le C e^{b_* n},\qquad b_*=1+2m_0c_1 .
 \label{st:amplification}
\end{equation}
In particular, $b_*$ is fixed before choosing the decay rate for the error to be conjugated.

\subsection{Comparison of the full and restricted Gibbs updates}
Since $X_e\subseteq N_r$ for all $e$, we have $h_{s,r}=(H_s)_{N_r}=h_{0,r}+sV$ and $h_r=h_{1,r}$. We repeat the construction with the same $p$ and with the Hamiltonian restricted to $N_r$,
\begin{align*}
 K_{r,s}&=-\int_{\mathbb R}p(u)\int_0^u\tau_v^{h_{s,r}}(V)\,dv\,du,\qquad
 \partial_s U_{r,s}=-iK_{r,s}U_{r,s},\quad U_{r,0}=\id,\\
 \bar\Phi_{r,s}&=e^{-\beta h_{s,r}/2}U_{r,s}e^{\beta h_{0,r}/2},\\
 \eta_{r,s}&=(\partial_s\bar\Phi_{r,s})\bar\Phi_{r,s}^{-1}
   =i\int_{\mathbb R}p(u-i\beta/2)\int_0^u\tau_v^{h_{s,r}}(V)\,dv\,du .
\end{align*}
We extend all restricted operators by the identity outside $N_r$. To put the factors in the order required on the upper edge of the strip, take adjoints at $s=1$,
\begin{align}
 Q_s=U_s^\dagger,\quad Q=Q_1,\qquad
 Q_{r,s}=U_{r,s}^\dagger,\quad Q_r=Q_{r,1},\qquad
 \bar h_r=Q_r h_r Q_r^\dagger,\nonumber\\
 \Phi=\bar\Phi_1^\dagger=e^{\beta H_0/2}Qe^{-\beta H/2},\qquad
 \Phi_r=\bar\Phi_{r,1}^\dagger=e^{\beta h_{0,r}/2}Q_r e^{-\beta h_r/2}.
 \label{st:right}
\end{align}
Thus $\Phi^\dagger e^{-\beta H_0}\Phi=e^{-\beta H}$ and $\Phi_r^\dagger e^{-\beta h_{0,r}}\Phi_r=e^{-\beta h_r}$.

\begin{lemma}[Relative Gibbs update and rotated Hamiltonian]\label{st:comparison}
Under Eqs.~\eqref{eq:local-data} and \eqref{eq:labels}, for each fixed $\mu>0$ we have
\begin{align}
 \|\Phi^{-1}\Phi_r-\id\|&\le \exp(C_\mu g e^{-\mu r})-1,\label{st:ratio}\\
 \sup_{0\le s\le1}\|Q_s-Q_{r,s}\|&\le C_\mu g e^{-\mu r},\label{st:unitary}\\
 \|(QHQ^\dagger-H_0)-(\bar h_r-h_{0,r})\|&\le C_\mu(g+g^2)e^{-\mu r},\qquad
 \max\{\|QHQ^\dagger-H_0\|,\|\bar h_r-h_{0,r}\|\}\le g.\label{st:drift}
\end{align}
The constant $C_\mu$ is independent of $g$, $r$, and the volume.
\end{lemma}
\begin{proof}
The order of the factors matters in Eq.~\eqref{st:ratio}. The bound $\|\Phi^{-1}\|\|\Phi_r-\Phi\|$ would require a separate estimate of $\|\Phi^{-1}\|$, which can grow exponentially in $g$. For example, take $H_0=0$ and $V$ a sum of disjoint Ising bonds crossing the cut. Then $[H_s,V]=0$ and $K_s=0$, so $\|\Phi^{-1}\|=\|e^{\beta V/2}\|=e^{\beta g/2}$ even though $\Phi=\Phi_r$. We derive an equation for the relative update itself. Set
\begin{equation*}
 P_s=\bar\Phi_{r,1}\bar\Phi_{r,s}^{-1},\qquad
 Y_s=P_s\bar\Phi_s\bar\Phi_{r,1}^{-1}.
\end{equation*}
Here $P_s$ evolves a vector from $s$ to $1$ with generator $\eta_{r,s}$, so $s$ is the initial time. The initial conditions $\bar\Phi_0=\bar\Phi_{r,0}=\id$ give
\begin{align*}
 P_0&=\bar\Phi_{r,1},\qquad P_1=\id,\qquad
 Y_0=\id,\qquad Y_1=\bar\Phi_1\bar\Phi_{r,1}^{-1},\\
 (Y_1^{-1})^\dagger
 &=(\bar\Phi_{r,1}\bar\Phi_1^{-1})^\dagger
 =(\bar\Phi_1^\dagger)^{-1}\bar\Phi_{r,1}^\dagger=\Phi^{-1}\Phi_r .
\end{align*}
Differentiating first the inverse and then the product gives
\begin{align}
 (\bar\Phi_{r,s}^{-1})'
 &=-\bar\Phi_{r,s}^{-1}\bar\Phi'_{r,s}\bar\Phi_{r,s}^{-1}
   =-\bar\Phi_{r,s}^{-1}\eta_{r,s},\qquad P_s'=-P_s\eta_{r,s},\nonumber\\
 Y_s'&=-P_s\eta_{r,s}\bar\Phi_s\bar\Phi_{r,1}^{-1}
          +P_s\eta_s\bar\Phi_s\bar\Phi_{r,1}^{-1}
     =P_s(\eta_s-\eta_{r,s})P_s^{-1}Y_s .\label{st:y}
\end{align}

Take $Z_e$ from the middle integral in Eq.~\eqref{st:terms} and put $\delta_e=Z_e(H_s)-Z_e(h_{s,r})$. We have $\eta_s-\eta_{r,s}=\sum_e\delta_e$. Since $X_e[r]\subseteq N_r$, Lemma~\ref{st:shell} gives $\|\delta_e\|\le C_a\|v_e\|e^{-ar}$. For the projections associated with $e$ we can group the shells as
\begin{align*}
 \delta_e&=E_r\delta_e+\sum_{n>r}(E_n-E_{n-1})\delta_e,\qquad
 E_r\delta_e=\sum_{n=0}^r\delta_e^{[n]}.
\end{align*}
In this grouping the first term is supported on $X_e[r]$, but the individual shells with $n<r$ need not vanish. Contractivity and Eq.~\eqref{st:shells} give two bounds on the individual shells,
\begin{align*}
 \|\delta_e^{[0]}\|&\le\|\delta_e\|,\qquad
 \|\delta_e^{[n]}\|\le2\|\delta_e\|\le 2 C_a\|v_e\|e^{-ar}\quad(n\ge1),\\
 \|\delta_e^{[n]}\|&\le\|Z_e(H_s)^{[n]}\|+\|Z_e(h_{s,r})^{[n]}\|
 \le 2 C_a\|v_e\|e^{-an}\quad(n\ge0).
\end{align*}
The restriction radius $r$ and the shell index $n$ are independent. Use the first bound up to $r$ and the second beyond $r$. Apply Lemma~\ref{st:interlemma} to $D(u)=\eta_{r,u}$ with initial point $s$ and final point $1$. Its propagator is precisely $P_s=\bar\Phi_{r,1}\bar\Phi_{r,s}^{-1}$, although $\partial_s P_s=-P_s\eta_{r,s}$ acts from the right. Thus Eq.~\eqref{st:amplification} applies directly to $P_s\delta_e^{[n]}P_s^{-1}$. For $a>b_*$ we obtain
\begin{align}
 \|P_s(\eta_s-\eta_{r,s})P_s^{-1}\|
 &\le \sum_e\sum_{n\ge0}Ce^{b_* n}\|\delta_e^{[n]}\|\nonumber\\
 &\le C_a\sum_e\|v_e\|\left[e^{-ar}\sum_{n=0}^r e^{b_* n}
                           +\sum_{n=r+1}^\infty e^{-(a-b_*)n}\right]\nonumber\\
 &\le C_a g e^{-(a-b_*)r}
 \left(\frac1{1-e^{-b_*}}+\frac{e^{-(a-b_*)}}{1-e^{-(a-b_*)}}\right).
 \label{st:shellsum}
\end{align}
Choosing $a=b_*+\mu$ bounds the last line by $C_\mu g e^{-\mu r}$. In particular, the total strength $g$ enters only through the sum over $e$. Write $G_s=P_s(\eta_s-\eta_{r,s})P_s^{-1}$. By Eq.~\eqref{st:y},
\begin{align*}
 (Y_s^{-1})'&=-Y_s^{-1}G_s,\qquad
 Y_s^{-1}=\id-\int_0^sY_u^{-1}G_u\,du,\\
 Y_1^{-1}-\id
 &=\sum_{k\ge1}(-1)^k
 \int_{0<u_1<\cdots<u_k<1}G_{u_1}\cdots G_{u_k}\,du_1\cdots du_k .
\end{align*}
In the equation for $Y_s^{-1}$ the generator acts on the right, so the earliest time is on the left in this series. For example, the quadratic term is $\int_0^1du_2\int_0^{u_2}du_1\, G_{u_1}G_{u_2}$. After $k$ substitutions the norm of the remaining integral is bounded by
\begin{align*}
 \sup_{s\in[0,1]}\|Y_s^{-1}\|\,
 \frac{1}{k!}\left(\int_0^1\|G_u\|\,du\right)^k
 \xrightarrow{k\to\infty}0 .
\end{align*}
The supremum is finite by continuity at fixed volume. The bound on the product of generators is symmetric in the integration variables, so the convergent series gives
\begin{align*}
 \|\Phi^{-1}\Phi_r-\id\|
 &=\|Y_1^{-1}-\id\|
 \le\sum_{k\ge1}\frac1{k!}\left(\int_0^1\|G_u\|\,du\right)^k
 \le \exp(C_\mu g e^{-\mu r})-1 .
\end{align*}
This proves Eq.~\eqref{st:ratio} without a smallness assumption on $g e^{-\mu r}$.

For the unitary rotations, Lemma~\ref{st:shell} gives
\begin{equation*}
 \|K_s-K_{r,s}\|\le\sum_e C_\mu\|v_e\|e^{-\mu r}=C_\mu g e^{-\mu r}.
\end{equation*}
Unitary factors on either side preserve the norm. We therefore find
\begin{align*}
 (U_s^\dagger U_{r,s})'
 &=iU_s^\dagger K_s U_{r,s}-iU_s^\dagger K_{r,s}U_{r,s}
 =iU_s^\dagger(K_s-K_{r,s})U_{r,s},\\
 U_s^\dagger U_{r,s}-\id&=i\int_0^s U_v^\dagger(K_v-K_{r,v})U_{r,v}\,dv,\\
 \|Q_s-Q_{r,s}\|&=\|U_s^\dagger U_{r,s}-\id\|
 \le\int_0^s\|K_v-K_{r,v}\|\,dv\le C_\mu g e^{-\mu r}.
\end{align*}
Taking the supremum in $s$ gives Eq.~\eqref{st:unitary}.

Finally, consider the two averages
\begin{equation*}
 B_s=\int_{\mathbb R}p(u)\tau_u^{H_s}(V)\,du,\qquad
 B_{r,s}=\int_{\mathbb R}p(u)\tau_u^{h_{s,r}}(V)\,du .
\end{equation*}
Positivity and normalization of $p$, followed by Lemma~\ref{st:shell}, give
\begin{align*}
 \max\{\|B_s\|,\|B_{r,s}\|\}
 &\le\int_{\mathbb R}p(u)\|V\|du=\|V\|\le g,\qquad
 \|B_s-B_{r,s}\|\le C_\mu g e^{-\mu r}.
\end{align*}
Integrate Eq.~\eqref{st:rot} from $s=0$ to $1$ in the two systems. Since $Q_0=Q_{r,0}=\id$,
\begin{equation*}
 QHQ^\dagger-H_0=\int_0^1 Q_s B_sQ_s^\dagger\,ds,\qquad
 \bar h_r-h_{0,r}=\int_0^1 Q_{r,s} B_{r,s}Q_{r,s}^\dagger\,ds .
\end{equation*}
Each integral has norm at most $g$. To estimate the difference, add and subtract terms in the integrand to obtain
\begin{align*}
 Q_s B_sQ_s^\dagger-Q_{r,s}B_{r,s}Q_{r,s}^\dagger
 &=Q_s(B_s-B_{r,s})Q_s^\dagger\\
 &\quad+(Q_s-Q_{r,s})B_{r,s}Q_s^\dagger
       +Q_{r,s}B_{r,s}(Q_s^\dagger-Q_{r,s}^\dagger).
\end{align*}
Each of the last two terms carries one factor $g$ from $\|B_{r,s}\|$ and a second from Eq.~\eqref{st:unitary}. Hence
\begin{align*}
 \|(QHQ^\dagger-H_0)-(\bar h_r-h_{0,r})\|
 &\le\int_0^1\bigl(\|B_s-B_{r,s}\|+2g\|Q_s-Q_{r,s}\|\bigr)ds\\
 &\le C_\mu(g+g^2)e^{-\mu r}.
\end{align*}
This proves Eq.~\eqref{st:drift}.
\end{proof}
\section{Local approximation on the two boundaries of the strip}\label{sec:dynamics}

We now take $\omega=Q\rho Q^\dagger$, where $Q$ is the rotation in Eq.~\eqref{st:right}. Write $\bar H=QHQ^\dagger$ and $\bar h_r=Q_r h_rQ_r^\dagger$. To construct a trial operator on $N_r$, we first separate the scalar in the product of the two modular powers. The spectral calculus gives
\[
 \sigma^{iw}=e^{-iw\log Z_0}e^{-i\beta w H_0},\qquad
 \omega^{-iw}=e^{iw\log Z}e^{i\beta w\bar H}.
\]
We replace the Hamiltonians in the product by their counterparts on $N_r$ and keep the same scalar. Thus
\begin{align}
 U(w)&=\sigma^{iw}\omega^{-iw}
      =e^{ic_Zw}e^{-i\beta w H_0}e^{i\beta w\bar H},
       &c_Z&=\log(Z/Z_0),\nonumber\\
 u_r(w)&=e^{ic_Zw}e^{-i\beta w h_{0,r}}e^{i\beta w\bar h_r},
       &U(0)&=u_r(0)=\id .\label{dy:family}
\end{align}
The common scalar cancels in $U(w)^{-1}u_r(w)$. Its modulus is one for $w=t$ and $e^{-c_Z/2}$ for $w=t+i/2$. Both functions are entire and bounded on the strip $0\le\operatorname{Im}w\le1/2$ for each finite system. Indeed, for $0\le y\le1/2$, unitarity of the real-time factors gives
\[
 \|U(t+iy)\|\le e^{|c_Z|/2}
 e^{\beta\|H_0\|/2}e^{\beta\|\bar H\|/2}.
\]
The same estimate holds for $u_r$ with $H_0,\bar H$ replaced by $h_{0,r},\bar h_r$. These estimates depend on the volume. Our goal is to bound the weighted errors in terms of the strength $g$ of the cut. On the real axis we need a factor of $|t|$ to cancel the singularity of the kernel. On the upper boundary we need a relative error estimate because $\Phi$ and $\Phi_r$ can have large norms. We write $u=\beta t$ for physical time.

\subsection{Localization under unitary evolution}
We use a Lieb--Robinson bound for time-dependent interactions~\cite{NSY}. We give the argument because we also need to apply it to the generator $K_s$ of the gauge rotation, whose support extends along the cut.

\begin{lemma}[Real-time localization]\label{dy:lrlemma}
Let $L(s)=\sum_Z L_Z(s)$, where $L_Z(s)$ is self-adjoint, supported on $Z$, and piecewise continuous on the time interval under consideration. Set $\alpha_{s,s'}(O)=U(s,s')^\dagger O U(s,s')$, where $\partial_s U(s,s')=-iL(s)U(s,s')$ and $U(s',s')=\id$. For $b>0$ define $L_b$ as in the first line below. If $L_b<\infty$, then the second line holds for every $O_Y$ supported on $Y$.
\begin{align}
 L_b&=\sup_{s,x}\sum_{Z\ni x}|Z|\norm{L_Z(s)}e^{b\diam Z},\nonumber\\
 \norm{(1-\mathbb E_{Y[m]})\alpha_{s,s'}(O_Y)}
 &\le 2|Y|\norm{O_Y}\exp(2L_b|s-s'|-bm),\qquad m\ge0 .\label{dy:lr}
\end{align}

\end{lemma}

\begin{proof}
Let $\mathbb E_Y$ denote normalized partial trace onto $Y$, with the identity on $Y^c$ restored. For $d_{Y^c}=\dim\mathcal H_{Y^c}$ and normalized Haar measure $dB'$,
\[
 \mathbb E_Y(O)=\frac{\tr_{Y^c}O}{d_{Y^c}}\otimes\id_{Y^c}
 =\int_{\mathcal U(\mathcal H_{Y^c})} B' O(B')^\dagger\,dB'.
\]
Indeed, the average commutes with every unitary on $Y^c$, and its partial trace over $Y^c$ is $\tr_{Y^c}O$. Thus $\|\mathbb E_Y(O)\|\le\|O\|$ and
\[
 \|(1-\mathbb E_Y)O\|
 =\left\|\int[O,B'](B')^\dagger\,dB'\right\|
 \le\sup_{B'}\|[O,B']\|.
\]
Fix a unitary $B'$ supported outside $Y[m]$. With $s'$ fixed and $\alpha=\alpha_{s,s'}$, define
\[
 C(S,s)=\sup_{0\ne O_S,\,\supp O_S\subseteq S}
 \frac{\|[\alpha(O_S),B']\|}{\|O_S\|}.
\]
First take $s\ge s'$. We differentiate on each interval of continuity and sum the integrated identities, using continuity of the propagator at the endpoints. Terms disjoint from $S$ commute with $O_S$. Hence $\partial_s\alpha(O_S)=i\sum_{Z\cap S\ne\varnothing}\alpha([L_Z(s),O_S])$, and the Jacobi identity yields
\begin{align*}
 \partial_s[\alpha(O_S),B']
 &=i\sum_{Z\cap S\ne\varnothing}[\alpha(L_Z(s)),[\alpha(O_S),B']]\\
 &\quad-i\sum_{Z\cap S\ne\varnothing}[\alpha(O_S),[\alpha(L_Z(s)),B']].
\end{align*}
The first sum has the form $i[M,X]$ with $M=M^\dagger$ and $X=[\alpha(O_S),B']$. If $X'=i[M,X]+R$ and $W'=iMW$, $W(s')=\id$, then
\begin{align*}
 (W^\dagger XW)'&=W^\dagger(-iMX+i[M,X]+R+iXM)W=W^\dagger RW,\\
 \|X(s)\|&\le\|X(s')\|+\int_{s'}^s\|R(v)\|\,dv\qquad (s\ge s').
\end{align*}
For the initial value and the integrand we have
\begin{align*}
 \|[O_S,B']\|&\le 2\|O_S\|\,\mathbf1_{S\cap\supp B'\ne\varnothing},\\
 \|[\alpha(O_S),[\alpha(L_Z(s)),B']]\|&\le 2\|O_S\|\|L_Z(s)\| C(Z,s).
\end{align*}
Dividing by $\|O_S\|$ and taking the supremum gives
\begin{equation}
 C(S,s)\le 2\,\mathbf 1_{S\cap\supp B'\ne\varnothing}
 +2\int_{s'}^s \sum_{Z:Z\cap S\ne\varnothing}\norm{L_Z(v)} C(Z,v)\,dv .\label{dy:pathrec}
\end{equation}
For $S=Y$ the first term vanishes. The first two contributions from the initial values in successive iterations are
\begin{align*}
 &2^2\!\int_{s'}^s dv_1
 \sum_{Z_1\cap Y\ne\varnothing}\|L_{Z_1}(v_1)\|\,
       \mathbf1_{Z_1\cap\supp B'\ne\varnothing},\\
 &2^3\!\int_{s'}^s dv_1\int_{s'}^{v_1}dv_2
 \sum_{Z_1\cap Y\ne\varnothing}
 \sum_{Z_2\cap Z_1\ne\varnothing}
 \|L_{Z_1}(v_1)\|\,\|L_{Z_2}(v_2)\|\,
       \mathbf1_{Z_2\cap\supp B'\ne\varnothing}.
\end{align*}
At order $k$ the consecutive supports have to intersect. Take $x_0\in Y\cap Z_1$, $x_j\in Z_j\cap Z_{j+1}$ for $1\le j<k$, and $x_k\in Z_k\cap\supp B'$. Then
\[
 m<d(x_0,x_k)\le\sum_{j=1}^k d(x_{j-1},x_j)
 \le\sum_{j=1}^k\diam Z_j .
\]
Summing over all choices of sites counts each chain at least once. There are $|Y|$ possible initial sites. At each subsequent step, with $x_{j-1}$ fixed,
\[
 \sum_{Z_j\ni x_{j-1}}\sum_{x_j\in Z_j}
 e^{b\diam Z_j}\|L_{Z_j}(v_j)\|\le L_b .
\]
Multiplying the weight of each chain by $e^{-bm}\prod_j e^{b\diam Z_j}\ge1$ and summing gives a bound of $|Y|e^{-bm}L_b^k$ at fixed times. The ordered time domain occupies $1/k!$ of the cube $[s',s]^k$. In the remainder after $k$ iterations, we use $C(Z_k,v_k)\le2$ and drop the constraint on the last support. Hence for each $k\ge1$,
\[
 C(Y,s)\le 2|Y|e^{-bm}\sum_{j=1}^{k-1}\frac{(2L_b|s-s'|)^j}{j!}
 +2|Y|\frac{(2L_b|s-s'|)^k}{k!}.
\]
The last term vanishes as $k\to\infty$. Summing the series and averaging over $B'$ gives Eq.~\eqref{dy:lr}. For $s<s'$ set $W(v)=U(s'-v,s')$ for $0\le v\le s'-s$.
\begin{align*}
 W'(v)&=-i[-L(s'-v)]W(v),\quad W(0)=\id,\\
 \alpha_{s,s'}(O)&=W(s'-s)^\dagger O W(s'-s).
\end{align*}
The reversed interaction has the same bound $L_b$, so the argument above applies with duration $s'-s$.
\end{proof}

For $G=H_0$ or $h_{0,r}$, Eq.~\eqref{eq:local-data} gives $L_b\le v_0(1+R_0)^2Je^{bR_0}$ at any fixed $b>0$. Write $O=\tau_y^G(h_X)$ and $O_0=\mathbb E_X O$. By the nesting of the projections we have, for $m\ge1$,
\begin{align}
 O_m&=(\mathbb E_{X[m]}-\mathbb E_{X[m-1]})O
      =\mathbb E_{X[m]}(1-\mathbb E_{X[m-1]})O,\nonumber\\
 \|O_m\|&\le 2|X|\|h_X\|e^{2L_b|y|-b(m-1)}
 \le C_b\|h_X\|e^{\kappa_b|y|-bm}.
\label{dy:timeshell}
\end{align}
In Eq.~\eqref{dy:timeshell} we may take the following constants uniformly in $G$, $r$, and the volume.
\begin{align*}
 C_b&=2v_0(1+R_0)^2 e^b,\qquad
 \kappa_b=2v_0(1+R_0)^2J e^{bR_0}.
\end{align*}
Here $\kappa_b$ multiplies physical time. We take a positive upper bound $J$ in Eq.~\eqref{eq:local-data}, including when all interactions vanish. Since $C_b\ge1$ and the projections are contractive, the bound also holds for $m=0$. All sufficiently large $m$ satisfy $\mathbb E_{X[m]}O=O$, so the sum of the shells equals $O$.

\subsection{Interactions omitted by the restriction to the collar}

Put $H_{\rm out}=H_0-h_{0,r}$. Since every $v_e$ lies in $N_r$, we also have $H_{\rm out}=H-h_r=\sum_{X\not\subseteq N_r}h_X$. We first sum these terms with a weight determined by their distance from a fixed $X_e$.

\begin{lemma}[Propagation of the cut interaction]\label{dy:cutlemma}
Let $D(t)=e^{-iuH_0}e^{iuH}$ and $D_r(t)=e^{-iu h_{0,r}}e^{iu h_r}$, where $u=\beta t$. For each $\lambda>0$,
\begin{equation}
 \sum_{X\not\subseteq N_r}\|h_X\|e^{-\lambda d(X_e,X)}
 \le C_\lambda e^{-\lambda r/2}.\label{dy:outside}
\end{equation}
Consequently, for each $\mu>0$ and $y,t\in\R$,
\begin{align}
 \|\tau_y^{H_0}(v_e)-\tau_y^{h_{0,r}}(v_e)\|
 &\le C_\mu\|v_e\| e^{-\mu r+v_\mu|y|},\nonumber\\
 \|D(t)-D_r(t)\|&\le C_\mu g|t|e^{-\mu r+v|t|}.\label{dy:D}
\end{align}
Here any $v_\mu\ge\kappa_{2\mu}$ and $v\ge\beta v_\mu$ suffice.
\end{lemma}
\begin{proof}
For $X\not\subseteq N_r$, take $y'\in X\setminus N_r$ and a closest pair $x\in X_e$, $y\in X$. Writing $d=d(X_e,X)$ gives
\[
 r<d(X_e,y')\le d(x,y)+d(y,y')\le d+R_0.
\]
We split the exponent in two and use the fact that the double sum below includes the closest pair. This gives
\[
 e^{-\lambda d}
 \le e^{-\lambda(r-R_0)/2} e^{-\lambda d/2}
 \le e^{-\lambda(r-R_0)/2}\sum_{x\in X_e}\sum_{y\in X}
                                      e^{-\lambda d(x,y)/2}.
\]
Summing over $X$, dropping the restriction $X\not\subseteq N_r$ on the right, and grouping the sites $y$ according to $k=\lceil d(x,y)\rceil$, we obtain
\begin{align*}
 \sum_{X\not\subseteq N_r}\|h_X\|e^{-\lambda d(X_e,X)}
 &\le e^{-\lambda(r-R_0)/2}
 \sum_{x\in X_e}\sum_y e^{-\lambda d(x,y)/2}\sum_{X\ni y}\|h_X\|\\
 &\le e^{-\lambda(r-R_0)/2}|X_e|Jv_0
 \sum_{k\ge0}(1+k)^2 e^{-\lambda(k-1)/2}.
\end{align*}
For $z=e^{-\lambda/2}<1$, differentiating the geometric series twice gives
\begin{align*}
 \sum_{k\ge0}(1+k)^2e^{-\lambda(k-1)/2}
 &=z^{-1}(1+z\partial_z)^2\frac1{1-z}
 =\frac{1+z}{z(1-z)^3}.
\end{align*}
Since $|X_e|\le v_0(1+R_0)^2$, this proves Eq.~\eqref{dy:outside} with a constant independent of the location of $X_e$ and the size of the omitted region.

To compare the evolutions at physical time $y$, we interpolate between them by varying $s$ from $0$ to $y$. Differentiation gives
\begin{align*}
 \partial_s\big(\tau_{y-s}^{H_0}(\tau_s^{h_{0,r}}(v_e))\big)
 &=-i\tau_{y-s}^{H_0}\big([H_0,\tau_s^{h_{0,r}}(v_e)]\big)\\
 &\quad+i\tau_{y-s}^{H_0}\big([h_{0,r},\tau_s^{h_{0,r}}(v_e)]\big)\\
 &=-i\tau_{y-s}^{H_0}\big([H_{\rm out},\tau_s^{h_{0,r}}(v_e)]\big).
\end{align*}
Upon integration, unitarity removes the outer evolution from the norm. Conjugating the commutator by $e^{-is h_{0,r}}$ gives
\[
 \|[H_{\rm out},\tau_s^{h_{0,r}}(v_e)]\|
   =\|[\tau_{-s}^{h_{0,r}}(H_{\rm out}),v_e]\|.
\]
We therefore have, for either sign of $y$,
\begin{equation}
 \norm{\tau_y^{H_0}(v_e)-\tau_y^{h_{0,r}}(v_e)}
 \le\int_0^{|y|}\norm{[v_e,\tau_{-\operatorname{sgn}(y)s}^{h_{0,r}}(H_{\rm out})]}\,ds .
 \label{dy:duhamel}
\end{equation}
Of the shells in Eq.~\eqref{dy:timeshell}, only those with $m\ge d(X_e,X)$ can meet $X_e$. For $s\ge0$, we apply Eq.~\eqref{dy:outside} with $b=2\mu$ to find
\begin{align*}
 &\|[v_e,\tau_{-\sgn(y)s}^{h_{0,r}}(H_{\rm out})]\|\\
 &\quad\le 2 C_b\|v_e\| e^{\kappa_b s}
 \sum_{X\not\subseteq N_r}\|h_X\|
      \sum_{m\ge d(X_e,X)}e^{-bm}\\
 &\quad\le \frac{2 C_b\|v_e\| e^{\kappa_b s}}{1-e^{-b}}
       \sum_{X\not\subseteq N_r}\|h_X\|e^{-bd(X_e,X)}
 \le C_\mu\|v_e\|e^{\kappa_b s-\mu r}.
\end{align*}
Taking $\kappa_b>0$ and integrating $e^{\kappa_b s}$ over $[0,|y|]$ gives $(e^{\kappa_b|y|}-1)/\kappa_b$, which proves the first inequality in Eq.~\eqref{dy:D}. For the second, differentiating the two products and using $H-H_0=h_r-h_{0,r}=V$ gives
\begin{align*}
 D'&=-i\beta H_0D+i\beta e^{-iuH_0}He^{iuH}=i\beta\tau_{-u}^{H_0}(V)D,\\
 D_r'&=i\beta\tau_{-u}^{h_{0,r}}(V)D_r,\\
 (D^\dagger D_r)'&=i\beta D^\dagger
 \big(\tau_{-u}^{h_{0,r}}(V)-\tau_{-u}^{H_0}(V)\big)D_r.
\end{align*}
As $D(0)=D_r(0)=\id$, we integrate over the interval between $0$ and $t$. The first estimate in Eq.~\eqref{dy:D} depends only on $|y|$, so unitarity gives
\begin{align*}
 \|D-D_r\|&=\|\id-D^\dagger D_r\|\\
 &\le \beta\int_0^{|t|}\sum_e C_\mu\|v_e\|e^{-\mu r+v_\mu\beta s}\,ds
 \le C_\mu\beta g|t|e^{-\mu r+v_\mu\beta|t|}.
\end{align*}
This proves Eq.~\eqref{dy:D} at fixed $\beta$.
\end{proof}

\subsection{Conjugation by a QBP factor}

At $w=t+i/2$, the product of imaginary-time factors gives $\Phi_r=e^{\beta h_{0,r}/2}Q_r e^{-\beta h_r/2}$. Bounding $\|\Phi_r^{-1}\|$ and $\|\Phi_r\|$ separately discards the distance between an observable and the cut. We retain this distance by commuting the observable with the generator first.

\begin{lemma}[Conjugation of an observable away from the cut]\label{dy:farlemma}
There is a constant $b_*>0$ such that for every $\lambda>0$, every nonempty $Y$ and every $O_Y$ supported on $Y$,
\begin{equation}
 \norm{\Phi_r^{-1}O_Y\Phi_r-O_Y}
 \le C_\lambda e^{b_*\diam Y}\norm{O_Y}\sum_e\norm{v_e}e^{-\lambda d(X_e,Y)} .\label{dy:far}
\end{equation}

\end{lemma}

\begin{proof}
Fix the final point of the QBP evolution and put $T(1,s)=\bar\Phi_{r,1}\bar\Phi_{r,s}^{-1}$. Since $\partial_s\bar\Phi_{r,s}=\eta_{r,s}\bar\Phi_{r,s}$,
\begin{align*}
 \partial_s\bar\Phi_{r,s}^{-1}&=-\bar\Phi_{r,s}^{-1}\eta_{r,s},\\
 \partial_sT(1,s)&=-T(1,s)\eta_{r,s},\qquad
 \partial_s T(1,s)^{-1}=\eta_{r,s}T(1,s)^{-1},\\
 \partial_s(T(1,s)O_Y^\dagger T(1,s)^{-1})
 &=-T(1,s)[\eta_{r,s},O_Y^\dagger]T(1,s)^{-1}.
\end{align*}
Using $T(1,1)=\id$ and $T(1,0)^\dagger=\Phi_r$, we obtain
\begin{align}
 (\Phi_r^{-1}O_Y\Phi_r-O_Y)^\dagger
 &=T(1,0)O_Y^\dagger T(1,0)^{-1}-O_Y^\dagger\nonumber\\
 &=\int_0^1 T(1,s)[\eta_{r,s},O_Y^\dagger]T(1,s)^{-1}\,ds .\label{dy:far-flow}
\end{align}
Write $\eta_{r,s}=\sum_{e,n}\eta_{r,s;e,n}$ as in Eq.~\eqref{st:shells}. Each term is supported on $X_e[n]$, with norm at most $C_\nu\|v_e\|e^{-\nu n}$ for each fixed $\nu>0$. A nonzero commutator requires a point $z\in X_e[n]\cap Y$. For every $y\in Y$,
\[
 d(y,X_e)\le d(y,z)+d(z,X_e)\le\diam Y+n.
\]
Hence $X_e[n]\cup Y\subseteq X_e[n+\lceil\diam Y\rceil]$. The labels of this union lie in an interval of length at most $c_0+c_1(n+\lceil\diam Y\rceil)$. This remains true if the interval covers the cycle. This use of the ordering requires no bound on the dimensions of the fibers of $\pi$. For a time interval of length $1-s\le1$, Eq.~\eqref{st:interval} thus bounds the amplification under conjugation by
\[
 \exp\!\big[2M_0\{c_0+c_1(n+\lceil\diam Y\rceil)\}+4M_{2M_0}\big]
 \le C e^{b_*(n+\diam Y)}.
\]
Here $M_0$ can be taken to be a common upper bound by Eq.~\eqref{st:strength}. As in Eq.~\eqref{st:amplification}, fix $b_*=1+2m_0 c_1$ before choosing $\lambda$. For $d=d(X_e,Y)$ take $\nu=b_*+\lambda+1$ in Eq.~\eqref{st:shells}. The contribution of a given $e$ is then bounded by
\begin{align*}
 &\int_0^1\!\sum_{n\ge d}
 \|T(1,s)[\eta_{r,s;e,n},O_Y^\dagger]T(1,s)^{-1}\|\,ds\\
 &\quad\le 2CC_\nu\|v_e\|\|O_Y\|e^{b_*\diam Y}
       \sum_{n\ge d}e^{-(\nu-b_*)n}\\
 &\quad\le \frac{2CC_\nu}{1-e^{-(\nu-b_*)}}
   \|v_e\|\|O_Y\|e^{b_*\diam Y}e^{-\lambda d}
       \qquad (\nu>b_*+\lambda).
\end{align*}
Summing over $e$ and using $\|O^\dagger\|=\|O\|$ proves Eq.~\eqref{dy:far}.
\end{proof}

\begin{lemma}[Relative error after real-time evolution]\label{dy:ratiolemma}
For $P(t)=\tau_{-u}^{H_0}(\Phi)$ and $P_r(t)=\tau_{-u}^{h_{0,r}}(\Phi_r)$, $u=\beta t$, we have
\begin{equation}
 \|P(t)^{-1}P_r(t)-\id\|\le
 \exp\!\left[C_\mu g e^{-\mu r}+C_\mu g|t|e^{-\mu r+v|t|}\right]-1.
 \label{dy:ratio}
\end{equation}
Here $\mu>0$ is fixed and $v$ may depend on $\mu$ and $\beta$.
\end{lemma}
\begin{proof}
We compare the two real-time conjugations by introducing the unitary $J(t)=e^{iuH_0}e^{-iu h_{0,r}}$. Inserting the definitions of $P$ and $P_r$, we obtain
\begin{align*}
 e^{iuH_0}P^{-1}P_r e^{-iuH_0}
 &=\Phi^{-1}(e^{iuH_0}e^{-iu h_{0,r}})\Phi_r
 (e^{iu h_{0,r}}e^{-iuH_0})\\
 &=\Phi^{-1}J\Phi_r J^\dagger\\
 &=(\Phi^{-1}\Phi_r)(\Phi_r^{-1}J\Phi_r J^\dagger).
\end{align*}
The alternative order $(\Phi^{-1}J\Phi) (\Phi^{-1}\Phi_r)J^\dagger$ gives the same product. We use the last line of the display to apply Lemma~\ref{dy:farlemma} directly to $\Phi_r$. The first factor is the static ratio of Eq.~\eqref{st:ratio}. For the second, put
\[
 K(t)=J(t)^\dagger\Phi_r^{-1}J(t)\Phi_r,\qquad
 A_t=\tau_u^{H_0}(H_{\rm out}).
\]
Then $JK=\Phi_r^{-1}J\Phi_r$ and $\Phi_r^{-1}J\Phi_rJ^\dagger=JKJ^\dagger$. The matrix $K(t)$ here depends on real time and is distinct from the generator $K_s$ of the gauge rotation. Differentiation gives
\begin{align*}
 J'J^\dagger
 &=i\beta H_0-i\beta e^{iuH_0}h_{0,r}e^{-iuH_0}
  =i\beta\tau_u^{H_0}(H_0-h_{0,r})=i\beta A_t,\\
 (J^\dagger)'&=-i\beta J^\dagger A_t.
\end{align*}
Since $\Phi_r$ is independent of $t$, differentiating $J^\dagger$ and $J$ gives
\begin{align}
 K'&=-i\beta J^\dagger A_t\Phi_r^{-1}J\Phi_r
       +i\beta J^\dagger\Phi_r^{-1}A_tJ\Phi_r\nonumber\\
   &=-i\beta J^\dagger A_t JK
       +i\beta J^\dagger(\Phi_r^{-1}A_t\Phi_r) JK\nonumber\\
   &=i\beta J^\dagger(\Phi_r^{-1}A_t\Phi_r-A_t)J K,\qquad K(0)=\id.\label{dy:kevol}
\end{align}
Only the difference under conjugation enters this generator. To estimate it, we write $A_t=\sum_{X\not\subseteq N_r}\tau_u^{H_0}(h_X)$ and decompose each term into shells $O_m$ as in Eq.~\eqref{dy:timeshell}. By the triangle inequality, for $d=d(X_e,X)$,
\[
 \diam X[m]\le R_0+2m,\qquad
 d(X_e,X[m])\ge(d-m)_+=\max\{0,d-m\}.
\]
Thus the term indexed by $e$ in Eq.~\eqref{dy:far} for $O_m$ is bounded by
\[
 C_{b,\lambda}\|v_e\|\|h_X\|e^{\kappa_b|u|}
 e^{-bm+b_*(R_0+2m)-\lambda(d-m)_+}.
\]
Fix $b=2b_*+\lambda+1$ so that the geometric ratio below is $e^{-1}$, independently of the system size. Since $(d-m)_+\ge d-m$ for all $m$,
\begin{equation}
 \sum_{m\ge0}e^{-bm+b_*(R_0+2m)-\lambda(d-m)_+}
 \le e^{b_*R_0-\lambda d}\sum_{m\ge0}e^{-(b-2b_*-\lambda)m}
 \le C_\lambda e^{-\lambda d}.\label{dy:m}
\end{equation}
Set $\lambda=2\mu$ and choose $v\ge\beta\kappa_b$. For each $e$ we first use Eq.~\eqref{dy:outside} to sum over $X$. Only then do we sum over $e$, obtaining
\begin{align}
 \|\Phi_r^{-1}A_t\Phi_r-A_t\|
 &\le C_\lambda e^{\kappa_b\beta|t|}\sum_e\|v_e\|
       \sum_{X\not\subseteq N_r}\|h_X\|e^{-\lambda d(X_e,X)}\nonumber\\
 &\le C_\mu e^{v|t|}\sum_e\|v_e\|e^{-\mu r}
 =C_\mu g e^{-\mu r+v|t|}.\label{dy:At}
\end{align}
Denote the coefficient of $K$ in Eq.~\eqref{dy:kevol} by $G(t)$. By unitarity of $J$, $\|G(t)\|=\beta\|\Phi_r^{-1}A_t\Phi_r-A_t\|$. For $t\ge0$, iteration gives
\[
 K(t)-\id=\int_0^t G(s_1)ds_1+
 \int_0^t ds_1\int_0^{s_1}ds_2\,G(s_1)G(s_2)+\cdots .
\]
After taking norms, the integrand $\prod_{j=1}^k\|G(s_j)\|$ is symmetric in the times. The ordered integral is therefore $1/k!$ times the integral over the cube. For $t<0$ the evolution of $K(-s)$ on $0\le s\le|t|$ has generator $-G(-s)$ with the same norm bound. In either direction, replacing the last factor in the $k$th iterated integral by $\sup_{|s|\le |t|}\|K(s)\|$ bounds the remainder by
\begin{align*}
 \sup_{|s|\le |t|}\|K(s)\|\,
 \frac{(\beta C_\mu g|t|e^{-\mu r+v|t|})^k}{k!}
 \xrightarrow[k\to\infty]{}0 .
\end{align*}
The supremum is finite for each fixed system and time. It disappears when we take the limit at fixed volume. Thus
\begin{equation}
 \|K(t)-\id\|
 \le \sum_{j\ge1}\frac{1}{j!}
 \left(\beta\int_0^{|t|}C_\mu g e^{-\mu r+v s}ds\right)^j
 \le \exp(C_\mu g|t|e^{-\mu r+v|t|})-1.\label{dy:ktime}
\end{equation}
Finally, $AB-\id=(A-\id)(B-\id)+(A-\id)+(B-\id)$ implies
\begin{align*}
 1+\|P^{-1}P_r-\id\|
 &=1+\|(\Phi^{-1}\Phi_r)JKJ^\dagger-\id\|\\
 &\le (1+\|\Phi^{-1}\Phi_r-\id\|)(1+\|K-\id\|)\\
 &\le \exp(C_\mu ge^{-\mu r})\exp(C_\mu g|t|e^{-\mu r+v|t|}).
\end{align*}
The last inequality follows from Eqs.~\eqref{st:ratio} and \eqref{dy:ktime}.
\end{proof}

\subsection{The Gibbs-weighted error on the upper boundary}

\begin{lemma}[Short-time and uniform estimates]\label{dy:upperlemma}
For fixed $\beta$ there exist $C,\mu,v,C_M>0$, independent of $r,g$ and the volume, such that for $t\in\mathbb R$,
\begin{align}
 \varepsilon(t)&:=\norm{\sqrt\sigma[U(t+i/2)-u_r(t+i/2)]}_2
 \le \exp\!\left[C(1+\beta g)^2(1+|t|)e^{-\mu r+v|t|}\right]-1,\label{dy:upper}\\
 \sup_t\norm{\sqrt\sigma\,u_r(t+i/2)}_2&\le e^{C_M(1+\beta g)} .\label{dy:rough}
\end{align}

\end{lemma}

\begin{proof}
At $w=t+i/2$ we have $iw=it-1/2$. Multiplying powers of the same state, we obtain
\begin{align*}
 \sqrt\sigma U(w)
 &=\sigma^{1/2}\sigma^{it-1/2}\omega^{-it+1/2}
   =\sigma^{it}\omega^{-it}\sqrt\omega=U(t)\sqrt\omega,\\
 \|\sqrt\sigma U(w)\|_2^2
 &=\tr(\sqrt\omega U(t)^\dagger U(t)\sqrt\omega)=\tr\omega=1.
\end{align*}
For arbitrary matrices, $BB^\dagger\le\|B\|^2\id$ implies $\|AB\|_2^2=\tr(ABB^\dagger A^\dagger)\le\|B\|^2\tr(AA^\dagger)$. Setting $A=\sqrt\sigma U(w)$ retains the normalization just proved, so that
\begin{equation}
 \varepsilon(t)=\norm{\sqrt\sigma\,U(w)(\id-U(w)^{-1}u_r(w))}_2
 \le\norm{\id-U(w)^{-1}u_r(w)} .\label{dy:relative}
\end{equation}
To identify the nonunitary factors in this order, we use Eq.~\eqref{st:right} and $u=\beta t$. We obtain
\begin{align*}
 e^{-i\beta w H_0}&=e^{-iuH_0}e^{\beta H_0/2},\\
 e^{i\beta w\bar H}
 &=Qe^{-\beta H/2}e^{iuH}Q^\dagger,\\
 e^{-i\beta w H_0}e^{i\beta w\bar H}
 &=e^{-iuH_0}\bigl(e^{\beta H_0/2}Qe^{-\beta H/2}\bigr)e^{iuH}Q^\dagger\\
 &=\bigl(e^{-iuH_0}\Phi e^{iuH_0}\bigr)
   \bigl(e^{-iuH_0}e^{iuH}\bigr)Q^\dagger.
\end{align*}
We apply the same calculation to the restricted Hamiltonians with $\Phi_r=e^{\beta h_{0,r}/2}Q_r e^{-\beta h_r/2}$. In terms of the preceding two comparisons,
\begin{align}
 U(w)&=e^{ic_Zt-c_Z/2}P(t)D(t)Q^\dagger,\qquad
 u_r(w)=e^{ic_Zt-c_Z/2}P_r(t)D_r(t)Q_r^\dagger.\label{dy:factor}
\end{align}
The scalar cancels in the ratio. Adding and subtracting $QD^\dagger D_r Q_r^\dagger$ and $QQ_r^\dagger$ yields
\begin{align*}
 U(w)^{-1}u_r(w)-\id
 &=QD^\dagger(P^{-1}P_r)D_rQ_r^\dagger-\id\\
 &=QD^\dagger(P^{-1}P_r-\id)D_r Q_r^\dagger
 +Q(D^\dagger D_r-\id)Q_r^\dagger+(Q-Q_r)Q_r^\dagger .
\end{align*}
Since $D,D_r,Q,Q_r$ are unitary, Eq.~\eqref{dy:relative} gives
\begin{equation}
 \varepsilon(t)\le\|P^{-1}P_r-\id\|+\|D-D_r\|+\|Q-Q_r\|.\label{dy:three}
\end{equation}
Choose $x=C_\mu g(1+|t|)e^{-\mu r+v|t|}$ with $C_\mu$ large enough to bound both the exponent in Eq.~\eqref{dy:ratio} and the sum of Eqs.~\eqref{dy:D} and \eqref{st:unitary} for $D$ and $Q$. Then
\[
 \varepsilon(t)\le e^x-1+x\le e^{2x}-1,\qquad
 e^{2x}-e^x=e^x(e^x-1)\ge x .
\]
This gives an exponent linear in $g$. To use the same prefactor on both boundaries, apply $g\le(1+\beta g)^2/\beta$ at fixed $\beta>0$ to obtain Eq.~\eqref{dy:upper}.

To obtain a bound uniform in $t$, use $P_rD_r=e^{-iu h_{0,r}}\Phi_r e^{iu h_r}$ in Eq.~\eqref{dy:factor}. The rightmost factor $e^{iu h_r}Q_r^\dagger$ is unitary and
\[
 \|\sqrt\sigma e^{-iu h_{0,r}}\|_2^2
 =\tr(e^{iu h_{0,r}}\sigma e^{-iu h_{0,r}})=\tr\sigma=1 .
\]
Thus, with $\sigma_{N_r}=\tr_{N_r^c}\sigma$,
\begin{align}
 \|\sqrt\sigma u_r(t+i/2)\|_2^2
 &=e^{-c_Z}\|\sqrt\sigma e^{-iu h_{0,r}}\Phi_r\|_2^2\nonumber\\
 &=e^{-c_Z}\tr_{N_r}\big(\sigma_{N_r} e^{-iu h_{0,r}}\Phi_r\Phi_r^\dagger e^{iu h_{0,r}}\big)
 \le e^{-c_Z}\|\Phi_r\|^2.\label{dy:cap-proof}
\end{align}
Here the reduced state $\sigma_{N_r}$ need not be the Gibbs state of $h_{0,r}$. The inequality uses only $\Phi_r\Phi_r^\dagger\le\|\Phi_r\|^2\id$ and $\tr\sigma_{N_r}=1$. Differentiating $Z_s$ and using cyclicity of the trace gives
\begin{align*}
 Z_s'&=-\beta\int_0^1\tr(e^{-(1-a)\beta H_s}Ve^{-a\beta H_s})\,da
       =-\beta\tr(Ve^{-\beta H_s}),\\
 |\log Z-\log Z_0|&=\left|\int_0^1Z_s'/Z_s\,ds\right|
      \le\beta\int_0^1\|V\|\,ds\le\beta g .
\end{align*}
Since $\|\tau_v^{h_{s,r}}(V)\|=\|V\|\le g$, the restricted version of Eq.~\eqref{st:kernel} gives
\begin{align*}
 \|\eta_{r,s}\|&\le g\int_{\mathbb R}|p(u-i\beta/2)|\,|u|\,du
 =\frac{2g e^{1/16}}{\sqrt{4\pi\beta^2}}\int_0^\infty u e^{-u^2/(4\beta^2)}du\\
 &=\frac{2e^{1/16}}{\sqrt{\pi}}\,\beta g .
\end{align*}
We used the Gaussian in Eq.~\eqref{st:filters} with $\gamma=\beta^2$. Iterating $\partial_s\bar\Phi_{r,s}=\eta_{r,s}\bar\Phi_{r,s}$ and using the volume of the ordered simplex, we obtain
\begin{align*}
 \|\Phi_r\|=\|\bar\Phi_{r,1}\|
 &\le\sum_{j\ge0}\frac{1}{j!}\left(\frac{2e^{1/16}}{\sqrt{\pi}}\,\beta g\right)^j
 =\exp\!\left(\frac{2e^{1/16}}{\sqrt{\pi}}\,\beta g\right),\\
 e^{-c_Z/2}\|\Phi_r\|&\le e^{C_M\beta g}\le e^{C_M(1+\beta g)},\qquad
 C_M=\frac12+\frac{2 e^{1/16}}{\sqrt{\pi}}>1 .
\end{align*}
Together with Eq.~\eqref{dy:cap-proof}, this proves Eq.~\eqref{dy:rough}.
\end{proof}

\subsection{Localization of the rotated perturbation}

We now turn to the real axis. The kernel $1/\sinh^2(\pi t)$ is singular at $t=0$. Estimating the difference of the generators and then integrating from the origin gives the factor $|t|$ needed to compensate for this singularity. We first locate the terms in the rotated perturbation.

\begin{lemma}[Shells of the rotated perturbation]\label{dy:driftlemma}
For each fixed $b_0>0$, the operator $\Delta=\bar H-H_0$ admits a decomposition satisfying
\begin{equation}
 \Delta=\sum_e\sum_{n\ge0}\Delta_{e,n},\qquad
 \supp\Delta_{e,n}\subseteq X_e[n],\qquad
 \|\Delta_{e,n}\|\le C_{b_0}\|v_e\|e^{-b_0n}.\label{dy:driftshell}
\end{equation}
\end{lemma}
\begin{proof}
Recall that $Q_0=\id$, $Q_1=Q$ and $H_s=H_0+sV$. Integrating Eq.~\eqref{st:rot} term by term gives
\begin{align}
 \Delta&=Q_1H_1Q_1^\dagger-Q_0H_0Q_0^\dagger
 =\int_0^1\partial_s(Q_sH_sQ_s^\dagger)\,ds\nonumber\\
 &=\int_0^1Q_s\!\left(\int_{\mathbb R}p(y)
              e^{iyH_s}\Big(\sum_e v_e\Big)e^{-iyH_s}\,dy\right)Q_s^\dagger\,ds\nonumber\\
 &=\sum_e\int_0^1 Q_s B_{s,e}Q_s^\dagger\,ds,\qquad
 B_{s,e}=\int_\R p(y)\tau_y^{H_s}(v_e)\,dy.\label{dy:seed}
\end{align}
For each $e$ we keep track of the initial support $X_e$. By Lemma~\ref{st:shell} and the projection estimate~\eqref{st:project},
\begin{align*}
 K_s&=\sum_e\sum_{n\ge0}K_{s;e,n},\qquad B_{s,e}=\sum_{n\ge0}B_{s,e,n},\\
 \supp K_{s;e,n}&\subseteq X_e[n],\qquad \supp B_{s,e,n}\subseteq X_e[n],\\
 \|K_{s;e,n}\|+\|B_{s,e,n}\|&\le C_a\|v_e\|e^{-an}\qquad(a>0).
\end{align*}
The projections preserve self-adjointness, so all the terms in the expansion of $K_s$ are self-adjoint. For each site $x$, count at least one $y\in X_e$ with $d(x,y)\le n$ whenever $x\in X_e[n]$. Cover $X_e[n]$ by a ball of radius $R_0+n$ about any point of $X_e$. These observations yield
\begin{align*}
 \sum_{e:\,x\in X_e[n]}\|v_e\|
 &\le\sum_{y\in\{x\}[n]}\sum_{e:\,y\in X_e}\|v_e\|
 \le Jv_0(1+n)^2,\\
 |X_e[n]|&\le v_0(1+R_0+n)^2\le C(1+n)^2,\qquad
 \diam X_e[n]\le R_0+2n.
\end{align*}
In the decomposition of $K_s$, the support of each term is contained in $X_e[n]$. If several terms have the same assigned set, we group them and use the triangle inequality. Thus the $L_b$ of Lemma~\ref{dy:lrlemma} for $K_s$ satisfies
\begin{align}
 L_b &\le \sup_{s,x}\sum_{e,n:\,x\in X_e[n]} |X_e[n]|\,e^{b\diam X_e[n]}\|K_{s;e,n}\|\nonumber\\
 &\le CC_a\sup_x\sum_{n\ge0}(1+n)^2e^{b(R_0+2n)-an}
              \sum_{e:\,x\in X_e[n]}\|v_e\|\nonumber\\
 &\le C'_aJe^{bR_0}\sum_{n\ge0}(1+n)^4e^{-(a-2b)n}<\infty
 \qquad (a>2b).\label{dy:gaugelr}
\end{align}
This bound is uniform in the length of the cut. The evolution in Lemma~\ref{dy:lrlemma} has precisely the required orientation, since $U_s'=-iK_sU_s$ and $U_s^\dagger O U_s=Q_sOQ_s^\dagger$.

For $k\le n/2$ we have $(X_e[k])[n-k]\subseteq X_e[n]$. Every unitary on $X_e[n]^c$ acts trivially on $(X_e[k])[n-k]$. Applying the commutator bound in Lemma~\ref{dy:lrlemma} and averaging over these unitaries gives
\[
 \|(1-\mathbb E_{X_e[n]})(Q_s B_{s,e,k} Q_s^\dagger)\|
 \le 2|X_e[k]|\|B_{s,e,k}\|e^{2L_b-b(n-k)}.
\]
For $k>n/2$ the left-hand side is at most $2\|B_{s,e,k}\|$ by contractivity. The two sums over $k$ obey
\begin{align*}
 \sum_{0\le k\le n/2}(1+k)^2e^{-ak-b(n-k)}
 &\le e^{-bn/2}\sum_{k\ge0}(1+k)^2e^{-ak},\\
 \sum_{k>n/2}e^{-ak}
 &=\frac{e^{-a(\lfloor n/2\rfloor+1)}}{1-e^{-a}}
 \le\frac{e^{-an/2}}{1-e^{-a}} .
\end{align*}
Fix $b>2b_0$ and $a>2b$. Writing $\Delta_e=\int_0^1Q_sB_{s,e}Q_s^\dagger\,ds$, we have
\[
 \|(1-\mathbb E_{X_e[n]})\Delta_e\|
 \le C_{a,b}\|v_e\|(e^{-bn/2}+e^{-an/2})
 \le C_{b_0}\|v_e\|e^{-b_0n}.
\]
Taking successive differences of the projections for $n\ge1$ and using $p\ge0$, $\int p=1$ for $n=0$, we obtain
\begin{align*}
 \Delta_{e,n}&=(\mathbb E_{X_e[n]}-\mathbb E_{X_e[n-1]})\Delta_e,
 &\|\Delta_{e,n}\|&\le C_{b_0}\|v_e\|e^{-b_0(n-1)},\\
 \Delta_{e,0}&=\mathbb E_{X_e}\Delta_e,
 &\|\Delta_{e,0}\|&\le\|v_e\|.
\end{align*}
Absorbing $e^{b_0}$ into the constant and summing over $n$ and $e$ proves Eq.~\eqref{dy:driftshell}.
\end{proof}

\subsection{The factor of time on the real axis}

\begin{lemma}[Real-axis comparison]\label{dy:real-lemma}
The two real-time families in Eq.~\eqref{dy:family} satisfy
\begin{equation}
 \norm{[U(t)-u_r(t)]\sqrt\omega}_2\le\norm{U(t)-u_r(t)}
 \le\min\{2,\ C(1+\beta g)^2 |t| e^{-\mu r+v|t|}\}.\label{dy:real}
\end{equation}
The constants in Eqs.~\eqref{dy:upper} and \eqref{dy:real} can be chosen the same.
\end{lemma}

\begin{proof}
We compare $\Delta$ with $\Delta_r=\bar h_r-h_{0,r}$. First, expand $\Delta$ using Eq.~\eqref{dy:driftshell} at rate $b$ and $\tau_{\pm s}^{h_{0,r}}(h_X)$ using Eq.~\eqref{dy:timeshell} at the same rate. If $y\in X_e[n]\cap X[m]$, then
\[
 d(X_e,X)\le d(X_e,y)+d(y,X)\le n+m.
\]
Fix $\lambda=2\mu$ and $b=\lambda+1$. We use Eq.~\eqref{dy:driftshell} with $b_0=b$, taking the auxiliary rates in its proof larger as required there. The weights of pairs contributing to the commutator satisfy
\begin{equation}
 \sum_{n+m\ge d(X_e,X)} e^{-b(n+m)}
 \le e^{-\lambda d(X_e,X)}\sum_{n,m\ge0}e^{-(b-\lambda)(n+m)}
 =\frac{e^{-\lambda d(X_e,X)}}{(1-e^{-(b-\lambda)})^2}.\label{dy:double}
\end{equation}
Using $\|[A,B]\|\le2\|A\|\|B\|$ and Eq.~\eqref{dy:outside} now gives
\begin{align*}
 &\|[\Delta,\tau_{\pm s}^{h_{0,r}}(H_{\rm out})]\|\\
 &\quad\le C_b e^{\kappa_b|s|}
 \sum_e\|v_e\|\sum_{X\not\subseteq N_r}\|h_X\|
                      \sum_{n+m\ge d(X_e,X)}e^{-b(n+m)}\\
 &\quad\le C_{b,\lambda} e^{\kappa_b|s|}\sum_e\|v_e\|
                         \sum_{X\not\subseteq N_r}\|h_X\|e^{-\lambda d(X_e,X)}
 \le C_\mu g e^{-\mu r+\kappa_b|s|}.
\end{align*}
We add and subtract $\tau_y^{h_{0,r}}(\Delta)$ to obtain
\[
 \tau_y^{H_0}(\Delta)-\tau_y^{h_{0,r}}(\Delta_r)
 =(\tau_y^{H_0}-\tau_y^{h_{0,r}})(\Delta)
 +\tau_y^{h_{0,r}}(\Delta-\Delta_r).
\]
For the first term, the differentiation leading to Eq.~\eqref{dy:duhamel} applies to any operator on the full lattice. In particular, the identity extension of $e^{ish_{0,r}}$ defines its action on $\Delta$ even when $\Delta$ has support outside $N_r$. For the second term, use unitarity and Eq.~\eqref{st:drift}. Choosing $v_\mu=\kappa_{2\mu+1}$, we obtain
\begin{align}
 \norm{\tau_y^{H_0}(\Delta)-\tau_y^{h_{0,r}}(\Delta_r)}
 &\le \norm{\Delta-\Delta_r}
 +\int_0^{|y|}\norm{[\Delta,\tau_{-\operatorname{sgn}(y)s}^{h_{0,r}}(H_{\rm out})]}ds\nonumber\\
 &\le C_\mu(g+g^2)e^{-\mu r}+C_\mu g |y|e^{-\mu r+v_\mu |y|}.\label{dy:real-gen}
\end{align}
Differentiating the products in Eq.~\eqref{dy:family} on the real axis gives
\begin{align*}
 U'&=\big(ic_Z\id+i\beta\tau_{-u}^{H_0}(\Delta)\big)U,\\
 u_r'&=\big(ic_Z\id+i\beta\tau_{-u}^{h_{0,r}}(\Delta_r)\big)u_r,\\
 (U^\dagger u_r)'&=i\beta U^\dagger
 \big(\tau_{-u}^{h_{0,r}}(\Delta_r)-\tau_{-u}^{H_0}(\Delta)\big)u_r.
\end{align*}
The scalar terms cancel and $U^\dagger(0)u_r(0)=\id$. Integrating over the interval between $0$ and $t$ and using Eq.~\eqref{dy:real-gen} at $y=-\beta s$ gives
\begin{align*}
 \|U(t)-u_r(t)\| &=\|U^\dagger(t)u_r(t)-\id\|\\
 &\le C_\mu\beta e^{-\mu r}
 \left((g+g^2)|t|+\beta g\int_0^{|t|} s e^{v_\mu\beta s}ds\right)\\
 &\le C_\beta(1+\beta g)^2|t|(1+|t|)e^{-\mu r+v_\mu\beta|t|}\\
 &\le C_\beta(1+\beta g)^2|t|e^{-\mu r+(v_\mu\beta+1)|t|}.
\end{align*}
We bounded the integral by $|t|^2 e^{v_\mu\beta |t|}/2$, absorbed the fixed factors of $\beta$ and $1/\beta$ in the constant, and used $1+|t|\le e^{|t|}$. Unitarity gives $\|U(t)-u_r(t)\|\le2$, and $\|\sqrt\omega\|_2=1$ gives the weighted inequality. Since $\kappa_b$ increases with $b$, a common choice of the time coefficient for Eqs.~\eqref{dy:D}, \eqref{dy:ratio}, \eqref{dy:upper}, and \eqref{dy:real} at the same $\mu$ is
\begin{equation*}
 v=1+\beta\,\kappa_{2b_*+2\mu+1}.\qedhere
\end{equation*}
\end{proof}

The apparent singularity at the origin is removable. Evaluating the two derivatives at $t=0$ gives
\begin{align*}
 \lim_{t\to0}\frac{[U(t)-u_r(t)]\sqrt\omega}{\sinh(\pi t)}
 &=\frac{[U'(0)-u_r'(0)]\sqrt\omega}{\pi}
 =\frac{i\beta}{\pi}(\Delta-\Delta_r)\sqrt\omega .
\end{align*}
For $t\ne0$ the inequality $|\sinh(\pi t)|\ge\pi|t|$ gives
\[
 \frac{\|[U(t)-u_r(t)]\sqrt\omega\|_2^2}{\sinh^2(\pi t)}
 \le\frac{C^2}{\pi^2}(1+\beta g)^4e^{-2\mu r+2v|t|}
 \qquad(t\ne0).
\]
\section{Holomorphic cutoff and integration in modular time}\label{sec:window}
\subsection{The time interval on which the local approximation is accurate}
Fix the constants \(C,\mu,v>0\) in the dynamical bounds of Eqs.~\eqref{dy:upper} and \eqref{dy:real}, choosing the larger \(C,v\) and the smaller \(\mu\) so both bounds hold. We take \(C\ge1\) and keep this choice fixed through Eq.~\eqref{win:short} and whenever we test Eq.~\eqref{win:regime}. In this section \(M=C_M(1+\beta g)\ge1\) denotes the logarithm of the bound in Eq.~\eqref{dy:rough} on \(\|\sqrt\sigma\,u_r(t+i/2)\|_2\). Define the time scale \(T\) and first impose the two restrictions below.
\begin{equation}
 T=\frac{\mu r}{2(v+1)},\qquad T\ge2,\qquad
 C(1+\beta g)^2e^{-\mu r/2}\le1 .\label{win:regime}
\end{equation}
We remove the two restrictions in Eq.~\eqref{win:regime} at the end of the proof. For \(|t|\le T\), the exponent in the upper-edge estimate is bounded by
\begin{equation}
 C(1+\beta g)^2(1+|t|)e^{-\mu r+v|t|}
 \le C(1+\beta g)^2 e^{-\mu r+(v+1)T}
 =C(1+\beta g)^2 e^{-\mu r/2}\le1 .
\end{equation}
The factor \(1+|t|\) was bounded by \(e^{|t|}\). Solving \( -\mu r+(v+1)T=-\mu r/2\) gives the choice of \(T\). Equivalently, both restrictions on the width hold when
\begin{equation}
 r\ge\max\left\{\frac{4(v+1)}{\mu},\ \frac{2}{\mu}\log C+\frac4\mu\log(1+\beta g)\right\}.
 \label{win:width}
\end{equation}
Since \(e^x-1\le(e-1)x\) for \(0\le x\le1\), the unmodified upper-edge error \(\varepsilon(t)=\|\sqrt\sigma[U(t+i/2)-u_r(t+i/2)]\|_2\) satisfies
\begin{align}
 \varepsilon(t)&\le (e-1)C(1+\beta g)^2(1+|t|)e^{-\mu r+v|t|},\nonumber\\
 \left|\|\sqrt\sigma\,u_r(t+i/2)\|_2-1\right|&\le\varepsilon(t)\le e-1
 \qquad (|t|\le T).\label{win:short}
\end{align}
The second line uses \(\|\sqrt\sigma\,U(t+i/2)\|_2=1\). For \(|t|>T\), the bound \(1+e^M\) on \(\varepsilon(t)\) would instead give
\begin{equation}
 \frac{\pi}{2}\int_{|t|>T}\frac{\varepsilon(t)^2}{\cosh^2(\pi t)}\,dt
 \le (1+e^M)^2[1-\tanh(\pi T)]
 \le 2(1+e^M)^2e^{-2\pi T}. \label{win:bare}
\end{equation}
Indeed, the integral of the upper weight over the two tails is
\begin{align*}
 \frac\pi2\int_{|t|>T}\frac{dt}{\cosh^2(\pi t)}
 &=\pi\int_T^\infty\frac{dt}{\cosh^2(\pi t)}
 =\left[\tanh(\pi t)\right]_T^\infty
 =1-\frac{e^{2\pi T}-1}{e^{2\pi T}+1}
 =\frac{2}{e^{2\pi T}+1}.
\end{align*}
The temporal decay in Eq.~\eqref{win:bare} suffices at fixed \(g\). Its coefficient is exponential in \(g\), which may grow with the length of the cut. We can change the trial operator in the variational bound, using the same holomorphic function on both edges of the strip.

\subsection{A single trial family on both edges}
\begin{lemma}[Holomorphic cutoff]\label{lem:cutoff}
For \(M\ge1\) and \(T\ge2\) define
\begin{equation}
 a(w)=\exp\!\left[-\frac{M}{\cosh T-1}
   \left(\frac{\cosh(w-i/4)}{\cos(1/4)}-1\right)\right],
 \qquad W_{AB}(w)=a(w)u_r(w). \label{win:function}
\end{equation}
This local family is holomorphic and bounded on the closed strip, with \(W_{AB}(0)=\id\). The multiplier has \(a(0)=a(i/2)=1\) and \(|a(w)|\le1\) throughout the strip. For \(y=0,1/2\),
\begin{align}
 |1-a(t+iy)|&\le C M |t| e^{-T/2} && (|t|\le T/2),\nonumber\\
 |a(t+iy)|&\le e^{-M} && (|t|\ge T). \label{win:center-tail}
\end{align}
\end{lemma}
\begin{proof}
Centering the argument at \(i/4\) makes the values of \(\cosh(w-i/4)\) on the two lines complex conjugates. Explicitly,
\begin{align*}
 \cosh(t+iy-i/4)&=\cosh t\cos(y-1/4)+i\sinh t\sin(y-1/4),\\
 \frac{\cosh(t-i/4)}{\cos(1/4)}-1&=\cosh t-1-i\tan(1/4)\sinh t,\\
 \frac{\cosh(t+i/4)}{\cos(1/4)}-1&=\cosh t-1+i\tan(1/4)\sinh t,\\
 |a(t)|=|a(t+i/2)|&=\exp\left[-M\frac{\cosh t-1}{\cosh T-1}\right].
\end{align*}
The real part of the parenthesis in Eq.~\eqref{win:function} is \(\cosh t\,\cos(y-1/4)/\cos(1/4)-1\). For \(0\le y\le1/2\) this is at least \(\cosh t-1\), with equality on the two edges. The imaginary part there is \(\sinh t\,\sin(y-1/4)/\cos(1/4)\). In particular, both parts vanish at \(t=0\) on each edge. For \(|t|\ge T\), monotonicity of \(\cosh |t|\) proves the tail estimate.

To control the phase near the origin, integrate the derivative of the parenthesis along either edge. Its absolute value at \(s+iy\) is bounded by \(e^{|s|}/\cos(1/4)\), since \(|\sinh(s+i(y-1/4))|^2=\sinh^2s+\sin^2(y-1/4)\le\cosh^2 s\). For \(\operatorname{Re} z\ge0\), \(1-e^{-z}=z\int_0^1 e^{-s z}\,ds\) gives \(|1-e^{-z}|\le|z|\). Since \(\cosh T-1=e^T(1-e^{-T})^2/2\), these facts imply
\begin{equation}
 |1-a(t+iy)|
 \le\frac{CM}{\cosh T-1}\int_0^{|t|}e^s\,ds
 \le CM |t| e^{-T+|t|}\le CM|t|e^{-T/2}\qquad(|t|\le T/2).
\end{equation}
The finite-volume matrix exponentials in \(u_r\) are entire and their real-time factors are unitary, so \(u_r\) is bounded on each strip of finite height. Its support lies in \(N_r\subset B\), and multiplication by \(a\) preserves that support.
\end{proof}

The time variable in Eq.~\eqref{win:function} is the dimensionless modular time \(w\). The density \(p(u)\) in Eq.~\eqref{st:filters} averages the physical perturbation and determines the QBP gauge. The multiplier \(a(w)\) changes only the trial family in Lemma~\ref{lem:two-lines}. That lemma permits \(|a(t)|<1\) at real \(t\), provided the family is normalized at zero and is bounded and holomorphic on the strip as specified there. This freedom allows the same cutoff to suppress both tails.

\subsection{Integration of the two squared errors}
\begin{lemma}[Entropy loss of the rotated state]\label{lem:loss}
Under Eq.~\eqref{win:regime}, the state \(\omega=Q\rho Q^\dagger\) satisfies
\begin{equation}
 D(\omega\Vert\sigma)-D(\omega_{AB}\Vert\sigma_{AB})
 \le C_\beta(1+\beta g)^4 e^{-c_\beta r} .\label{win:loss}
\end{equation}
\end{lemma}
\begin{proof}
Use \(U-au_r=a(U-u_r)+(1-a)U\). At real times, both \(U\) and \(u_r\) are unitary. On the upper edge, put \(w=t+i/2\) and keep \(\sqrt{\sigma}\) on the left to obtain
\begin{align}
 \|\sqrt\sigma(U(w)-a(w)u_r(w))\|_2
 &\le |a(w)|\,\varepsilon(t)+|1-a(w)|,\nonumber\\
 \|\sqrt\sigma(U(w)-a(w)u_r(w))\|_2
 &\le 1+|a(w)|\,\|\sqrt\sigma\,u_r(w)\|_2 .\label{win:two-options}
\end{align}
For \(|t|\le T/2\) use the first line of Eq.~\eqref{win:two-options} and its real-axis counterpart. Since \(\|U(t)\sqrt\omega\|_2=\|\sqrt\sigma U(t+i/2)\|_2=1\), Eqs.~\eqref{dy:real}, \eqref{win:short}, and \eqref{win:center-tail} give
\begin{align*}
 |a(t)|\,\|U(t)-u_r(t)\|+|1-a(t)|
 &\le C(1+\beta g)^2 |t| e^{-\mu r+vT/2}+CM|t|e^{-T/2},\\
 |a(w)|\,\varepsilon(t)+|1-a(w)|
 &\le(e-1)C(1+\beta g)^2(1+|t|)e^{-\mu r+vT/2}+CM|t|e^{-T/2}.
\end{align*}
Since \(vT/2\le\mu r/2\), the two errors satisfy
\begin{align}
 \|[U(t)-W_{AB}(t)]\sqrt\omega\|_2
 &\le C|t|\big[(1+\beta g)^2e^{-\mu r/2}+M e^{-T/2}\big],\nonumber\\
 \|\sqrt\sigma[U(w)-W_{AB}(w)]\|_2
 &\le C(1+|t|)\big[(1+\beta g)^2e^{-\mu r/2}+M e^{-T/2}\big].\label{win:inner}
\end{align}
After squaring, the first line is integrated against \(1/\sinh^2(\pi t)\), the second against \(1/\cosh^2(\pi t)\). The integrals of \(t^2/\sinh^2(\pi t)\) and \((1+|t|)^2/\cosh^2(\pi t)\) over the full real line are finite. Indeed, the first integrand tends to \(\pi^{-2}\) at zero, the second to \(1\), and both decay exponentially at infinity.

On \(T/2<|t|<T\), Eq.~\eqref{win:short} and the second line of Eq.~\eqref{win:two-options} bound the upper-edge error by \(1+e\). On \(|t|\ge T\) the same line gives \(1+e^{-M}e^M=2\). The real-edge error is at most \(2\) throughout both intervals. For \(|t|\ge T/2\ge1\), each weight is at most \(4e^{-2\pi |t|}/(1-e^{-2\pi})^2\), since \(\sinh x=e^x(1-e^{-2x})/2\) and \(\cosh x\ge e^x/2\) for \(x\ge0\). Thus the two outer intervals together contribute at most \(Ce^{-\pi T}\). More explicitly, putting \(x=\pi T/2\), the outer contribution is bounded by
\begin{align*}
 \frac{\pi(1+e)^2}{2}\int_{|t|>T/2}\!
 \left(\frac1{\sinh^2(\pi t)}+\frac1{\cosh^2(\pi t)}\right)dt
 &=(1+e)^2(\coth x-\tanh x)\\
 &=\frac{2(1+e)^2}{\sinh(\pi T)}
 =\frac{4(1+e)^2 e^{-\pi T}}{1-e^{-2\pi T}} .
\end{align*}
For the central interval the square of the common bracket in Eq.~\eqref{win:inner} is at most
\begin{align*}
 \big[(1+\beta g)^2e^{-\mu r/2}+M e^{-T/2}\big]^2
 &\le 2(1+\beta g)^4e^{-\mu r}+2M^2e^{-T}.
\end{align*}
Adding the two contributions to Eq.~\eqref{eq:strip} gives
\begin{align}
 \delta
 &\le C\big[(1+\beta g)^4 e^{-\mu r}+M^2 e^{-T}+ e^{-\pi T}\big]\nonumber\\
 &\le C_\beta(1+\beta g)^4
       \exp\!\left[-r\min\!\left\{\mu,\frac{\mu}{2(v+1)},\frac{\pi\mu}{2(v+1)}\right\}\right].
\end{align}
Here we used \((x+y)^2\le2(x^2+y^2)\) and \(M=C_M(1+\beta g)\).
\end{proof}
\section{Removing the rotation and completing the proof}\label{sec:finish}
\subsection{Continuity with the dimension of the smaller region}
The estimate in Lemma~\ref{lem:loss} applies to \(Q\rho Q^\dagger\). The unitary \(Q_r\) acts entirely in \(B\). Under \(Q_r\), the reduced states on \(AB,BC,B\) and the full state each change by unitary conjugation, so each of their entropies is invariant. With \(\omega=Q\rho Q^\dagger\), we have
\begin{align}
 I(A:C\mid B)_{Q_r\rho Q_r^\dagger}&=I(A:C\mid B)_\rho,\nonumber\\
 x:=\tfrac12\|\omega-Q_r\rho Q_r^\dagger\|_1
 &=\tfrac12\|(Q-Q_r)\rho Q^\dagger+Q_r\rho(Q^\dagger-Q_r^\dagger)\|_1
 \le \min\{1,\norm{Q-Q_r}\}\nonumber\\
 &\le \min\{1,C_\mu g\,e^{-\mu r}\} .\label{fin:trace}
\end{align}
In detail, let \(D\) run over \(AB,BC,B,ABC\). Because \(N_r\subseteq D\), taking the partial trace commutes with conjugation by \(Q_r\). Thus
\begin{align*}
 \tr_{D^c}(Q_r\rho Q_r^\dagger)&=Q_r\rho_D Q_r^\dagger,\\
 S(Q_r\rho_D Q_r^\dagger)
 &=-\tr_D\!\left[Q_r\rho_D Q_r^\dagger Q_r(\log\rho_D)Q_r^\dagger\right]
 =-\tr_D[\rho_D\log\rho_D]=S(\rho_D),\\
 2x&\le \|Q-Q_r\|\,\|\rho\|_1\|Q^\dagger\|
       +\|Q_r\|\,\|\rho\|_1\|Q^\dagger-Q_r^\dagger\|
 =2\|Q-Q_r\| .
\end{align*}
The first inequality in Eq.~\eqref{fin:trace} follows from \(\|AYB\|_1\le\|A\|\|Y\|_1\|B\|\) and \(\|\rho\|_1=1\). Applying an entropy bound separately to all four terms would introduce the dimension of \(B\). The conditional-entropy bound uses the dimension of the system whose entropy is conditioned.

\begin{lemma}[Continuity of conditional entropy \cite{Winter}]\label{lem:continuity}
Let \(\xi,\zeta\) be two states on \(XY\), \(x=\|\xi-\zeta\|_1/2\), \(d_X=\dim\mathcal H_X\), and \(S(X\mid Y)_\xi=S(\xi_{XY})-S(\xi_Y)\). Then
\begin{equation}
 |S(X\mid Y)_\xi-S(X\mid Y)_\zeta|
 \le 2x\log d_X+(1+x)\log(1+x)-x\log x . \label{fin:winter}
\end{equation}
At \(x=0\) we set \(x\log x=0\).
\end{lemma}
\begin{proof}
For \(x>0\), the positive and negative parts of the traceless operator \(\xi-\zeta\) each have trace \(x\). Write \(\xi-\zeta=x(\gamma_+-\gamma_-)\) with states \(\gamma_\pm\). Rearrangement gives a single state with two decompositions,
\begin{equation}
 \frac{\xi+x\gamma_-}{1+x}=\frac{\zeta+x\gamma_+}{1+x},\qquad
 p=\frac{x}{1+x}.
\end{equation}
\begin{align*}
 \gamma_\pm
 &=\frac{|\xi-\zeta|\pm(\xi-\zeta)}{2x},\qquad
 \tr\gamma_\pm=\frac{\|\xi-\zeta\|_1\pm\tr(\xi-\zeta)}{2x}=1,\\
 (1-p)\xi+p\gamma_- - (1-p)\zeta-p\gamma_+
 &=\frac{\xi-\zeta-x(\gamma_+-\gamma_-)}{1+x}=0 .
\end{align*}
For a binary mixture \(\theta=(1-p)\theta_0+p\theta_1\), attach a classical flag \(F\) recording the component. Evaluation of the block-diagonal entropy gives \(S(X\mid YF)=(1-p)S(X\mid Y)_{\theta_0}+p S(X\mid Y)_{\theta_1}\). Strong subadditivity and the entropy bound for a classical flag give
\begin{equation}
 0\le S(X\mid Y)_\theta-S(X\mid YF)=I(X:F\mid Y)
   = I(XY:F)-I(Y:F)\le S(F)=h_2(p).
\end{equation}
In the block calculation, take \(p_0=1-p,\ p_1=p\). The state with the flag is \(\sum_{i=0,1}p_i\theta_i\otimes|i\rangle\langle i|_F\). Its two relevant entropies obey
\begin{align*}
 S(XYF)&=-\sum_i p_i\tr\!\left[\theta_i\big(\log p_i+\log\theta_i\big)\right]
       =h_2(p)+\sum_i p_iS(\theta_i),\\
 S(YF)&=h_2(p)+\sum_i p_iS((\theta_i)_Y),\\
 S(X\mid YF)&=S(XYF)-S(YF)=\sum_i p_i S(X\mid Y)_{\theta_i},
\end{align*}
where \(h_2(p)=-p\log p-(1-p)\log(1-p)\). Indeed, \(I(XY:F)\le S(F)\) follows by preparing \(XY\) from a copy of the classical flag and using data processing. The two mixing corrections lie in the same interval of length \(h_2(p)\), so their difference has magnitude at most \(h_2(p)\). Since \(|S(X\mid Y)|\le\log d_X\) by subadditivity and the Araki--Lieb inequality, the two decompositions give
\begin{align*}
 (1-p)[S(X\mid Y)_\xi-S(X\mid Y)_\zeta]
 &=p[S(X\mid Y)_{\gamma_+}-S(X\mid Y)_{\gamma_-}]+\epsilon_+-\epsilon_-,\\
 0\le\epsilon_\pm&\le h_2(p),\qquad |\epsilon_+-\epsilon_-|\le h_2(p).
\end{align*}
Here \(\epsilon_-\) is the mixing correction for the decomposition containing \(\xi\), and \(\epsilon_+\) for the one containing \(\zeta\). Taking absolute values and using \(p/(1-p)=x\) gives
\begin{align}
 (1-p)|S(X\mid Y)_\xi-S(X\mid Y)_\zeta|&\le2p\log d_X+h_2(p),\nonumber\\
 (1+x)h_2\!\left(\frac{x}{1+x}\right)&=(1+x)\log(1+x)-x\log x .
\end{align}
This proves Eq.~\eqref{fin:winter}.
\end{proof}

\subsection{All collar widths and macroscopic regions}\label{app:widths}
\begin{proof}[Proof of Theorem~\ref{thm:main}]
Write the CMI as \(S(A\mid B)-S(A\mid BC)\), or exchange \(A\) and \(C\). Choose the expression with smaller first system. Partial trace contracts the trace distance, and the right-hand side of Eq.~\eqref{fin:winter} increases with \(x\) (the derivative of the last two terms is \(\log(1+1/x)>0\)). Applying it twice gives
\begin{align}
 |I(A:C\mid B)_\rho-I(A:C\mid B)_\omega|
 &\le 4x\log d_*+2[(1+x)\log(1+x)-x\log x]\nonumber\\
 &\le C(1+\log d_*)\sqrt x
 \le C_\beta(1+\log d_*)(1+\beta g)e^{-\mu r/2} .\label{fin:undo}
\end{align}
For example, if \(d_*=\dim\mathcal H_A\) and \(\zeta=Q_r\rho Q_r^\dagger\), the two applications are
\begin{align*}
 |I(A:C\mid B)_\zeta-I(A:C\mid B)_\omega|
 &\le |S(A\mid B)_\zeta-S(A\mid B)_\omega|
      + |S(A\mid BC)_\zeta-S(A\mid BC)_\omega|\\
 &\le 2\big[2x\log d_*+(1+x)\log(1+x)-x\log x\big].
\end{align*}
For the second line of Eq.~\eqref{fin:undo}, \(0\le x\le1\) gives \((1+x)\log(1+x)\le2x\) and \(-x\log x\le(2/e)\sqrt x\). The last estimate uses Eq.~\eqref{fin:trace} and \(2\sqrt{\beta g}\le1+\beta g\). Since \(I(A:C\mid B)_\omega\le\delta\), Eqs.~\eqref{win:loss} and \eqref{fin:undo} prove the exponential bound whenever Eq.~\eqref{win:regime} holds.

\begin{align*}
 \sup_{0<x\le1}\frac{-x\log x}{\sqrt{x}}
 &=\sup_{y\ge0}2ye^{-y}=\frac{2}{e},\qquad y=-\tfrac12\log x,\\
 \sqrt x &\le\sqrt{C_\mu g}\,e^{-\mu r/2}
 \le\frac{\sqrt{C_\mu}}{2\sqrt\beta}(1+\beta g)e^{-\mu r/2}.
\end{align*}
The factor \(1/\sqrt\beta\) is harmless at fixed positive \(\beta\). Neither this step nor the real-time estimate asserts uniformity in \(\beta\).

Keep the two size dependences separate and use the slower of the two decay rates. Writing \(c>0\) for the rate in Eq.~\eqref{win:loss}, we obtain
\begin{align}
 I(A:C\mid B)_\rho
 &\le I(A:C\mid B)_\omega+\left| I(A:C\mid B)_\rho-I(A:C\mid B)_\omega\right|\nonumber\\
 &\le C_\beta(1+\beta g)^4 e^{-cr}
       +C_\beta(1+\log d_*)(1+\beta g)e^{-\mu r/2}\nonumber\\
 &\le C_\beta\big[(1+\beta g)^4+(1+\log d_*)(1+\beta g)\big]e^{-\min(c,\mu/2)r}.
 \label{fin:combine}
\end{align}
We now remove the restrictions in Eq.~\eqref{win:regime}. Set \(G=1+\beta g\), fix \(0<c_\beta\le\min\{c,\mu/2\}\), and retain the constant \(C\) used to test that equation. The area law~\eqref{eq:area} yields \(I(A:C\mid B)_\rho\le2\beta g\) regardless of the width. Since \(G\ge1\),
\begin{align}
 T<2\quad&\Longrightarrow\quad r<4(v+1)/\mu
 \quad\Longrightarrow\quad 2\beta g\le 2G\le2e^{4c_\beta(v+1)/\mu}G^4e^{-c_\beta r},\nonumber\\
 CG^2e^{-\mu r/2}>1\quad&\Longrightarrow\quad
 2\beta g\le2G^2<2CG^4e^{-\mu r/2}\le 2CG^4e^{-c_\beta r}.
 \label{fin:short}
\end{align}
Taking the maximum of the prefactors in Eqs.~\eqref{fin:combine} and \eqref{fin:short} gives a constant valid in all three regimes. The conditional entropy of the smaller system is between \(-\log d_*\) and \(\log d_*\), so \(I\le2\log d_*\) also holds. This proves Eq.~\eqref{eq:main}. When \(g=0\), the tensor product in Eq.~\eqref{eq:cut} is exact for \(\rho\), and the four entropies cancel.
\end{proof}

For \(n=|\Lambda|\), summing the per-site bound gives \(g\le\sum_X\|h_X\|\le Jn\). Also \(\log d_*\le\min\{|A|,|C|\}\log d_0\). Hence for a sequence of systems with common local and geometric constants,
\begin{equation}
 I(A:C\mid B)_\rho\le C'_\beta(1+n)^4 e^{-c_\beta r}
 ,\qquad
 \frac{r}{\log(1+n)}\longrightarrow\infty
 \quad\Longrightarrow\quad I(A:C\mid B)_\rho\longrightarrow 0\quad(n\to\infty).
\end{equation}
The conclusion allows both \(|A|\) and \(|C|\) to be proportional to \(n\).

As an exact check, suppose \([H_0,V]=0\). For the original pair \((\rho,\sigma)\), \(U(w)=(Z/Z_0)^{iw}e^{i\beta w V}\) already has support in \(B\). The admissible choice \(W_{AB}=U\) makes both integrands in Eq.~\eqref{eq:strip} zero. Thus \(I(A:C\mid B)_\rho=0\) for every \(g\) in this case.

\subsection{Width of a square-lattice strip and recovery after erasure}
\begin{lemma}[Recovery from a strip]\label{lem:strip-recovery}
Consider an \(L\times L\) square lattice with open boundaries and graph distance. Let \(B\) consist of \(R\) consecutive columns spanning the square and let \(A,C\) be the two sides. There exist \(C_\beta\ge1,c_\beta>0\), independent of \(L,R\), for which
\begin{equation}
 I(A:C\mid B)_\rho\le C_\beta L^4e^{-c_\beta R}.
 \label{rec:scaling}
\end{equation}
For any \(s>0\), if \(R\ge[(4+s)\log L+\log C_\beta]/c_\beta\), there is a channel \(\mathcal R_{B\to BC}\) with
\begin{equation}
 \tfrac12\|\rho-(\mathrm{id}_A\otimes\mathcal R_{B\to BC})(\rho_{AB})\|_1
 \le L^{-s/2}.
 \label{rec:trace}
\end{equation}
\end{lemma}
\begin{proof}
Number the columns of \(B\) from 1 to \(R\) and cut between columns \(k=\lfloor R/2\rfloor\) and \(k+1\). A support of diameter at most \(R_0\) that crosses this cut lies in columns \(k+1-R_0,\ldots,k+R_0\). For \(k\ge R_0\) put \(r=k-R_0\). After enlarging the support by \(r\), its extreme columns satisfy
\begin{equation}
 k+1-R_0-r=1,\qquad k+R_0+r=2k\le R .
\end{equation}
Hence \(N_r\subseteq B\). With the row labels in Appendix~\ref{sec:setup}, \(g\le J_\partial L\). Write \(C,c\) for the constants in Eq.~\eqref{eq:main}. Since \(\lfloor R/2\rfloor\ge (R-1)/2\),
\begin{align}
 I(A:C\mid B)_\rho
 &\le C\big[(1+\beta J_\partial L)^4+(1+L^2\log d_0)(1+\beta J_\partial L)\big]
                 e^{-c(\lfloor R/2\rfloor-R_0)}\nonumber\\
 &\le C\big[(1+\beta J_\partial)^4 L^4+(1+\log d_0)(1+\beta J_\partial)L^3\big]
                 e^{c(R_0+1/2)}e^{-cR/2}\nonumber\\
 &\le C\big[(1+\beta J_\partial)^4+(1+\log d_0)(1+\beta J_\partial)\big]
                 e^{c(R_0+1/2)}L^4e^{-cR/2}.
 \label{rec:powers}
\end{align}
For \(k<R_0\), \(I\le 2L^2\log d_0\le2(\log d_0)e^{cR_0}L^4e^{-cR/2}\). Taking \(c_\beta=c/2\) and the larger of the two prefactors and 1 proves Eq.~\eqref{rec:scaling}. The condition on \(R\) now yields
\begin{equation}
 I(A:C\mid B)_\rho\le
 \exp(\log C_\beta+4\log L-c_\beta R)
 \le \exp(-s\log L)=L^{-s}.
\end{equation}
For completeness, the recovery theorem of Fawzi and Renner~\cite{FR}, with natural logarithms and the unsquared fidelity, states that for any tripartite state \(\rho\) there exists a completely positive trace-preserving map \(\mathcal R_{B\to BC}\) such that
\begin{equation}
 \widehat\rho=(\mathrm{id}_A\otimes\mathcal R_{B\to BC})(\rho_{AB}),\qquad
 F(\rho,\widehat\rho)=\|\sqrt\rho\,\sqrt{\widehat\rho}\|_1
 \ge e^{-I(A:C\mid B)_\rho/2}.
 \label{rec:FR}
\end{equation}
The universal recovery theorem~\cite{SFR,Junge} strengthens the quantifiers in Eq.~\eqref{rec:FR}. For every fixed marginal \(\rho_{BC}\) one can choose a single channel for which that inequality holds for all extensions to \(ABC\). Thus the two overlapping marginals suffice to specify the reconstructed state. Implementing this channel may require operations over the entire strip.

For any two states \(\xi,\zeta\), the Fuchs--van de Graaf inequalities~\cite{Fuchs} read \(1-F(\xi,\zeta)\le\|\xi-\zeta\|_1/2\le\sqrt{1-F(\xi,\zeta)^2}\). With \(I=I(A:C\mid B)_\rho\) the upper inequality gives
\begin{equation}
 \tfrac12\|\rho-\widehat\rho\|_1
 \le\sqrt{1-F(\rho,\widehat\rho)^2}
 \le\sqrt{1-e^{-I}}
 =\left(\int_0^I e^{-u}du\right)^{1/2}
 \le\sqrt I\le L^{-s/2}.
\end{equation}
The channel has no access to \(A\). Its input may include every spin of \(B\).
\end{proof}

\subsection{Entanglement between the separated regions}
For the entanglement bound in the main text, recall the definition of squashed entanglement~\cite{CW} in natural logarithmic units. The infimum runs over extensions \(\xi_{ACE}\) of the specified state. Setting \(E=B\) and \(\xi_{ACE}=\rho_{ACB}\) gives
\[
 E_{\rm sq}(A:C)_{\rho_{AC}}
  :=\tfrac12\inf_{\xi_{ACE}:\,\tr_E\xi_{ACE}=\rho_{AC}} I(A:C\mid E)_\xi
  \le \tfrac12 I(A:C\mid B)_\rho\le\tfrac{C_\beta}{2}L^4e^{-c_\beta R}.
\]
Only the last inequality uses the square geometry.
\section{Quasi-locality of quantum belief propagation along a cut}\label{sec:qbp-result}
\subsection{QBP gauges and the cost of a long interface}\label{sec:older}
Hastings introduced QBP to calculate thermal observables by varying a local interaction~\cite{Hastings2007}. We first ask which choices of the unitary in Eq.~\eqref{st:freedom} give the original QBP generator and the Hermitian generator based on Kim's filter~\cite{Kim2012,KB,Capel}. This comparison also explains why we use a Gaussian for a long interface. Throughout this subsection let \(H_t=H_0+tV\), \(0\le t\le1\), and regard \(V\) as a single perturbation supported on \(X\). At fixed \(t\), let \(E_i\) be the eigenvalues of \(H_t\). In the instantaneous eigenbasis, with \(\nu=E_i-E_j\) and \(x=\beta\nu/2\), Duhamel's formula gives
\begin{align*}
 (\partial_t e^{-\beta H_t})_{ij}
 &=-V_{ij}\int_0^\beta e^{-(\beta-u)E_i-uE_j}\,du
 =V_{ij}\frac{e^{-\beta E_i}-e^{-\beta E_j}}{\nu}\\
 &=-\frac{\tanh x}{\nu}V_{ij}(e^{-\beta E_i}+e^{-\beta E_j}).
\end{align*}
We take continuous limits at \(\nu=0\). Consider a generator whose matrix elements have the form \(\eta_{ij}=f(\nu)V_{ij}\) with \(f\) real and continuous. The QBP equation for all Hamiltonians and perturbations then reduces to a scalar identity. Indeed,
\begin{align*}
 (\eta e^{-\beta H_t}+e^{-\beta H_t}\eta^\dagger)_{ij}
 &=e^{-\beta E_j}\big[f(\nu)+e^{-2x}f(-\nu)\big]V_{ij},\\
 f(\nu)+e^{-2x}f(-\nu)=\frac{e^{-2x}-1}{\nu}
 &\quad\Longleftrightarrow\quad
 e^x[1+\nu f(\nu)]=e^{-x}[1-\nu f(-\nu)] \qquad(\nu\ne0).
\end{align*}
Thus \(\widehat p(\nu)=e^x[1+\nu f(\nu)]\) is even. For \(\nu=0\), the QBP equation gives \(2f(0)=-\beta\), so \(\widehat p(0)=1\) and \(\widehat p'(0)=0\). Conversely, each real, even, continuous function \(\widehat p\) with these values gives a gauge of the form
\[
 (iK_t)_{ij}=\frac{1-\widehat p(\nu)}{\nu}V_{ij},\qquad
 \partial_t U_t=-iK_t U_t,\qquad U_0=\id,\qquad
 f(\nu)=\frac{e^{-x}\widehat p(\nu)-1}{\nu}.
\]
The first coefficient is odd, hence \(iK_t\) is anti-Hermitian. Substitution into Eq.~\eqref{st:derivative} gives the last formula. This parametrizes the real scalar multipliers in the ansatz above. The unitary in Eq.~\eqref{st:freedom} need not be of this form.

For Hastings's generator the Hermitian part is fixed to \(-\beta V/2\) [Eqs.~(6) and (8) of Ref.~\cite{Hastings2007}]. For Kim's filter the anti-Hermitian part vanishes [Sec.~III C of Ref.~\cite{Kim2012}]. As shown after Lemma~\ref{st:gen}, these prescriptions give \(\widehat p(\nu)=x/\sinh x\) and \(1/\cosh x\), respectively. The real-time densities for the \emph{rotation} in Eq.~\eqref{st:gauge} follow by setting \(y=e^{2\pi u/\beta}\) and using Euler's beta integral and the reflection formula,
\begin{align*}
 \int_{\R}\frac{\pi\,e^{iu\nu}}{2\beta\cosh^2(\pi u/\beta)}\,du
 &=\int_0^\infty\frac{y^{ix/\pi}}{(1+y)^2}\,dy
 =\Gamma(1+ix/\pi)\Gamma(1-ix/\pi)=\frac{x}{\sinh x},\\
 \int_{\R}\frac{e^{iu\nu}}{\beta\cosh(\pi u/\beta)}\,du
 &=\frac1\pi\int_0^\infty\frac{y^{-1/2+ix/\pi}}{1+y}\,dy
 =\frac{\Gamma(1/2+ix/\pi)\Gamma(1/2-ix/\pi)}{\pi}=\frac1{\cosh x}.
\end{align*}
The two densities decay as \(e^{-2\pi|u|/\beta}\) and \(e^{-\pi|u|/\beta}\). Both have poles at \(u=\pm i\beta/2\), exactly on the lines used in Eq.~\eqref{st:shift} and its conjugate. In contrast, the Gaussian density and its shift obey
\[
 \int_{\R}|u|e^{b|u|}\big[p(u)+|p(u-i\beta/2)|\big]\,du
 =(1+e^{1/16})\int_{\R}|u|e^{b|u|}p(u)\,du<\infty
 \qquad (b>0).
\]
Thus the same real-time estimate works for both the rotation and the Gibbs update at every exponential rate in Eq.~\eqref{st:profiles}. We use this freedom to compensate for the growth under conjugation. The poles alone give no lower bound on the truncation error of either earlier gauge.

We now estimate the update in the Hermitian gauge to identify the dependence on the cut length. Write \((D_t)_{ij}=-(\tanh x/\nu)V_{ij}\). Uniqueness for the linear equation gives
\[
 \partial_t e^{-\beta H_t}=\{D_t,e^{-\beta H_t}\},\qquad
 \partial_t T(t)=D_tT(t),\quad T(0)=\id
 \quad\Longrightarrow\quad
 e^{-\beta H_t}=T(t)e^{-\beta H_0}T(t)^\dagger .
\]
The density averaging \(V\) to give \(-2D_t/\beta\) differs from the density that generates the rotation. The Fourier pair in Ref.~\cite{Capel} reads
\begin{align*}
 -\frac2\beta D_t
 &=\int_{\R}du\,\frac{2}{\beta\pi}
     \log\frac{e^{\pi|u|/\beta}+1}{e^{\pi|u|/\beta}-1}\,\tau_u^{H_t}(V),\\
 \int_{\R}du\,\frac{2}{\beta\pi}
     \log\frac{e^{\pi|u|/\beta}+1}{e^{\pi|u|/\beta}-1}\,e^{iu\nu}
 &=\frac{\tanh(\beta\nu/2)}{\beta\nu/2}
 \ \xrightarrow{\nu\to0}\ 1 .
\end{align*}
For finite-range interactions on a finite subset of a cubic lattice with uniform local bounds along the path, the locality estimate of Capel \emph{et al.}~\cite{Capel} (Proposition 18 and Lemma 20 in \href{https://arxiv.org/abs/2310.09182}{arXiv:2310.09182}) takes the following form. The real-time filter for \(-2D_t/\beta\) is a probability density. The normalized partial trace \(D_{t,r}\) onto \(X[r]\), extended by the identity, therefore satisfies the first bound below by contractivity. The second follows from their Lieb--Robinson estimate, with constants independent of \(X,r,t\) and the volume,
\[
 \|D_{t,r}\|\le\|D_t\|\le \frac{\beta}{2}\|V\|,\qquad
 \|D_t-D_{t,r}\|\le\frac{\beta}{2}\|V\|\,C_\beta |X|e^{-\kappa_\beta r}.
\]
Let \(T_r(t)\) solve the same equation with \(D_{t,r}\). The norm of the evolution on an interval of length \(u\) is at most \(e^{u\beta\|V\|/2}\) for either choice. Differentiate \(T(t)T(u)^{-1}T_r(u)\) with respect to \(u\) and integrate to obtain
\begin{align*}
 T(t)-T_r(t)
 &=\int_0^t T(t)T(u)^{-1}(D_u-D_{u,r})T_r(u)\,du,\\
 \|T(t)-T_r(t)\|
 &\le\int_0^t e^{(t-u)\beta\|V\|/2}\|D_u-D_{u,r}\| e^{u\beta\|V\|/2}\,du\\
 &\le \tfrac12\beta t\|V\| e^{t\beta\|V\|/2}\,C_\beta |X|e^{-\kappa_\beta r}.
\end{align*}
For a bond of bounded strength, this estimate is uniform in the system size. In one dimension, a single cut changes only a bounded number of finite-range terms. Local approximations to the updates can then be used to evaluate successive ratios of partition functions~\cite{KSfree,Scalet}. If correlations decay, one can also bound the effect of a local change on distant observables~\cite{Capel}. Indeed, for \(Y\) supported outside \(X[r]\), \(\sigma=e^{-\beta H_0}/Z_0\), and \(T_r=T_r(1)\), the effect of the restricted update is exactly
\[
 \frac{\tr(YT_r\sigma T_r^\dagger)}{\tr(T_r\sigma T_r^\dagger)}
 -\tr(\sigma Y)
 =\frac{\tr(\sigma YT_r^\dagger T_r)-\tr(\sigma Y)\tr(\sigma T_r^\dagger T_r)}
 {\tr(\sigma T_r^\dagger T_r)} .
\]
The commutation relation \([Y,T_r]=0\) turns the numerator into a covariance. Also \(T_r^\dagger T_r\ge e^{-\beta\|V\|}\id\) by the inverse evolution bound. For fixed \(V\), the approximation error decays with \(r\), and the covariance can be estimated at the remaining distance.

For a long cut an exponential dependence on \(\|V\|\) can persist in a bound on the final state. To see the issue quantitatively, take the finite-range case of Ref.~\cite{Kuwahara}, Supplemental Material, Eqs.~(S.118)--(S.120) and (S.135). For a connected region with boundary of size \(m\), let \(\widetilde T_r\) be the update obtained there by projecting the generator onto the radius-\(r\) neighborhood of the geometric boundary. In our sign convention, for generator error bounded by \(\bar\phi_{\beta,m}e^{-\kappa_\beta r}\le1\), the result reads
\[
 \frac1Z\big\|e^{-\beta H}-\widetilde T_r e^{-\beta H_0}\widetilde T_r^\dagger\big\|_1
 \le 13\,\bar\phi_{\beta,m} e^{2\beta\|V\|-\kappa_\beta r},\qquad
 \bar\phi_{\beta,m}\le C_\beta m(1+m).
\]
The denominator on the left is the exact partition function. For \(Y=\widetilde T_r e^{-\beta H_0}\widetilde T_r^\dagger/Z\), the same right-hand side bounds the trace distance after normalization, since
\[
 \tfrac12\|\rho-Y/\tr Y\|_1
 \le\tfrac12\big(\|\rho-Y\|_1+|1-\tr Y|\big)\le\|\rho-Y\|_1 .
\]
When \(\|V\|\) grows linearly with \(m\), this bound calls for a radius of order \(m\). It gives no lower bound on the necessary radius. In Theorem~\ref{thm:qbp} we change both the gauge and the comparison. We compute the Gaussian generator with a restricted Hamiltonian and estimate the ratio of two updates. The theorem makes no assertion about the error of the projected Hermitian generator above. The proof uses Eq.~\eqref{eq:labels} and does not require clustering. The normalization of a QBP filter also differs from the trace-preserving channel construction of Ref.~\cite{KK}.

\subsection{Joining two systems by a local Gibbs update}
Suppose that two spin systems have separately reached thermal equilibrium at the same temperature. We restore the interactions across their common boundary. How far into either system must the Gibbs update act to reproduce the joint equilibrium state to a given accuracy? The answer below uses the total strength of the restored interactions and their ordering along the cut. The result does not require any assumption on the decay of correlations.

Take any bipartition of the lattice. In the notation of Eq.~\eqref{eq:cut} the two parts are $AB_1$ and $B_2C$, but here there is no need to subdivide either part. Remove all interactions crossing the cut to obtain $H_0$. As before, $V=\sum_e v_e$ is their sum, $g=\sum_e\|v_e\|$, $H_s=H_0+sV$, and $\rho_s=e^{-\beta H_s}/Z_s$ for $0\le s\le1$. In particular, $\rho_0=\sigma$ and $\rho_1=\rho$. For any integer $r\ge0$, restrict $H_s$ to $N_r=\bigcup_e X_e[r]$ to obtain $h_{s,r}$. We do not impose $N_r\subseteq B$.

Use the Gaussian gauge of Lemma~\ref{st:gen} for both Hamiltonians. Let $F_s$ and $P_s$ be the corresponding QBP factors from $s$ to $1$,
\begin{align}
 F_s&=\bar\Phi_1\bar\Phi_s^{-1}
     =e^{-\beta H/2}U_1 U_s^\dagger e^{\beta H_s/2},\nonumber\\
 P_s&=\bar\Phi_{r,1}\bar\Phi_{r,s}^{-1}
     =e^{-\beta h_r/2}U_{r,1}U_{r,s}^\dagger e^{\beta h_{s,r}/2}.
 \label{qp:factors}
\end{align}
Both factors are invertible. The unitary products cancel when we form the Gibbs weights,
\begin{align*}
 F_s e^{-\beta H_s}F_s^\dagger
 &= e^{-\beta H/2} U_1U_s^\dagger
    \underbrace{e^{\beta H_s/2}e^{-\beta H_s}e^{\beta H_s/2}}_{=\id}
    U_sU_1^\dagger e^{-\beta H/2}
 =e^{-\beta H},\\
 P_s e^{-\beta h_{s,r}}P_s^\dagger&=e^{-\beta h_r}.
\end{align*}
The second equality is exact on $N_r$. The question is what happens when we apply $P_s$ to the Gibbs state of the \emph{full} Hamiltonian $H_s$.

The amplitude $F_s e^{-\beta H_s/2}=e^{-\beta H/2}U_1U_s^\dagger$ gives the Gibbs weight when multiplied by its adjoint on the right. Inserting $O$ at coupling $s$ changes this amplitude to $F_s O e^{-\beta H_s/2}$. Define the normalized response by
\begin{equation}
 a_s(O)=\frac{\|F_s O e^{-\beta H_s/2}\|_2}{\|F_s e^{-\beta H_s/2}\|_2},
 \qquad \|F_s e^{-\beta H_s/2}\|_2^2
 =\tr(F_s e^{-\beta H_s}F_s^\dagger)=Z .
 \label{qp:as}
\end{equation}
For the actual restriction error, let $\eta_{s;e}$ and $\eta_{r,s;e}$ be the contributions of $v_e$ to the two generators in Eq.~\eqref{st:kernel}. Their difference is
\begin{align}
 \delta_e(s)&=\eta_{s;e}-\eta_{r,s;e}
 =i\int_\R p(u-i\beta/2)\!\int_0^u
 \big[\tau_v^{H_s}(v_e)-\tau_v^{h_{s,r}}(v_e)\big]\,dv\,du,
 \qquad \eta_s-\eta_{r,s}=\sum_e\delta_e(s).
 \label{qp:actual}
\end{align}

\begin{theorem}[Quasi-locality of the Gibbs update]\label{thm:qbp}
Assume Eqs.~\eqref{eq:local-data} and \eqref{eq:labels} for the bipartition above. Fix $0<\beta<\infty$ and $\mu>0$. For every $0\le s\le1$ and integer $r\ge0$, the Gaussian QBP factors satisfy
\begin{align}
 \max\!\left\{\|P_s F_s^{-1}-\id\|,\ \|F_s P_s^{-1}-\id\|\right\}
 &\le \exp\!\big[C_\mu(1-s)g e^{-\mu r}\big]-1,\label{qp:ratio}\\
 \frac12\left\|\rho-\frac{P_s\rho_sP_s^\dagger}{\tr(P_s\rho_sP_s^\dagger)}\right\|_1
 &\le\min\!\left\{1,C_\mu(1-s)g e^{-\mu r}\right\},\label{qp:state}\\
 \left|\log\tr(\rho_s P_s^\dagger P_s)-\log\frac{Z}{Z_s}\right|
 &\le 2C_\mu(1-s)g e^{-\mu r}.\label{qp:partition}
\end{align}
For an operator $O_x$ on any one site $x$, and for the contribution of any cut term $v_e$,
\begin{align}
 a_s(O_x)\le\|F_sO_x F_s^{-1}\|&\le C_\beta\|O_x\|,\label{qp:insertion}\\
 \max_{T\in\{F_s,P_s\}}\|T\delta_e(s)T^{-1}\|&\le C_\mu\|v_e\|e^{-\mu r}.
 \label{qp:residual}
\end{align}
The constants depend only on $\beta,d_0,R_0,J,v_0,c_0,c_1,J_\partial$ and, for $C_\mu$, on $\mu$. They are independent of $g$, $r$, the length of the cut, and the volume.
\end{theorem}

At $s=0$, $(P_0F_0^{-1})^\dagger=\Phi^{-1}\Phi_r$ and $(F_0P_0^{-1})^\dagger=\Phi_r^{-1}\Phi$. Thus Eq.~\eqref{qp:ratio} contains the relative estimate used in the Markov proof. Equations~\eqref{qp:state} and \eqref{qp:partition} have a linear dependence on $g$ for every $r$. We prove them directly by normalizing the amplitude along the interpolation.

\subsection{What a later QBP factor does to an insertion}

\begin{proof}[Proof of Eqs.~\eqref{qp:insertion} and \eqref{qp:residual}]
Take $T=F_s$ or $P_s$. The denominator below is nonzero since $T$ and $e^{-\beta H_s/2}$ are invertible. For any $O$,
\begin{align}
 \frac{\|T O e^{-\beta H_s/2}\|_2}{\|T e^{-\beta H_s/2}\|_2}
 &=\frac{\|(T O T^{-1})(T e^{-\beta H_s/2})\|_2}
         {\|T e^{-\beta H_s/2}\|_2}
 \le\|T O T^{-1}\| .
 \label{qp:weighted}
\end{align}
Here $\|XY\|_2^2=\tr(Y^\dagger X^\dagger XY)\le\|X\|^2\tr(Y^\dagger Y)$. To estimate this conjugation we use the interval expansion of Lemma~\ref{st:interlemma}. Its proof and that of Lemma~\ref{st:projectlemma} involve only the local interactions and the ordering along the cut. They apply before we choose a third region.

Choose a common upper bound $m_0$ for $M_0$ of $\eta_s$ and $\eta_{r,s}$ using Eq.~\eqref{st:strength} with $\xi=0$, $a=1$. Next choose a common upper bound $m_1$ for their $M_{2m_0}$ using $a>2m_0c_1$. These bounds hold for all $r$ and all volumes. If $\pi(\supp O)$ lies in an interval of $m$ labels, Eq.~\eqref{st:interval} gives
\begin{align*}
 \|T O T^{-1}\|
 &\le \exp\!\left[2M_0m(1-s)+4(1-s)M_{2M_0(1-s)}\right]\|O\|\\
 &\le e^{(2m_0m+4m_1)(1-s)}\|O\|.
\end{align*}
For a single spin $m=1$, so $C_\beta=e^{2m_0+4m_1}$ suffices in Eq.~\eqref{qp:insertion}. The same bound holds for all operators on one label, regardless of the number of spins carrying it.

The operator $\delta_e(s)$ need not have small support. To see how much of its norm can be amplified, use the normalized partial traces $E_n$ of Lemma~\ref{st:projectlemma} onto $X_e[n]$. Keep the entire term $E_r\delta_e(s)$ and expand only the rest. For every fixed $a>0$, Eqs.~\eqref{st:profiles} and \eqref{st:shells} give a common $C_a$ such that
\begin{align*}
 \delta_e(s)&=E_r\delta_e(s)+\sum_{n>r}(E_n-E_{n-1})\delta_e(s),\\
 \|E_r\delta_e(s)\|&\le\|\delta_e(s)\|\le C_a\|v_e\|e^{-ar},\\
 \|(E_n-E_{n-1})\delta_e(s)\|
 &\le\|\eta_{s;e}^{[n]}\|+\|\eta_{r,s;e}^{[n]}\|
 \le 2C_a\|v_e\|e^{-an}\qquad(n>r).
\end{align*}
Both terms at a given $n$ are supported on $X_e[n]$. By Eq.~\eqref{eq:labels} the interval length is at most $c_0+c_1n$. With $b_*=1+2m_0c_1$ as in Eq.~\eqref{st:amplification}, take $a=b_*+\mu$ and sum to obtain
\begin{align*}
 \|T\delta_e(s)T^{-1}\|
 &\le e^{2m_0c_0+4m_1}C_a\|v_e\|
       \left[e^{b_*r-ar}+2\sum_{n>r}e^{b_*n-an}\right]\\
 &=\underbrace{e^{2m_0c_0+4m_1} C_{b_*+\mu}
       \left(1+\frac{2e^{-\mu}}{1-e^{-\mu}}\right)}_{=:C_\mu}
     \|v_e\|e^{-\mu r}.
\end{align*}
This proves Eq.~\eqref{qp:residual}. We use this same $C_\mu$ throughout the proof of Theorem~\ref{thm:qbp}. With $T=P_s$ in Eq.~\eqref{qp:weighted}, in particular,
\begin{equation}
 \frac{\|P_s\delta_e(s)e^{-\beta H_s/2}\|_2}{\|P_s e^{-\beta H_s/2}\|_2}
 \le C_\mu\|v_e\|e^{-\mu r}.
 \label{qp:residual-weight}
\end{equation}
Thus the subsequent QBP evolution preserves an exponentially small bound for each generator error before the sum over $e$.
\end{proof}

\subsection{Relative error over a finite change of the coupling}
\begin{proof}[Proof of Eq.~\eqref{qp:ratio}]
We compare the two factors at a variable starting point $t\in[s,1]$. Set $R_t=P_tF_t^{-1}$. The derivative acts on the initial point in both factors. From Eq.~\eqref{qp:factors} we obtain
\begin{align*}
 F_t'&=-F_t\eta_t,\qquad (F_t^{-1})'=\eta_t F_t^{-1},
 \qquad P_t'=-P_t\eta_{r,t},\\
 R_t'&=-P_t\eta_{r,t}F_t^{-1}+P_t\eta_t F_t^{-1}
     =P_t(\eta_t-\eta_{r,t})P_t^{-1}R_t .
\end{align*}
The generator is the same $G_t$ as in the proof of Lemma~\ref{st:comparison}. By Eq.~\eqref{qp:residual},
\begin{align}
 G_t&=P_t(\eta_t-\eta_{r,t})P_t^{-1}
     =\sum_e P_t\delta_e(t)P_t^{-1},\nonumber\\
 \|G_t\|&\le\sum_e C_\mu\|v_e\|e^{-\mu r}
          =C_\mu g e^{-\mu r} .
 \label{qp:generator}
\end{align}
The common endpoint is $R_1=R_1^{-1}=\id$. Integrating $R_t'=G_tR_t$ and $(R_t^{-1})'=-R_t^{-1}G_t$ backwards gives
\begin{align*}
 R_s&=\id-\int_s^1 G_tR_t\,dt,\qquad
 R_s^{-1}=\id+\int_s^1 R_t^{-1}G_t\,dt,\\
 R_s-\id
 &=\sum_{k\ge1}(-1)^k
   \int_{s<t_1<\cdots<t_k<1}G_{t_1}\cdots G_{t_k}\,dt_1\cdots dt_k,\\
 R_s^{-1}-\id
 &=\sum_{k\ge1}
   \int_{s<t_1<\cdots<t_k<1}G_{t_k}\cdots G_{t_1}\,dt_1\cdots dt_k .
\end{align*}
At fixed volume the remainder after $k$ substitutions has norm bounded by
\[
 \sup_{s\le t\le1}\max\{\|R_t\|,\|R_t^{-1}\|\}
 \frac{\big[(1-s)C_\mu g e^{-\mu r}\big]^k}{k!}
 \xrightarrow{k\to\infty}0 .
\]
The supremum is finite by continuity and disappears in this limit. The two product orders have the same norm bound. For each sign,
\begin{align*}
 \|R_s^{\pm1}-\id\|
 &\le\sum_{k\ge1}\frac{\big[(1-s)C_\mu g e^{-\mu r}\big]^k}{k!}
 =\exp\!\big[C_\mu(1-s)g e^{-\mu r}\big]-1 .
\end{align*}
Since $R_s^{-1}=F_sP_s^{-1}$, this proves the claimed estimates.
\end{proof}

\subsection{Normalized states and free-energy differences}\label{app:normalize}
\begin{proof}[Proof of Eqs.~\eqref{qp:state} and \eqref{qp:partition}]
We keep the final Gibbs weight fixed and vary $R_t$. Let $M_t=R_t e^{-\beta H/2}$. The exact update identity gives
\begin{align*}
 M_t'&=G_tM_t,\qquad M_1=e^{-\beta H/2},\\
 M_tM_t^\dagger
 &=P_t\big[F_t^{-1}e^{-\beta H}(F_t^{-1})^\dagger\big]P_t^\dagger
   =P_t e^{-\beta H_t}P_t^\dagger,\\
 \|M_t\|_2^2&=Z_t\tr(\rho_t P_t^\dagger P_t)>0.
\end{align*}
In particular, $D_t=M_t/\|M_t\|_2$ is well defined, and $D_tD_t^\dagger$ interpolates between the approximate output at $s$ and the exact Gibbs state at $1$. Write $\alpha_t=\operatorname{Re}\tr(D_t^\dagger G_tD_t)$. Then
\begin{align*}
 \frac{d}{dt}\|M_t\|_2^2
 &=2\operatorname{Re}\tr(M_t^\dagger G_tM_t)=2\alpha_t\|M_t\|_2^2,\\
 |\alpha_t|&\le\|D_t\|_2\|G_tD_t\|_2\le\|G_t\|,\\
 D_t'&=G_tD_t-\frac{D_t}{2}\frac{d}{dt}\log\|M_t\|_2^2
      =(G_t-\alpha_t\id)D_t,\\
 \|D_t'\|_2^2
 &=\|G_tD_t\|_2^2-2\alpha_t\operatorname{Re}\tr(D_t^\dagger G_tD_t)
             +\alpha_t^2\|D_t\|_2^2
  =\|G_tD_t\|_2^2-\alpha_t^2
  \le\|G_t\|^2 .
\end{align*}
The normalization removes the change in length of $M_t$. Using $\|XY^\dagger\|_1\le\|X\|_2\|Y\|_2$ on the two terms of the derivative, we find
\begin{align*}
 \frac12\left\|\rho-\frac{P_s\rho_s P_s^\dagger}{\tr(P_s\rho_s P_s^\dagger)}\right\|_1
 &=\frac12\|D_1D_1^\dagger-D_sD_s^\dagger\|_1\\
 &\le\frac12\int_s^1
   \left(\|D_t'D_t^\dagger\|_1+\|D_t(D_t')^\dagger\|_1\right)\,dt\\
 &\le\int_s^1\|D_t'\|_2\|D_t\|_2\,dt
 \le\int_s^1\|G_t\|\,dt
 \le C_\mu(1-s)g e^{-\mu r}.
\end{align*}
The trace distance of two states is at most one. This proves Eq.~\eqref{qp:state} without requiring $g e^{-\mu r}$ to be small. For the normalization factor we integrate the logarithmic derivative instead,
\begin{align*}
 \left|\log\tr(\rho_s P_s^\dagger P_s)-\log\frac{Z}{Z_s}\right|
 &=\left|\log\frac{Z_s\tr(\rho_sP_s^\dagger P_s)}{Z}\right|
  =\left|\log\frac{\|M_s\|_2^2}{\|M_1\|_2^2}\right|\\
 &=\left|2\int_s^1\alpha_t\,dt\right|
 \le 2\int_s^1\|G_t\|\,dt
 \le 2C_\mu(1-s)g e^{-\mu r}.
\end{align*}
This completes the proof of Theorem~\ref{thm:qbp}.
\end{proof}

For comparison, the error in the \emph{unnormalized} Gibbs weight follows from Eq.~\eqref{qp:ratio} alone. Indeed, setting $R_s=P_s F_s^{-1}$ as above,
\begin{align*}
 \frac{\|P_s e^{-\beta H_s}P_s^\dagger-e^{-\beta H}\|_1}{Z}
 &=\|R_s\rho R_s^\dagger-\rho\|_1\\
 &=\|(R_s-\id)\rho R_s^\dagger+\rho(R_s^\dagger-\id)\|_1\\
 &\le\|R_s-\id\|(\|R_s\|+1)\\
 &\le\exp\!\big[2C_\mu(1-s)g e^{-\mu r}\big]-1 .
\end{align*}
The distinction matters when $g$ grows with the cut length. In Eq.~\eqref{qp:state}, for $g>0$, $s<1$, and $0<\epsilon<1$, a sufficient integer radius for a trace distance at most $\epsilon$ is
\[
 r=\max\!\left\{0,\left\lceil
   \frac{1}{\mu}\log\frac{C_\mu(1-s)g}{\epsilon}\right\rceil\right\}.
\]
If $g=0$ or $s=1$, both factors are the identity. For a straight cut of length $L$ on the square lattice with one label per row and $s=0$, we have $g\le J_\partial L$ and $\rho_0$ is the product of the two uncoupled Gibbs states. Thus a factor supported within $O(1+\log(L/\epsilon))$ lattice spacings of the cut suffices at fixed $\beta$ and $\mu$. The operator can act collectively along the cut. The normalized operation on an input $\xi$ given by $\xi\mapsto P_s\xi P_s^\dagger/\tr(P_s\xi P_s^\dagger)$ is generally nonlinear, so this estimate alone supplies neither a recovery channel nor a guarantee on the success probability of implementing the update by postselection.

Equation~\eqref{qp:partition} has a different use. Since $P_s$ acts only in $N_r$, cyclicity and the definition of the partial trace give
\[
 \tr(P_s\rho_sP_s^\dagger)
 =\tr(\rho_s P_s^\dagger P_s)
 =\tr_{N_r}\!\left[(\rho_s)_{N_r}P_s^\dagger P_s\right].
\]
If the marginal $(\rho_s)_{N_r}=\tr_{N_r^c}\rho_s$ is available, $-\beta^{-1}$ times the logarithm of this local expectation approximates the free-energy difference $-\beta^{-1}\log(Z/Z_s)$ with absolute error at most $2C_\mu(1-s)g e^{-\mu r}/\beta$. The marginal is that of the original system at coupling $s$. Replacing it by $e^{-\beta h_{s,r}}/\tr_{N_r}(e^{-\beta h_{s,r}})$ would require a separate estimate of the effect of removing the interactions at the edge of $N_r$.

\subsection{Arbitrary insertions and actual restriction errors}
Equation~\eqref{qp:insertion} also bounds insertions on any fixed number of sites, even when they are far apart. For $O$ on $k$ sites, write $O=\sum_{\mathbf i,\mathbf j}O_{\mathbf i\mathbf j}\prod_{x=1}^k E^{(x)}_{i_x j_x}$ in a product basis, with $E^{(x)}_{ij}=|i\rangle\langle j|$ at site $x$. Since conjugation preserves products,
\begin{align*}
 a_s(O)&\le\|F_s O F_s^{-1}\|
 \le\sum_{\mathbf i,\mathbf j}|O_{\mathbf i\mathbf j}|
       \prod_{x=1}^k\|F_s E^{(x)}_{i_x j_x} F_s^{-1}\|\\
 &\le d_0^{2k} C_\beta^k\|O\| .
\end{align*}
Here each matrix unit has norm one and $|O_{\mathbf i\mathbf j}|\le\|O\|$. This bound for arbitrary insertions differs in scope from Eq.~\eqref{qp:residual-weight}, where the inserted operator is fixed by the two Hamiltonians. We can make this distinction precise in the state estimate.

In the preceding proof, before taking the operator norm of $G_t$, both $\|D_t'\|_2$ and $|\alpha_t|$ are bounded by $\|G_tD_t\|_2$. By Eq.~\eqref{qp:factors},
\begin{align*}
 M_t&=P_tF_t^{-1}e^{-\beta H/2}
     =P_t e^{-\beta H_t/2} U_t U_1^\dagger,\\
 G_tM_t&=P_t(\eta_t-\eta_{r,t})e^{-\beta H_t/2}U_tU_1^\dagger,\\
 \|G_tD_t\|_2
 &=\frac{\|P_t(\eta_t-\eta_{r,t})e^{-\beta H_t/2}\|_2}
         {\|P_t e^{-\beta H_t/2}\|_2}
 \le \sum_e
 \frac{\|P_t\delta_e(t)e^{-\beta H_t/2}\|_2}
      {\|P_t e^{-\beta H_t/2}\|_2}.
\end{align*}
The right unitary cancels from both norms. This calculation uses no spatial assumption. A bound of the form~\eqref{qp:residual-weight} for the actual errors alone would therefore suffice for Eqs.~\eqref{qp:state} and \eqref{qp:partition} on other geometries. The proof of Eq.~\eqref{qp:ratio} uses the stronger estimate on the operator norm of $G_t$. We next express the stronger estimate for arbitrary insertions in terms of complex-time evolution.
\subsection{Complex-time evolution and stability under local insertions}\label{sec:complex}
We isolate the convergence question behind the proof of Theorem~\ref{thm:qbp}. Fix a real interval \([s,1]\) and a continuous generator \(D(u)\) in finite volume. We will take \(D(u)=\eta_u\) or \(D(u)=\eta_{r,u}\). Multiply the generator by \(z\in\mathbb C\), keeping the path \(H_u\) fixed. Write
\begin{align}
 \partial_u F_s(z,u)&=zD(u)F_s(z,u),\qquad F_s(z,s)=\id,\nonumber\\
 F_s(z)&=F_s(z,1),\qquad
 \mathcal A_z(O)=F_s(z)O F_s(z)^{-1}.
 \label{ct:evolution}
\end{align}
At \(z=1\) the two choices give \(F_s\) and \(P_s\), respectively. Away from this point we do not require \(F_s(z)\) to update a Gibbs state. The real variable \(u\) is never continued off its interval. For constant \(D(u)=-\beta K/2\) with \(K=K^\dagger\), the identity
\[
 \mathcal A_z(O)=e^{-z\tau K}Oe^{z\tau K}=\tau^{K}_{iz\tau}(O),
 \qquad \tau=\beta(1-s)/2 ,
\]
identifies the conjugation with complex-time evolution. In particular, \(z=1\) corresponds to imaginary time. For a varying generator the order of the commutators matters. Since \(\partial_u F_s(z,u)^{-1}=-z F_s(z,u)^{-1}D(u)\),
\begin{align*}
 \partial_u\big[F_s(z,u)O F_s(z,u)^{-1}\big]
 &= z[D(u), F_s(z,u)O F_s(z,u)^{-1}],\\
 F_s(z,u)O F_s(z,u)^{-1}
 &=O+z\int_s^u [D(v),F_s(z,v)O F_s(z,v)^{-1}]\,dv .
\end{align*}
Iterating at \(u=1\) gives the ordered expansion, with \(\ad_D(O)=[D,O]\),
\begin{align}
 \mathcal A_z(O)&=\sum_{k=0}^\infty z^k A_k(O),\qquad A_0(O)=O,\nonumber\\
 A_k(O)&=\int_{s<u_1<\cdots<u_k<1}
 \ad_{D(u_k)}\cdots\ad_{D(u_1)}(O)\,du_1\cdots du_k .
 \label{ct:series}
\end{align}
For any fixed finite system, \(\|A_k(O)\|\le\|O\|(2\int_s^1\|D(u)\|\,du)^k/k!\). The factorial gives convergence at every complex \(z\) for that system, but the integral of the generator norm can grow with the interface.

\begin{lemma}[Uniform convergence and local insertions]\label{lem:complex}
Consider a family of finite systems and a specified class of local operators with \(\|O\|\le1\), for example all one-site operators. The suprema below run over these systems and operators and over \(0\le s\le1\). The following conditions are equivalent. For every \(R>0\) there exists a common \(B_R<\infty\) such that
\begin{equation}
 \sup_{|z|\le R}\sup_{\Lambda,O,s}
 \| F_s(z)(\id+\epsilon O)F_s(z)^{-1}-\id \|
 \le B_R|\epsilon|
 \qquad (0<|\epsilon|\le1).
 \label{ct:stability}
\end{equation}
Equivalently the commutator series satisfies
\begin{equation}
 \sum_{k\ge0}R^k\sup_{\Lambda,O,s}\|A_k(O)\|<\infty
 \qquad (R>0).
 \label{ct:normal}
\end{equation}
\end{lemma}
\begin{proof}
The insertion gives exactly \(\epsilon\mathcal A_z(O)\) after subtracting the identity. Thus Eq.~\eqref{ct:normal} implies Eq.~\eqref{ct:stability} by the triangle inequality, taking the sum as \(B_R\). Conversely, divide Eq.~\eqref{ct:stability} by \(|\epsilon|\) on the larger disk of radius \(2R\). In each finite volume Cauchy's formula gives
\begin{align*}
 A_k(O)&=\frac{1}{2\pi i}\oint_{|z|=2R}\frac{\mathcal A_z(O)}{z^{k+1}}\,dz,
 &\sup_{\Lambda,O,s}\|A_k(O)\|&\le \frac{B_{2R}}{(2R)^k},\\
 \sum_{k=N+1}^\infty R^k\sup_{\Lambda,O,s}\|A_k(O)\|
 &\le B_{2R}\sum_{k=N+1}^\infty 2^{-k}
 =2^{-N}B_{2R} .
\end{align*}
This proves Eq.~\eqref{ct:normal} and bounds the remainder uniformly.
\end{proof}

For a cut satisfying Eq.~\eqref{eq:labels}, take operators supported on an interval of at most \(m\) labels. The bound in Eq.~\eqref{st:strength} gives a common finite \(M_\xi\) at each fixed \(\xi\ge0\), for both generators and every restriction radius. Applying Lemma~\ref{st:interlemma} to \(zD(u)\) multiplies each \(M_\xi\) by \(|z|\). With \(T=1-s\le1\),
\begin{align}
 \sup_{|z|\le R}\|\mathcal A_z(O)\|
 &\le\|O\|\exp\!\left(2R M_0 m T+4RT M_{2R M_0 T}\right)\nonumber\\
 &\le\|O\|\exp\!\left(2R M_0 m+4R M_{2R M_0}\right).
 \label{ct:chain}
\end{align}
First fix a uniform upper bound for \(M_0\), then estimate the moment at \(2R M_0\). For \(m\le c_0+c_1 n\), the growth in \(n\) is at most exponential. At \(z=1\) the shell estimates in the proof of Eq.~\eqref{qp:residual} absorb this growth. Thus the one-dimensional argument supplies the convergence needed for QBP on an ordered cut in two dimensions. The complex parameter scales the \emph{interface generator}. No continuation of the physical two-dimensional bulk dynamics to arbitrary imaginary time enters this step.

The equivalence in Lemma~\ref{lem:complex} concerns arbitrary insertions and every disk. The estimates on the Gibbs state and free energy test only the prescribed generator errors at \(z=1\). We now give an example in which these errors vanish while the commutator series fails to converge uniformly.
\section{A limitation of QBP on a two-dimensional interface}\label{sec:bouch}

\subsection{The effect of a single insertion}

Equation~\eqref{st:profiles} controls the error in the generator at the point $s$ where it occurs. The remaining QBP evolution can amplify this error. One way to quantify the amplification is to insert an operator $O$ at $s$ and measure its effect on the Gibbs amplitude at the endpoint. Recall Eq.~\eqref{qp:as},
\[
 F_s=\bar\Phi_1\bar\Phi_s^{-1},\qquad
 a_s(O)=\frac{\|F_s O e^{-\beta H_s/2}\|_2}
                  {\|F_s e^{-\beta H_s/2}\|_2}.
\]
In this section $B_s$ denotes the amplitude $F_s e^{-\beta H_s/2}$. We find from Eq.~\eqref{st:rot} that
\begin{align}
 B_s B_s^\dagger
 &=\bar\Phi_1\bar\Phi_s^{-1} e^{-\beta H_s}
       (\bar\Phi_s^{-1})^\dagger\bar\Phi_1^\dagger
   =\bar\Phi_1e^{-\beta H_0}\bar\Phi_1^\dagger=e^{-\beta H_1},
 &\|B_s\|_2^2&=Z_1. \label{bo:weight}
\end{align}
Factoring $B_s$ out on either side and using the Hilbert--Schmidt norm on $B_s$ gives
\begin{align}
 F_s O e^{-\beta H_s/2}
 &=(F_s O F_s^{-1})B_s
   =B_s\big(e^{\beta H_s/2}O e^{-\beta H_s/2}\big),\nonumber\\
 a_s(O)&\le \min\!\left\{\|F_s O F_s^{-1}\|,\,
                      \|e^{\beta H_s/2} O e^{-\beta H_s/2}\|\right\}.
 \label{bo:two}
\end{align}
In particular, the relative change in the amplitude under the insertion of \(\id+\epsilon O\) is
\[
 \frac{\|F_s(\id+\epsilon O)e^{-\beta H_s/2}-B_s\|_2}{\|B_s\|_2}
 =|\epsilon|\frac{\|F_s O e^{-\beta H_s/2}\|_2}{\sqrt{Z_1}}
 =|\epsilon|a_s(O).
\]
For a single spin, Theorem~\ref{thm:qbp} bounds the first norm in Eq.~\eqref{bo:two} uniformly in the length of an ordered cut. Could normalization alone keep $a_s(O)$ bounded even when neither operator norm is under control? We answer this question for a flat interface in three dimensions.

\begin{theorem}[Exponential amplification of a one-site insertion]\label{thm:bouch}
There exist a numerical constant $C_T>1$ and a sequence of qubit Hamiltonians on the cubic lattice with a planar cut, at most three spins per term, range at most $2$, and local strength at most $8$ such that, along a sequence of cut strengths $g=n\to\infty$, a single-site Pauli operator $O_n$ satisfies, in the Gaussian gauge,
\begin{equation}
 a_s(O_n)\ \ge\
 \left[\frac{\beta(1-s)}{\sqrt{2}\,C_T}\right]^n,
 \qquad 0\le s<1,\quad \beta>0,\qquad \|O_n\|=1 .
 \label{bo:lower}
\end{equation}
In particular, for fixed $s<1$ and fixed $\beta>\sqrt{2}\,C_T/(1-s)$, Eq.~\eqref{qp:insertion} cannot hold with a constant independent of $n$ on these interfaces. The Hamiltonians can be chosen with $H_s=(H_s)_{N_0}$ for every $s$.
\end{theorem}

\subsection{From Bouch's lattice trees to imaginary-time evolution}

We use the following result on rooted trees embedded in the square lattice, with every edge a nearest-neighbor bond. Let $N(T)$ count the orders of adding the edges of $T$, starting at the root and attaching one new vertex at each step. By Theorem~6.1 of Bouch~\cite{Bouch}, there exist a constant $C_T>1$ and trees $T_n$ with $n$ edges for an unbounded sequence of $n$ such that
\begin{equation}
 N(T_n)\ge \frac{n!}{C_T^n} . \label{bo:history}
\end{equation}
The sequence suffices here. Theorem~1.1 in version 4 of Ref.~\cite{Tasaki} gives the same conclusion for every positive integer $n$, with a possibly different constant. All subsequent steps apply to each tree satisfying Eq.~\eqref{bo:history}.

Orient each edge $e=(u\to v)$ away from the root. Put a qubit on each vertex and let $X_v,Z_v$ be Pauli matrices. In this section $K_n$ denotes a spin Hamiltonian on the tree. The index $n$ counts edges and differs from the interpolation parameter in Eq.~\eqref{st:gauge}. Define
\begin{equation}
 K_n=\sum_{e\in T_n} h_e,\qquad h_e=Z_u X_v,\qquad
 O_n=X_{\rm root},\qquad
 D_n=2^{n+1},\qquad \ad_{K_n}(O)=[K_n,O].
 \label{bo:tree}
\end{equation}

\begin{lemma}[A lower bound for the normalized Hilbert--Schmidt norm]\label{lem:bo-tree}
For every real $\tau$ one has
\begin{equation}
 \frac{\|e^{-\tau K_n} O_n e^{\tau K_n}\|_2}{\sqrt{D_n}}
 \ge \left(\frac{2|\tau|}{C_T}\right)^n .
 \label{bo:imaginary}
\end{equation}
\end{lemma}
\begin{proof}
First take one order of growth counted by $N(T_n)$. When the edge $e=(u\to v)$ is added, the operator at $v$ is still the identity. At the parent $u$ it is $X_u$ or $Z_uX_u$ after removing scalar factors. This follows inductively from
\begin{align*}
 [Z_u X_v,X_u]&=(Z_u X_u-X_u Z_u)X_v=2 Z_u X_u X_v,\\
 [Z_u X_v,Z_uX_u]&=(Z_u^2 X_u-Z_u X_u Z_u)X_v=2X_uX_v .
\end{align*}
Let $k_u$ be the number of children of $u$ in $T_n$. Every allowed order produces the same string with the same coefficient,
\[
 [h_{e_n},[\cdots,[h_{e_1},O_n]\cdots]]
 =2^n\bigotimes_{u\in T_n}(Z_u^{k_u}X_u).
\]
Each commutator can add at most one site, since a disjoint edge gives zero. Reaching all $n+1$ sites in $n$ steps therefore requires one new site at every step. The visited vertices remain connected to the root and every added edge is a parent--child edge in the specified orientation. Thus all terms with full support are precisely the growth orders just counted. The others are orthogonal to the displayed string under the Hilbert--Schmidt inner product, since every factor of the string is traceless. Each factor is also unitary, so the norm of the string without its coefficient is $\sqrt{D_n}$. It follows that
\begin{equation}
 \frac{\|\ad_{K_n}^{\,n}(O_n)\|_2}{\sqrt{D_n}}
 \ge 2^n N(T_n) \ge \frac{2^n n!}{C_T^n}.
 \label{bo:commutator}
\end{equation}

To pass from a single coefficient to the entire exponential, write $K_n|i\rangle=E_i|i\rangle$. Since $O_n$ is Hermitian, $|\langle i|O_n|j\rangle|^2$ is invariant under $i\leftrightarrow j$. Pairing the terms with opposite energy differences gives
\begin{align}
 \|e^{-\tau K_n}O_n e^{\tau K_n}\|_2^2
 &=\sum_{i,j}e^{-2\tau(E_i-E_j)}|\langle i|O_n|j\rangle|^2\nonumber\\
 &=\sum_{i,j}\cosh[2\tau(E_i-E_j)]|\langle i|O_n|j\rangle|^2\nonumber\\
 &=\sum_{m\ge0}\frac{(2\tau)^{2m}}{(2m)!}
      \sum_{i,j}|(E_i-E_j)^m\langle i|O_n|j\rangle|^2\nonumber\\
 &=\sum_{m\ge0}\frac{(2\tau)^{2m}}{(2m)!}\|\ad_{K_n}^{\,m}(O_n)\|_2^2 .
 \label{bo:even}
\end{align}
All summands are nonnegative. Keeping $m=n$ and using $\binom{2n}{n}\le 2^{2n}$ yields
\begin{align*}
 \frac{\|e^{-\tau K_n}O_n e^{\tau K_n}\|_2}{\sqrt{D_n}}
 &\ge \frac{(2|\tau|)^n}{\sqrt{(2n)!}}\,
          \frac{2^n n!}{C_T^n}
 \ge\frac{(2|\tau|)^n}{2^n n!}\,\frac{2^n n!}{C_T^n}
 =\left(\frac{2|\tau|}{C_T}\right)^n .\qedhere
\end{align*}
\end{proof}

\begin{figure}[htb]
\centering
\begin{tikzpicture}[scale=1.15,font=\small,>=Stealth,
 tree/.style={circle,draw=blue!65!black,fill=blue!70!black,inner sep=2.2pt},
 aux/.style={rectangle,draw=red!63!black,fill=red!15,inner sep=2.3pt},
 edge/.style={->,thick,blue!62!black,shorten >=3pt,shorten <=2pt},
 link/.style={dashed,red!65!black,thin}]
\begin{scope}

\foreach \h in {0,1.4}{
\filldraw[fill=blue!4,draw=blue!18!black!35]
 (-2.4,{\h-.32})--(1.8,{\h-.32})--(2.5,{\h+.94})--(-1.7,{\h+.94})--cycle;}
\coordinate (root) at (0,0);
\foreach \x/\y in {-1.47/0,1.47/0,0.4/0.72}{
\draw[edge] (root)--(\x,\y);
\draw[link] (\x,\y)--(\x,{\y+1.4});
\node[tree] at (\x,\y) {};
\node[aux] at (\x,{\y+1.4}) {};}
\node[tree] at (root) {};
\node[below=8pt] at (root) {$u$};
\node[below=8pt] at (1.47,0) {$v$};
\node[above=3pt] at (1.47,1.4) {$Z'_e$};
\node[left] at (-2.4,.02) {$z=0$};
\node[left] at (-2.4,1.42) {$z=1$};
\end{scope}
\end{tikzpicture}
\caption{A planar cut in a three-dimensional lattice. The circles in the lower layer form part of a rooted tree. Each arrow \(u\to v\) contributes \(Z_u X_v\) to \(K_n\). The square directly above \(v\) carries the auxiliary spin \(Z'_e\). Restoring \(Z_u X_v Z'_e\) across the cut cancels the corresponding term in \(-K_n\) when \(Z'_e=+1\). ChatGPT assisted with the TikZ code.}\label{fig:bo-geometry}
\end{figure}
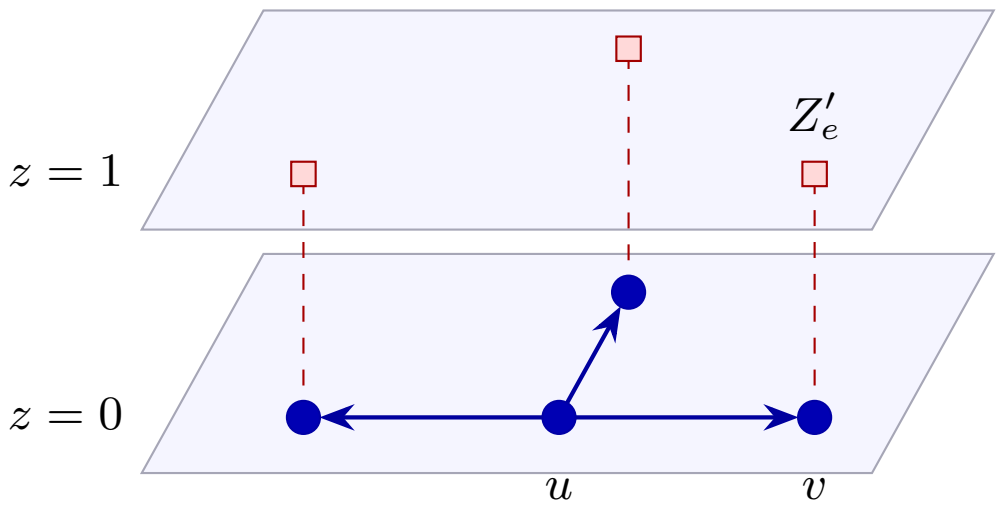

\subsection{An exact QBP update across a plane}

\begin{proof}[Proof of Theorem~\ref{thm:bouch}]
Place the tree at height $z=0$ in a cubic box. For $e=(u\to v)$ put a single auxiliary spin at height $z=1$ directly above $v$, with Pauli operator $Z'_e$. Each nonroot vertex has exactly one parent, so no two auxiliaries occupy the same site. Cut the system between these two layers [Fig.~\ref{fig:bo-geometry}]. The Hamiltonian acts only on the tree and the auxiliary spins. In the Gaussian gauge inactive spins contribute the same factor to numerator and denominator. We omit them in traces below.
\begin{align}
 H_0&=-K_n+\sum_e(\id-Z'_e),&
 V&=\sum_e h_e Z'_e,&
 H_s&=H_0+sV .
 \label{bo:model}
\end{align}
The constants in $H_0$ make the final energy on one sector zero. Every cut term has norm one and diameter two in graph distance. A tree site belongs to at most four edges. Each incident edge contributes at most $1+s$ to the sum of local strengths. At an auxiliary site the sum is at most $2+s$. Thus
\[
 g=n,\qquad R_0=2,\qquad
 \sup_x\sum_{X\ni x}\|h_X(s)\|
 \le\max\{4(1+s),2+s\}\le 8 ,
\]
where $h_X(s)$ denotes the term supported on $X$ in $H_s$. At the endpoint
\begin{align}
 H_1&=\sum_e(\id-h_e)(\id-Z'_e)\ \ge 0,\nonumber\\
 0&<e^{-\beta H_1}\le\id,\qquad
 Z_1=\tr e^{-\beta H_1}\le D_n 2^n .
 \label{bo:partition}
\end{align}
Indeed, each product in $H_1$ consists of two commuting positive operators on distinct spins. Positivity of the sum does not require the different $h_e$ to commute.

Since $[Z'_e,H_s]=[Z'_e,V]=0$, the integrand in Eq.~\eqref{st:kernel} commutes with every $Z'_e$. The exact QBP evolution therefore preserves each joint eigenspace of the auxiliary spins. Denote the restriction to $Z'_e=+1$ for every $e$ by $(+)$. Then
\begin{equation}
 H_s^{(+)}=-(1-s)K_n,\qquad V^{(+)}=K_n,\qquad
 H_1^{(+)}=0 .
 \label{bo:sector}
\end{equation}
On this subspace $[H_u^{(+)},V^{(+)}]=0$ for every $s\le u\le1$. The zero-frequency value of Eq.~\eqref{st:freq} gives $\eta_u^{(+)}=-\beta K_n/2$. For $\tau=\beta(1-s)/2$ we obtain
\begin{align}
 F_s^{(+)}
 &=\exp\!\left(-\int_s^1\frac{\beta K_n}{2}\,du\right)
   =e^{-\tau K_n},\qquad
 B_s^{(+)}=e^{-\tau K_n}e^{\tau K_n}=\id,\nonumber\\
 (F_s O_n e^{-\beta H_s/2})^{(+)}
 &=e^{-\tau K_n}O_n e^{\tau K_n}.
 \label{bo:amplitude}
\end{align}
On this subspace $B_s$ reduces to the identity and the insertion undergoes imaginary-time evolution. In the numerator we keep only this sector. We retain the full partition function in the denominator. Equations~\eqref{bo:weight}, \eqref{bo:partition}, and \eqref{bo:imaginary} give
\begin{align}
 a_s(O_n)^2
 &=\frac{\|F_s O_n e^{-\beta H_s/2}\|_2^2}{Z_1}
 \ge\frac{\|e^{-\tau K_n}O_n e^{\tau K_n}\|_2^2}{D_n 2^n}\nonumber\\
 &\ge 2^{-n}\left(\frac{2\tau}{C_T}\right)^{2n}
 =\left(\frac{\beta(1-s)}{\sqrt{2}\,C_T}\right)^{2n}.
 \label{bo:growth}
\end{align}
Taking the square root proves Eq.~\eqref{bo:lower}. Every interaction in Eq.~\eqref{bo:model} is supported inside a cut term $h_eZ'_e$. Consequently, the common neighborhood $N_0$ already contains all interactions.
\end{proof}

The lower bound extends to every exact update that commutes with the projection onto $(+)$. Indeed, Eq.~\eqref{bo:weight} restricted to this sector gives
\begin{align*}
 B_s^{(+)}(B_s^{(+)})^\dagger &=e^{-\beta H_1^{(+)}}=\id,\\
 \|(F_s O_n e^{-\beta H_s/2})^{(+)}\|_2
 &=\|B_s^{(+)}e^{-\tau K_n}O_n e^{\tau K_n}\|_2
 =\|e^{-\tau K_n}O_n e^{\tau K_n}\|_2 .
\end{align*}
The first line makes $B_s^{(+)}$ unitary in finite dimensions. If an update acts on additional inactive spins, both the squared norm in this sector and the bound on $Z_1$ acquire the same factor, the dimension of those spins. In particular, an exact QBP generator of the form $f_\beta(\ad_{H_u})(V)$ preserves the sectors, since $H_u$ and $V$ are block diagonal in them. For $f_\beta(0)=-\beta/2$ one also has Eq.~\eqref{bo:amplitude} as written. The argument leaves open gauges mixing these sectors.

\subsection{Failure of uniform convergence on the plane}\label{sec:bo-conv}
The square-lattice tree fits on the interface in Fig.~\ref{fig:bo-geometry}. We first check why the one-dimensional estimate cannot apply. Let \(l_n\) be the number of edges on a longest path from the root to a leaf. Every growth order respects the order of the \(l_n\) edges along this path. Only a fraction \(1/l_n!\) of all permutations have that property, so Eq.~\eqref{bo:history} gives
\begin{align*}
 \frac{n!}{C_T^n}\le N(T_n)\le\frac{n!}{l_n!}
 &\quad\Longrightarrow\quad l_n!\le C_T^n,\\
 l_n\log l_n-l_n+1=\int_1^{l_n}\log x\,dx
 &\le\log(l_n!)\le n\log C_T .
\end{align*}
Hence \(l_n/n\to0\). Otherwise, along a subsequence with \(l_n\ge\epsilon n\), the left side divided by \(n\) would diverge. Each cut term contains a vertex within distance \(l_n\) of the root. Equation~\eqref{eq:labels} would place all its center labels within distance \(\ell_{l_n}\) of the root label. Summing their strengths would give the contradiction
\[
 n=g\le J_\partial(2\ell_{l_n}+1)\le J_\partial(c_0+c_1l_n)=o(n).
\]

The failure of the series estimate can be seen directly. Use the full generator \(D(u)=\eta_u\) in Eq.~\eqref{ct:evolution}. In the all-plus sector Eq.~\eqref{bo:sector} gives \(D(u)^{(+)}=-\beta K_n/2\) for the entire interval. Thus
\begin{align*}
 \mathcal A_z(O_n)^{(+)}
 &=e^{-z\tau K_n}O_ne^{z\tau K_n}
   =\sum_{k\ge0}\frac{(-z\tau)^k}{k!}\ad_{K_n}^{\,k}(O_n),\\
 \|A_n(O_n)\|
 &\ge\|A_n(O_n)^{(+)}\|
 \ge\frac{\|A_n(O_n)^{(+)}\|_2}{\sqrt{D_n}}
 =\frac{\tau^n}{n!}\frac{\|\ad_{K_n}^{\,n}(O_n)\|_2}{\sqrt{D_n}}\\
 &\ge\frac{\tau^n}{n!}\frac{2^n n!}{C_T^n}
 =\left[\frac{\beta(1-s)}{C_T}\right]^n .
\end{align*}
The last inequality is Eq.~\eqref{bo:commutator}. At \(z=1\) and \(\beta(1-s)\ge C_T\), the terms therefore fail to tend to zero uniformly over the systems. For the Gibbs-weighted response, keeping the full denominator costs the factor \(2^{-n/2}\) in Eq.~\eqref{bo:growth}. When \(\beta(1-s)>\sqrt2\,C_T\), that equation proves divergence of the response itself. Neither sufficient condition identifies a sharp threshold.

\subsection{Two consequences for approximation in a weighted norm}

Fix $s$ and $\beta$ with $\beta(1-s)>\sqrt{2}\,C_T$. We first compare the quadratic forms defined by the Gibbs state at $s$ and the weight after the remaining QBP evolution. With
\begin{equation}
 \rho_s=\frac{e^{-\beta H_s}}{Z_s},\qquad
 \sigma_s^F=\frac{B_s^\dagger B_s}{Z_1},\qquad
 T_s(O)=e^{\beta H_s/2}Oe^{-\beta H_s/2},
 \label{bo:forms}
\end{equation}
the two forms evaluated on the same operator are
\begin{align}
 \tr[T_s(O)^\dagger\sigma_s^F T_s(O)]
 &=\frac{\|B_s T_s(O)\|_2^2}{Z_1}=a_s(O)^2,\nonumber\\
 \tr[T_s(O)^\dagger\rho_s T_s(O)]
 &=\frac{\|e^{-\beta H_s/2}T_s(O)\|_2^2}{Z_s}
 =\frac{\|Oe^{-\beta H_s/2}\|_2^2}{Z_s}=\tr(\rho_s O^\dagger O).
 \label{bo:comparison}
\end{align}
Both weights are states by Eq.~\eqref{bo:weight}. In fact, $e^{\beta H_1/2}B_s$ is unitary, so $\sigma_s^F$ has the spectrum of the final Gibbs state. Consider a comparison of the form
\begin{equation}
 \tr(X^\dagger\sigma_s^F X)\le C\,\tr(X^\dagger\rho_s X)
 \qquad
 \left(X\in\operatorname{span}\{O^{(\nu)}\}_{\nu}\right),
 \label{bo:frame}
\end{equation}
where $O^{(\nu)}=\sum_{E-E'=\nu}\Pi_E O\Pi_{E'}$ and $\Pi_E$ are the spectral projections of $H_s$. The span contains $T_s(O)=\sum_\nu e^{\beta\nu/2}O^{(\nu)}$. Taking $O=O_n$ and using $O_n^\dagger O_n=\id$ in Eq.~\eqref{bo:comparison} forces
\[
 C\ge a_s(O_n)^2\ge
 \left[\frac{\beta(1-s)}{\sqrt{2}\,C_T}\right]^{2n}.
\]
Thus a comparison uniform in the volume fails even on the span generated by one spin.

Next fix a polynomial $p_d(x)=\sum_{m=0}^d b_m x^m$, where $d$ and the coefficients may depend on $s,\beta$ but are independent of $n$. In a nonzero nested commutator starting at $O_n$, each three-spin interaction adds at most two sites. After $j$ steps the support along a given history has at most $1+2j$ sites. The sum of the norms of terms that can act next is bounded by $J(1+2j)$, with $J=8$. Iterating $\|[A,B]\|\le2\|A\|\|B\|$ for each history and summing gives
\begin{align*}
 \|\ad_{H_s}^{\,m}(O_n)\|&\le (2J)^m\prod_{j=0}^{m-1}(1+2j),\\
 \|p_d(\beta\ad_{H_s})(O_n)\|
 &\le\sum_{m=0}^d |b_m|(2\beta J)^m\prod_{j=0}^{m-1}(1+2j)=:M_d .
\end{align*}
By the reverse triangle inequality and $\|B_s X\|_2\le\|B_s\|_2\|X\|$,
\begin{align}
 \frac{\|B_s[T_s(O_n)-p_d(\beta\ad_{H_s})(O_n)]\|_2}{\|B_s\|_2}
 &\ge a_s(O_n)-M_d
 \ge \left[\frac{\beta(1-s)}{\sqrt{2}\,C_T}\right]^n-M_d
 \longrightarrow\infty .
 \label{bo:polynomial}
\end{align}
This rules out using such a fixed polynomial, including a fixed flat polynomial, for a uniform approximation of all local insertions in this QBP weight. The argument concerns the weight $\sigma_s^F$ and does not apply to the ordinary Gibbs weight $\rho_s$.

\subsection{The actual truncation error in the example}

The operator $O_n$ was selected independently of the restriction procedure. In the model of Eq.~\eqref{bo:model}, every nonzero term is supported inside $N_0$. For the common region $N_r$ defined in Appendix~\ref{sec:setup} and all $r\ge0$, the full and restricted dynamics in Eq.~\eqref{st:terms} coincide, so
\begin{align}
 h_{s,r}&=H_s,\qquad
 \eta_{r,s;e}=\eta_{s;e},\qquad \delta_e(s)=0,\nonumber\\
 \bar\Phi_{r,s}&=\bar\Phi_s,\qquad P_s=F_s,\qquad
 \|\Phi^{-1}\Phi_r-\id\|=0 .
 \label{bo:exact}
\end{align}
Restricting each contribution separately to a ball about its own edge would be a different approximation. Here even an exponentially large response to a one-site probe is consistent with zero truncation error. Theorem~\ref{thm:bouch} therefore leaves unresolved the analogue of Eq.~\eqref{qp:residual} for the actual residuals on general interfaces. The obstruction concerns this QBP argument in three or more dimensions. It gives no lower bound on the CMI.
\clearpage
\subsection{A check on a tree with three edges}\label{sec:check-bouch}

Take the edges \(o\to a,\ o\to b,\ a\to c\) in the construction above. The Hilbert space of the four tree spins has dimension \(16\). With \(\beta=2\), \(s=1/4\), and \(\tau=\beta(1-s)/2=3/4\), we have
\begin{align*}
 K_3&=Z_o X_a+Z_o X_b+Z_a X_c,\qquad O_3=X_o,\\
 \frac{1}{16}\tr\!\left[\big(X_o Z_a X_a X_b X_c\big)^\dagger\ad_{K_3}^3(O_3)\right]
 &=24=2^3\cdot 3.
\end{align*}
The factor \(3\) counts the permutations in which \(o\to a\) precedes \(a\to c\). Direct matrix multiplication gives the same coefficient. Diagonalizing \(K_3\) and, independently, iterating commutators give
\begin{align*}
 \frac{\|e^{-\tau K_3}O_3 e^{\tau K_3}\|_2^2}{16}
 &\simeq 180.22561712,\qquad
 \sum_{m=0}^{24}\frac{(2\tau)^{2m}}{(2m)!}
 \frac{\|\ad_{K_3}^{m}(O_3)\|_2^2}{16}
 \simeq 180.22561712 .
\end{align*}

To check the normalization, we diagonalized \(H_1\) in each of the eight sectors of the three auxiliary spins. Their partition functions sum to \(Z_1\simeq49.16586342\). Keeping only the all-plus sector in the numerator yields
\[
 a_s(O_3)\ \ge\
 \frac{\|e^{-\tau K_3}O_3e^{\tau K_3}\|_2}{\sqrt{Z_1}}
 \simeq 7.65837127 .
\]
We also integrated \(\partial_u F(u,s)=\eta_u F(u,s)\) with \(F(s,s)=\id\) in all eight sectors, using the Gaussian generator in Eq.~\eqref{st:kernel}. The classical fourth-order Runge--Kutta method with \(128\) and \(256\) equal steps on \([s,1]\) gave \(a_s(O_3)\simeq7.79302527\) at both resolutions. At \(256\) steps the observed value of \(\big|\|F(1,s)e^{-\beta H_s/2}\|_2^2/Z_1-1\big|\) was about \(1.1\times10^{-11}\). This calculation checks the lower bound at one size. The divergence along a sequence of trees follows from the counting argument above.

\end{document}